\documentclass[reprint,amsmath,amssymb,aps,prb,superscriptaddress,floatfix]{revtex4-2}
\usepackage{graphicx}
\usepackage{bm}
\usepackage{dcolumn}
\usepackage[colorlinks=true,linkcolor=blue,citecolor=blue,urlcolor=blue]{hyperref}

\graphicspath{{figures/}}

\newcommand{\Tr}{\mathrm{Tr}}
\newcommand{\Imag}{\mathrm{Im}}
\newcommand{\Real}{\mathrm{Re}}
\newcommand{\id}{1}
\newcommand{\tauz}{\tau_0^{-1}}
\newcommand{\tauo}{\tau_1^{-1}}
\newcommand{\taufit}{\tau^{-1}_{\rm fit}}
\newcommand{\omfit}{\widetilde{\omega}_{\rm fit}}
\newcommand{\NiPd}{Ni$_{0.3}$Pd$_{0.7}$}
\newcommand{\CuAu}{Cu$_{0.4}$Au$_{0.6}$}
\newcommand{\taut}{\tau_2^{-1}}

\begin{document}

\title{Phonon Spectral Functions in Harmonic Mass-disordered Alloys: the Coherent Potential Approximation and Cluster Extensions}

\author{Ruining Zhang}
\email[Contact author: ]{rz2373@columbia.edu}
\affiliation{Department of Applied Physics and Applied Mathematics, Columbia University, New York, New York 10027, USA}
\author{Zhengqian Cheng}
\affiliation{Department of Applied Physics and Applied Mathematics, Columbia University, New York, New York 10027, USA}
\author{Chris A. Marianetti}
\affiliation{Department of Applied Physics and Applied Mathematics, Columbia University, New York, New York 10027, USA}

\begin{abstract}
Efficient and accurate treatment of disorder in vibrational systems is essential for understanding a wide range of experiments. Here we focus on the effect of mass disorder in harmonic binary alloys using a hierarchy of Green's-function approximations benchmarked against numerically exact solutions. Specifically, we assess the phonon spectral function using the independent-scattering approximation (ISA), average $T$-matrix approximation (ATA), coherent potential approximation (CPA), embedded cluster method (ECM), and dynamical cluster approximation (DCA), compared with exact diagonalization (ED) and supercell phonon unfolding (SPU). These approaches are used to compute the phonon spectral functions and lifetimes in a mass-disordered model and in the binary alloys \NiPd{} and \CuAu{}.  The CPA accurately captures the broad features of the spectral function and the phonon lifetimes in the quasiparticle regime, while maintaining a modest computational cost.  However, the CPA qualitatively fails to recover the persistent impurity mode (PIM), a sharp peak at the frequency of an isolated light impurity that survives at finite concentration.  Nonlocality is required to capture the PIM, and the ECM, which is a one-shot correction to the CPA, recovers much of the PIM peak with a single neighbor shell. The DCA, which is a self-consistent and causal cluster extension of the CPA, requires a relatively large cluster size to sufficiently capture the PIM peak. Finally, we show that the common approximation of the phonon linewidth by the imaginary part of the self-energy is inadequate in the systems we studied, and it is necessary to include the quasiparticle weight to obtain a reasonable approximation.
\end{abstract}

\maketitle

\section{Introduction}
\label{sec:intro}
Treating disorder accurately is essential for capturing vibrational properties of real materials. Disorder substantially suppresses lattice thermal conductivity, an effect exploited in thermoelectrics and thermal-barrier coatings~\cite{SnyderToberer2008,Hanus2021}. Even isotopic mass fluctuations measurably affect the thermal conductivity and phonon linewidths of isotopically enriched crystals~\cite{CardonaThewalt2005}. At impurity concentrations of only a few percent, disorder can alter the character of the vibrational modes rather than merely broadening them~\cite{Elliott1974,BarkerSievers1975}. Disorder effects on the vibrational entropy can be a relevant influence on alloy phase stability~\cite{Vandewalle2002,Fultz2010}.

To account for disorder, the problem needs to be formulated in terms of quantities that are averaged over disorder configurations.  We consider two main classes of approaches. The first includes exact diagonalization (ED)~\cite{PaytonVisscher1967,Dean1972} and supercell phonon unfolding (SPU)~\cite{Baroni1990,Ku2010,Allen2013,Thebaud2020,Mu2020}, which treat disorder explicitly in a supercell. These methods are exact for the specified supercell model, but convergence with respect to cell size and configuration sampling, numerical frequency resolution, and finite-size effects must be accounted for. The second class describes disorder through the configuration-averaged Green's function and a disorder self-energy \cite{Elliott1974,Baym1961,Mahan2013}. These Green's-function approximations form a hierarchy: from perturbative and single-site theories to cluster methods.

We apply these two classes of methods to substitutional mass disorder, with the numerically exact methods serving as the benchmark. Substitutional disorder generally perturbs both the atomic masses and the interatomic force constants, but these two contributions can be isolated. Treating the mass disorder alone can be a useful first approximation for alloys with chemically similar species. In Si--Ge, for example, phonon scattering is dominated by mass disorder~\cite{Abeles1963,Arrigoni2018}. Mass disorder also provides a natural test case for Green's-function approximations because its site-diagonal form simplifies both single-site and cluster formulations. Existing studies have generally assessed different approximations using different models and observables, making their relative accuracy difficult to establish. 

Approximations differ in how they treat scattering and the surrounding medium. The virtual crystal approximation (VCA) approximates the disordered system with a clean system of the average mass and therefore produces no disorder broadening. Fermi's golden rule (FGR) treats substitutions as independent weak scatterers and retains the leading nonzero contribution, yielding the standard Tamura mass-disorder scattering rate~\cite{Klemens1955,Tamura1983}. The independent-scattering approximation (ISA) instead sums repeated scattering from a single site embedded in a fixed reference medium~\cite{Foldy1945} and identifies the averaged single-site $t$ matrix directly with the self-energy~\cite{vanRossum1999}. The average $T$-matrix approximation (ATA) improves upon the ISA by correcting the double counting of repeated scattering at a given site~\cite{Elliott1974}. The coherent potential approximation (CPA) was a key advance introduced by Soven for electrons and Taylor for phonons in the same year~\cite{Soven1967,DWTaylor1967}. The CPA determines the disorder effective medium self-consistently by requiring that an inserted site produce no additional scattering on average. The CPA became the standard single-site theory because it is causal, computationally inexpensive, and recovers the correct limits for dilute and concentrated alloys as well as weak and strong scattering \cite{Velick1968,Velick1969,Soven1969,Yonezawa1973}. The CPA's limitation is that of a single-site theory, which neglects scattering correlations between different sites, motivating cluster extensions.

The first real-space extensions of the CPA, including pair corrections~\cite{Aiyer1969} and self-consistent cluster schemes~\cite{Nickel1971,Butler1973}, incorporated nonlocal multiple scattering but did not generally preserve causality~\cite{Nickel1973}. The molecular CPA~\cite{Tsukada1969,TsukadaMasaru1972} is causal but breaks the translational invariance of the lattice~\cite{Gonis1992}. The embedded cluster method (ECM) instead takes a one-shot approach, treating all scattering within a finite cluster embedded in the converged CPA medium without updating the medium~\cite{Gonis1977,MylesDow1979,Gonis1992}. Causal self-consistent formulations such as the traveling-cluster approximation were also developed~\cite{Mills1978,Kaplan1980}, but their coupled equations grow rapidly with cluster size, which has limited their use~\cite{Pisani1984}. Alternatively, the dynamical cluster approximation (DCA) formulates cluster corrections in momentum space. It was originally developed for correlated electrons~\cite{Hettler1998,Hettler2000} and later adapted to disorder~\cite{Jarrell2001}. The DCA is causal at every cluster size, reduces to the CPA for a one-site cluster, and becomes exact in the infinite-cluster limit. For phonons, the DCA has been used to calculate disorder-averaged densities of states, while the typical-medium extension has been used to study Anderson localization in models with mass disorder and force-constant disorder \cite{Mondal2017,Mondal2019,Mondal2026}. However, the DCA formulation of Refs.  \onlinecite{Mondal2017,Mondal2019,Mondal2026} does not reduce to the CPA in the single-site limit, as would be expected from the standard DCA \cite{Jarrell2001} (see Sec.~\ref{sec:dca} and Sec.~S5 of the Supplemental Material~\cite{supplementary}\nocite{Kubo1957,Maier2005,GonisGarland1978,Bouchbinder2018,Kresse1996a,Kresse1996b,Perdew1996,Blochl1994,Kresse1999,Blochl1994b} for further discussion).

In this work, we benchmark single-site and cluster methods against exact supercell calculations (ED and SPU) on the same systems, using the displacement spectral density, phonon spectral functions, and disorder-induced linewidths as common observables. The phonon spectral function follows directly from the imaginary part of the computed disorder Green's function, and its linewidths can be obtained either by fitting the spectral peaks or from the disorder self-energy. Our goal is to determine which level of approximation is appropriate for each observable. We apply all methods to the simple-cubic mass-disordered model of Ref.~\cite{Thebaud2020}, in addition to \NiPd{} and \CuAu{} with composition-averaged first-principles force constants. The exact supercell results provide the reference for spectral functions and linewidths that the earlier comparisons with experiment lacked.

Ni--Pd and Cu--Au alloys have a long history as test cases for Green's-function approximations for mass disorder~\cite{ElliottTaylor1967,Hartmann1968,Bruno1971,KesharwaniAgrawal1973,KamitakaharaTaylor1974,Dutta2010}. Reference~\cite{ElliottTaylor1967} applied the ATA to dilute Au in Cu and captured a resonance that neutron scattering measurements observed~\cite{Svensson1965,SvenssonKamitakahara1971}. Reference~\cite{KamitakaharaTaylor1974} applied the ATA and the CPA to mass-disordered Ni--Pd over a range of compositions. Comparison with neutron scattering measurements on Ni$_{0.55}$Pd$_{0.45}$~\cite{Kamitakahara1974} showed that the ATA, unlike the CPA, produces double-peaked spectral functions that are absent in the data. In both alloys the remaining discrepancies with experiment were attributed to changes in the force constants on alloying~\cite{SvenssonKamitakahara1971,Bruno1971,KesharwaniAgrawal1973,Kamitakahara1974,Dutta2010}. Comparison with experiment therefore cannot establish the accuracy of the approximations in the context of isolated mass disorder. A critical test requires a numerically exact benchmark for the same model, which was not available for the spectral function~\cite{KamitakaharaTaylor1974}.

The aforementioned calculations address two gaps in the literature. First, to our knowledge, CPA linewidths for mass-disordered phonons have not been benchmarked against SPU. Thébaud \textit{et al.} found that FGR and the \(T\)-matrix approximation (TMA) fail at high frequency for strong mass disorder, but did not test the CPA~\cite{Thebaud2020,Thebaud2022}.  Second, to our knowledge, we report the first DCA calculations of phonon spectral functions and linewidths for mass-disordered phonons, showing their convergence with respect to cluster size. 

\section{Methods}
\label{sec:methods}
This section defines the Green's-function approximations compared in this paper and the exact methods used as benchmarks, and shows how phonon observables are extracted from each. Since conventions vary in the literature on disordered lattices, we define our conventions explicitly. 

\subsection{Green's function and self-energy}
\label{sec:gf}

We begin by defining the retarded displacement Green's function and the Dyson equation~\cite{Maradudin1971,Economou2006}. Consider a crystal of $N$ lattice sites, with one atom per primitive cell, and denote the displacement of the atom on site $\ell$ along the Cartesian direction $\alpha$ as $u_{\ell\alpha}$. The mass matrix $M$ is diagonal with elements $m_\ell$, and the force-constant matrix is given by $\Phi_{\ell\alpha,\ell'\beta}=\partial^2E/\partial u_{\ell\alpha}\partial u_{\ell'\beta}$, where $E$ is the Born--Oppenheimer potential. Both $M$ and $\Phi$ have dimension $3N\times3N$. The retarded displacement Green's function $D$ describes the linear response of the displacements to an external force. In the harmonic approximation, 
\begin{equation}
    D(\omega)=\bigl[M(\omega+i0^+)^2-\Phi\bigr]^{-1},
    \label{eq:D}
\end{equation}
where $\omega>0$ is the angular frequency and $0^+$ imposes the retarded boundary condition. Equation~\eqref{eq:D} holds for classical and quantum dynamics alike at any temperature, since the harmonic equations of motion for the displacements are linear and take the same form in both cases~\cite{Elliott1974} (see Sec.~S1 of the Supplemental Material~\cite{supplementary}). The imaginary part of $D$, multiplied by the Bose factor, gives the quantum-mechanical displacement correlation function, which is measured in one-phonon inelastic neutron and x-ray scattering \cite{Baym1961,Maradudin1971,Burkel2000}. 

In a mass-disordered crystal, each site holds an atom of one of several species $s$, with mass $m_s$. We introduce a reference crystal in which every site has mass $m_0$, with Green's function $D_0=\bigl[m_0(\omega+i0^+)^2-\Phi\bigr]^{-1}$. For each disorder configuration $\gamma$, we denote its mass matrix and Green's function by $M_\gamma$ and $D_\gamma$, respectively. The Dyson equation then gives
\begin{equation}
    D_\gamma=D_0+D_0\,V_\gamma\,D_\gamma,\qquad V_\gamma=(m_0-M_\gamma)\,\omega^2,
    \label{eq:dyson_config}
\end{equation}
where $V_\gamma$ is the diagonal mass-perturbation matrix, whose diagonal element on a site occupied by species $s$ is
\begin{equation}
    v_s=(m_0-m_s)\,\omega^2.
    \label{eq:vs}
\end{equation}
Equivalently, $D_\gamma=D_0+D_0T_\gamma D_0$, where $T_\gamma=V_\gamma\bigl[\id-D_0V_\gamma\bigr]^{-1}$ is the $T$ matrix of configuration $\gamma$, which sums all scattering from the mass perturbations.
Averaging over disorder configurations defines the effective-medium Green's function $D_e$ and the self-energy $\Sigma$,
\begin{equation}
    D_e(\omega) \equiv \langle D_\gamma(\omega)\rangle=\bigl[m_0\omega^2-\Phi-\Sigma(\omega)\bigr]^{-1},
    \label{eq:dyson_avg}
\end{equation}
where $\langle\cdots\rangle$ denotes the average over disorder configurations. With this convention $\Sigma$ has units of mass times $\omega^2$. Iterating Eq.~\eqref{eq:dyson_config} in powers of $V_\gamma$ and averaging over disorder configurations yields the multiple-scattering series~\cite{Langer1961,Elliott1974,Morawetz2018}. Different approximations retain different subsets of this series, and therefore yield approximations to the exact self-energy and to $D_e$. 

In the methods used in this work, we assume independent random site occupations, with each site occupied by species $s$ with probability equal to its concentration $c_s$. This standard assumption greatly simplifies the configurational averages in the multiple-scattering series and the resulting expressions for the Green's-function approximations~\cite{Elliott1974}. The reference mass $m_0$ is a free choice that sets the starting point of the scattering series, and is usually chosen as the mass of one species or the average mass $m_{\rm VCA}$. The exact result does not depend on the choice of reference mass, but some approximations do. 

Given the assumption of independent random site disorder, Eq.~\eqref{eq:dyson_avg} can be repartitioned according to the translation group, with $\Phi \rightarrow \Phi_\ell$ and $\Sigma \rightarrow \Sigma_\ell$, and then Fourier transforming to reciprocal space yields $\Phi_{\mathbf q}$ and $\Sigma(\mathbf q,\omega)$. The displacement Green's function can then be formed in reciprocal space, and the imaginary part yields the phonon spectral function
\begin{equation}
    B(\mathbf q,\omega)=-\frac{2\omega}{\pi}\,\Imag\,\bigl[m_0\omega^2-\Phi_{\mathbf q}-\Sigma(\mathbf q,\omega)\bigr]^{-1}.
    \label{eq:B}
\end{equation}
Taking the Brillouin-zone average of $B$, normalized per Cartesian component, yields the spectral density of the displacement Green's function~\cite{Leath1966,LeathGoodman1969}, which we refer to as the displacement spectral density:
\begin{equation}
    A(\omega)=\frac{1}{3N}\sum_{\mathbf q}\Tr\,B(\mathbf q,\omega).
    \label{eq:A}
\end{equation}
Unlike the mode-counting density of states (DOS) $\rho(\omega)$, which counts each mode equally, $A(\omega)$ weights each mode by the inverse mass, so it integrates to $\sum_s c_s/m_s$ and is proportional to $\rho(\omega)$ only when all masses are equal~\cite{Elliott1974}. 

\subsection{Single-site approximations}
\label{sec:single_site}

Single-site approximations include scattering from only one site at a time, making $\Sigma$ site-diagonal and momentum-independent, and therefore we denote $\Sigma(\mathbf q, \omega) \rightarrow \Sigma$. Consequently, the reference and effective-medium Green's functions enter only through their on-site blocks $d_0=\bigl[D_0\bigr]_{\ell\ell}$ and $d_e=\bigl[D_e\bigr]_{\ell\ell}$. Translational invariance makes these blocks independent of $\ell$, and they may be evaluated as Brillouin-zone averages:
\begin{align}
    d_0(\omega)&=\frac{1}{N}\sum_{\mathbf q}\bigl[m_0(\omega^2+i\eta)-\Phi_{\mathbf q}\bigr]^{-1},\nonumber\\
    d_e(\omega)&=\frac{1}{N}\sum_{\mathbf q}\bigl[m_0(\omega^2+i\eta)-\Phi_{\mathbf q}-\Sigma\bigr]^{-1},
    \label{eq:d0_de}
\end{align}
where $\Phi_{\mathbf q}$ is the $3\times3$ Fourier-transformed force-constant matrix and $\eta>0$ is a numerical regularizer added to $\omega^2$. When the site has cubic symmetry, as in the model and the alloys of this work, $d_0$, $d_e$, and $\Sigma$ are proportional to the unit matrix, so the single-site equations presented below reduce to scalar equations. 

For a crystal with $n$ atoms per primitive cell, $\Phi_{\mathbf q}$ is a $3n\times3n$ matrix. When mass disorder is confined to one sublattice, the reference crystal retains the masses of the ordered sublattices, while $d_0$ and $d_e$ denote the $3\times3$ on-site blocks projected onto the disordered sublattice. The single-site equations below then retain the same form. When several sublattices are disordered, each has its own self-energy and single-site condition, and these conditions are coupled through the effective medium. This multisublattice CPA was formulated within multiple-scattering theory by Pindor \emph{et al.}~\cite{Pindor1983} and later extended to clusters in Ref.~\cite{Marmodoro2013}.

\subsubsection{The independent-scattering approximation (ISA) and the average \texorpdfstring{$T$}{T}-matrix approximation (ATA)}
Both the ISA and the ATA describe disorder scattering through the configurationally averaged single-site $t$ matrix,
\begin{equation}
    \langle t\rangle=\sum_s c_s t_s,
    \qquad
    t_s=v_s\bigl[\id-d_0v_s\bigr]^{-1},
    \label{eq:tavg}
\end{equation}
where $v_s$ is the mass perturbation of species $s$, Eq.~\eqref{eq:vs}, and $t_s$ sums all repeated scattering from a site occupied by species $s$ and embedded in the reference crystal.  The ISA \cite{Foldy1945,Lagendijk1996,vanRossum1999} identifies the self-energy directly with the averaged $t$ matrix:
\begin{equation}
    \Sigma_{\rm ISA}=\langle t\rangle,
    \label{eq:ISA}
\end{equation}
Some authors refer to Eq. \ref{eq:ISA} as the ATA~\cite{Yonezawa1973,Morawetz2018}, but the conventional ATA~\cite{Korringa1958,Beeby1964,Schwartz1971,Economou2006} takes a different form, obtained from the exact relation $\Sigma=\langle T\rangle[\id+D_0\langle T\rangle]^{-1}$ between the self-energy and the averaged $T$ matrix by replacing the whole-crystal $\langle T\rangle$ and $D_0$ with their single-site counterparts $\langle t\rangle$ and $d_0$,
\begin{equation}
    \Sigma_{\rm ATA}=\langle t\rangle\bigl[\id+d_0\langle t\rangle\bigr]^{-1}.
    \label{eq:ATA}
\end{equation}
Both the ISA and ATA depend on the choice of the reference mass $m_0$. The ISA double counts repeated scattering off a single site, which the ATA removes. For a binary alloy of species A and B, the ATA is exact at both ends of the concentration range, $c_B\to0$ and $c_B\to1$, for any reference mass, whereas the ISA about $m_0=m_A$ is exact only at $c_B\to0$. 

The above formulations should be distinguished from the $T$-matrix approximation (TMA), often used for phonon--defect scattering in thermal-transport calculations~\cite{Mingo2010,Thebaud2020}. The TMA computes the exact $T$ matrix of one defect, whether a single site or a cluster of sites, embedded in a reference crystal, and treats the defects as independent scatterers whose rates add in proportion to their concentrations~\cite{Mingo2010,Katcho2014}. When the defects are single mass-substituted sites in the virtual crystal, as in Ref.~\cite{Thebaud2020}, the TMA rates are those of the ISA about $m_{\rm VCA}$ [Eq.~\eqref{eq:taus}]~\cite[Sec.~S2\,B]{supplementary}.

\subsubsection{Coherent potential approximation (CPA)}

The CPA~\cite{Soven1967,DWTaylor1967,Elliott1974} is the most accurate single-site approximation~\cite{Economou2006}. It sums all repeated scattering off one site in a self-consistent medium and is equivalent to the self-consistent ATA~\cite{Economou2006,Schwartz1971}. The resulting Green's function is causal, and the CPA can be viewed as the noninteracting disorder analogue of dynamical mean-field theory~\cite{Vlaming1992,Janis1991,Georges1996,Vollhardt2012}. Unlike the ISA and ATA, the CPA result does not depend on the reference mass $m_0$~\cite{Elliott1974}.

To formulate the CPA self-consistency condition, we isolate one site from the effective medium. Removing the self-energy at that site defines the cavity Green's function $d_{\rm cav}$, which is related to $d_e$ by the Dyson equation,
\begin{equation}
    d_{\rm cav}^{-1}=d_e^{-1}+\Sigma,
    \label{eq:cavity}
\end{equation}
and placing an atom of species $s$ in the cavity yields the on-site Green's function $d_s=[d_{\rm cav}^{-1}-v_s]^{-1}$. The CPA requires the average of $d_s$ over species to equal the on-site Green's function of the medium,
\begin{equation}
    d_e=\sum_s c_s\,d_s,
    \label{eq:cpa_condition}
\end{equation}
which is equivalent to requiring that an atom embedded in the medium produce no further scattering on average, i.e., that the average $t$ matrix relative to the medium vanishes~\cite{Soven1967,Velick1968}. For a binary alloy of species A and B, with masses $m_A$ and $m_B$ and concentrations $1-c_B$ and $c_B$, and with reference mass $m_0=m_{\rm VCA}$, Eq.~\eqref{eq:cpa_condition} can be solved for $\Sigma_{\rm CPA}$ in closed form~\cite{Velick1968}\cite[Sec.~S2\,A]{supplementary},
\begin{equation}
\begin{split}
    \Sigma_{\rm CPA}={}&c_B(1-c_B)\,(m_A-m_B)^2\,\omega^4\,d_{\rm cav}\\
    &\times\bigl[1-(1-2c_B)\,(m_A-m_B)\,\omega^2\,d_{\rm cav}\bigr]^{-1},
\end{split}
    \label{eq:cpa_closed}
\end{equation}
which is iterated together with Eqs.~\eqref{eq:d0_de} and \eqref{eq:cavity} to convergence. 

\subsection{Cluster corrections}
\label{sec:cluster}

Single-site approximations treat the scattering at different sites as uncorrelated, so their self-energy is local and momentum-independent. Cluster methods restore these correlations within a group of $N_c$ sites embedded in an effective medium, either in real space, as in the embedded cluster method (ECM), or in momentum space, as in the dynamical cluster approximation (DCA). In this section, bold matrices such as $\mathbf D_\gamma$ are $3N_c\times3N_c$ and act on the cluster sites, and $\gamma$ labels the configuration of a cluster.

\subsubsection{Embedded cluster method (ECM)}
The ECM places a cluster of real atoms in the converged CPA medium and solves the scattering inside the cluster exactly~\cite{Gonis1977,MylesDow1979,Gonis1992}. The medium is not updated, so the ECM is a one-shot correction to the CPA. For a cluster with configuration $\gamma=(s_0,s_1,\ldots)$, where $s_\ell$ is the species on cluster site $\ell$, the cluster Green's function is
\begin{equation}
    \mathbf D_\gamma=\bigl[\mathbf D_e^{-1}-\mathbf W_\gamma\bigr]^{-1},\qquad
    [\mathbf W_\gamma]_{\ell\ell'}=\delta_{\ell\ell'}\bigl(v_{s_\ell}-\Sigma_{\rm CPA}\bigr),
    \label{eq:ecm}
\end{equation}
where $\mathbf W_\gamma$ is the cluster perturbation relative to the CPA medium, $\Sigma_{\rm CPA}$ is the converged CPA self-energy of Sec.~\ref{sec:single_site}, and $v_{s_\ell}$, Eq.~\eqref{eq:vs}, is the mass perturbation at cluster site $\ell$. The matrix $\mathbf D_e$ is the CPA Green's function projected onto the cluster sites, and the $3\times3$ block between sites $\ell$ and $\ell'$ is $[\mathbf D_e]_{\ell\ell'}=d_e(\mathbf R_\ell-\mathbf R_{\ell'})$, where $\mathbf R_\ell$ is the lattice vector of site $\ell$. The real-space medium Green's function is obtained from the Brillouin-zone sum in Eq.~\eqref{eq:d0_de} as:
\begin{equation}
    d_e(\mathbf R)
    =\frac{1}{N}
    \sum_{\mathbf q}
    e^{i\mathbf q\cdot\mathbf R}
    \bigl[
        m_0(\omega^2+i\eta)
        -\Phi_{\mathbf q}
        -\Sigma_{\rm CPA}
    \bigr]^{-1}.
    \label{eq:de_R}
\end{equation}
At $\mathbf R=\mathbf 0$, this expression reduces to the on-site block $d_e$ in Eq.~\eqref{eq:d0_de}.

We consider clusters consisting of a central site, labeled $0$, and the first one to four neighbor shells. The ECM displacement spectral density is computed from the central-site block $[\mathbf D_\gamma]_{00}$, averaged over the configurations of the cluster~\cite{GonisFreeman1984},
\begin{equation}
    d_{\rm ECM}=\langle [\mathbf D_\gamma]_{00} \rangle =\sum_\gamma P(\gamma)\,[\mathbf D_\gamma]_{00},
    \label{eq:ecm_avg}
\end{equation}
where $P(\gamma)$ is the probability of configuration $\gamma$. For statistically independent site occupations, $P(\gamma)=\prod_\ell c_{s_\ell}$, where $c_{s_\ell}$ is the concentration of the species occupying cluster site $\ell$; the average is enumerated or sampled as described in Sec.~S9 of the Supplemental Material~\cite{supplementary}.

The ECM yields a causal $A(\omega)$, but the momentum-resolved and self-consistent extensions do not preserve causality. Periodizing the cluster correction produces negative spectral weight~\cite[Sec.~S3\,A]{supplementary}, while imposing self-consistency on the central site, the self-consistent central-site approximation~\cite{Butler1973}, produces noncausal solutions~\cite[Sec.~S3\,B]{supplementary}. We therefore use the DCA for momentum-resolved quantities.

\subsubsection{Dynamical cluster approximation (DCA)}
\label{sec:dca}

The DCA extends the CPA by incorporating nonlocal correlations using finite-size clusters defined in momentum space. The Brillouin zone is partitioned into $N_c$ patches centered at cluster momenta $\mathbf K$, and the self-energy is taken to be constant within each patch. The $\mathbf{K}$ patches and the value of $N_c$ are chosen to preserve the point-group symmetry of the lattice. The DCA reduces to the CPA at $N_c=1$ and becomes exact as $N_c\to\infty$, and the DCA Green's functions and self-energies are causal at every $N_c$~\cite{Hettler1998,Hettler2000,Jarrell2001}.

We adapt the disorder formulation of Ref.~\cite{Jarrell2001} to lattice vibrations by replacing the electronic Green's function with the displacement Green's function in Eq.~\eqref{eq:D} and the site potential with the mass perturbation $v_s$ in Eq.~\eqref{eq:vs}. Each of the $N$ momenta in the mesh of Eq.~\eqref{eq:d0_de} is assigned to the nearest cluster momentum and written as $\mathbf q=\mathbf K+\tilde{\mathbf q}$, where $\tilde{\mathbf q}$ measures the distance from the patch center $\mathbf K$. Each patch contains $N/N_c$ momenta. At each $\mathbf K$, momentum-space quantities such as $\bar D(\mathbf K,\omega)$ are $3\times3$ matrices and are denoted by capital letters. Their transforms to the cluster-site basis are denoted by bold $3N_c\times3N_c$ matrices. With this notation, the self-consistency loop is:

\begin{enumerate}
  \item Start with an initial guess for the coarse-grained self-energy $\bar{\Sigma}(\mathbf{K},\omega)$ at each $\mathbf{K}$ corresponding to the $N_c$ patches.

  \item Compute the coarse-grained Green's function at each $\mathbf{K}$:
  \begin{equation}
      \bar{D}(\mathbf{K},\omega) = \frac{N_c}{N}\sum_{\tilde{\mathbf q}}\bigl[m_0(\omega^2+i\eta)-\Phi_{\mathbf{K}+\tilde{\mathbf q}}-\bar{\Sigma}(\mathbf{K},\omega)\bigr]^{-1},
      \label{eq:dca_cg}
  \end{equation}
  where $\tilde{\mathbf q}$ runs over the fine momenta of patch $\mathbf{K}$.

  \item Construct the cavity (cluster-excluded) Green's function at each $\mathbf{K}$. This is the cluster analogue of Eq.~\eqref{eq:cavity},
  \begin{equation}
      \mathcal{D}_{\rm cav}^{-1}(\mathbf{K},\omega) = \bar{D}^{-1}(\mathbf{K},\omega) + \bar{\Sigma}(\mathbf{K},\omega).
      \label{eq:dca_cav}
  \end{equation}

  \item Fourier transform the block-diagonal cavity Green's function $\mathcal{D}_{\rm cav}(\mathbf K,\omega)$ from the cluster-momentum basis to the $N_c$ cluster sites,
  \begin{equation}
      [\bm{\mathcal D}_{\rm cav}(\omega)]_{\ell\ell'}=\frac{1}{N_c}\sum_{\mathbf K}e^{i\mathbf K\cdot(\mathbf R_\ell-\mathbf R_{\ell'})}\,\mathcal D_{\rm cav}(\mathbf K,\omega).
      \label{eq:dca_ft}
  \end{equation}

  \item Sample $N_{\rm config}$ cluster configurations by assigning each site $\ell$ a species $s_\ell$ independently with probability $c_{s_\ell}$, and average the resulting cluster Green's function,
  \begin{equation}
      \mathbf D_{\rm cl} = \bigl\langle\bigl[\bm{\mathcal D}_{\rm cav}^{-1}-\mathbf V_\gamma\bigr]^{-1}\bigr\rangle,
      \label{eq:dca_cluster}
  \end{equation}
  where $\mathbf V_\gamma$ is diagonal, with entry $v_{s_\ell}$ on the three coordinates of cluster site $\ell$. 

  \item Transform $\mathbf D_{\rm cl}$ back to momentum space, inverting Eq.~\eqref{eq:dca_ft}, to obtain $D_{\rm cl}(\mathbf K,\omega)$, and update the coarse-grained self-energy,
  \begin{equation}
      \bar{\Sigma}(\mathbf{K},\omega) = \mathcal{D}_{\rm cav}^{-1}(\mathbf{K},\omega) - D_{\rm cl}^{-1}(\mathbf{K},\omega).
      \label{eq:dca_update}
  \end{equation}

  \item Repeat steps 2--6 until $\bar{\Sigma}$ converges. Each iteration costs of order $N_{\rm config}N_c^3$ per frequency.  
\end{enumerate}

Because the DCA self-energy is constant within each $\mathbf K$ patch, the phonon spectral function in Eq.~\eqref{eq:B} is discontinuous at the patch boundaries. We smooth these discontinuities by interpolating the converged $\bar\Sigma(\mathbf K,\omega)$ onto the finer $\mathbf q$ mesh using a periodic cubic spline. This interpolation is applied only in post-processing and does not preserve causality by construction. In our calculations this interpolation produces small negative spectral weight at a few momenta at the band edges, but this occurs outside the frequency ranges in which linewidths are fitted, so the extracted linewidths are unaffected~\cite[Sec.~S4\,A]{supplementary}. An alternative implementation, not used here, is DCA$^{+}$, in which a lattice self-energy that is continuous in momentum is determined within the self-consistency loop, mitigating the cluster-shape dependence of the DCA and improving the convergence with cluster size~\cite{Staar2013}.

Like the other Green's-function approximations, the self-consistent medium of steps 1--7 is built from the displacement Green's function, so the imaginary part corresponds to the displacement spectral density of Eq.~\eqref{eq:A}. The mode-counting DOS $\rho(\omega)$, which normalizes to the number of degrees of freedom in the unit cell, is instead obtained from $M^{1/2}DM^{1/2}$. We obtain $\rho(\omega)$ from the converged medium by repeating the configuration average of step 5 with the cluster masses as weights, which gives the mass-weighted cluster Green's function
\begin{equation}
    \mathbf D_\rho=\bigl\langle(\mathbf M_\gamma)^{1/2}\bigl[\bm{\mathcal D}_{\rm cav}^{-1}-\mathbf V_\gamma\bigr]^{-1}(\mathbf M_\gamma)^{1/2}\bigr\rangle,
    \label{eq:dca_modecount}
\end{equation}
where $\mathbf M_\gamma$ is the diagonal mass matrix of cluster configuration $\gamma$, and then
\begin{equation}
    \rho(\omega)=-\frac{2\omega}{3\pi N_c}\,\Imag\,\Tr\,\mathbf D_\rho.
    \label{eq:dca_g}
\end{equation}
This calculation uses the converged $\bm{\mathcal D}_{\rm cav}$ and the same configurations as step 5, but the result is not fed back into the self-consistency loop and therefore does not alter the medium. For $N_c=1$, Eq.~\eqref{eq:dca_modecount} reduces to $\sum_s c_s m_s d_s$, where $d_s$ is the on-site Green's function of a species-$s$ atom in the CPA medium from Eq.~\eqref{eq:cpa_condition}. 

The DCA has been applied to mass-disordered phonons before by Mondal \emph{et al.}~\cite{Mondal2017,Mondal2019,Mondal2026} with a different aim than the present work. Their focus is Anderson localization, for which they apply the DCA and its typical-medium extension to obtain the averaged and the typical density of states. The first of these papers treats the single-polarization model of Sec.~\ref{sec:model} at mass ratios 2 and 3.3~\cite{Mondal2017}; the later papers add force-constant disorder~\cite{Mondal2019} and several phonon branches~\cite{Mondal2026}. However, the self-consistency loop in the aforementioned papers differs from steps 1--7 of the present work, where Eq.~\eqref{eq:dca_modecount} is used in step 5 for every iteration. Therefore, their self-energy from step 6 is extracted from $\mathbf D_\rho$ instead of $\mathbf D_{\rm cl}$ and the medium itself is built from the mode-counting rather than the displacement Green's function. This procedure changes the fixed point at every $N_c$. As a result, their $N_c=1$ limit is not the CPA of Soven and Taylor~\cite{Soven1967,DWTaylor1967}, but instead a different single-site medium. We establish this analytically and confirm it numerically on the mass-disordered model. The $N_c=1$ spectra in Ref.~\cite{Mondal2017} exhibit substantial errors across the spectrum, but we demonstrate that these errors are largely removed in the usual CPA~\cite[Sec.~S5]{supplementary}.  

\subsection{Numerically exact methods}
\label{sec:exact}

\subsubsection{Exact diagonalization (ED)}

ED provides a numerically exact solution for each finite disordered supercell. For a supercell of $N$ sites, the species are assigned to the sites at random with the number of sites of species $s$ fixed at $c_sN$, so that every supercell has the nominal composition. Diagonalizing the mass-reduced stiffness matrix $M^{-1/2}\Phi M^{-1/2}$ gives the eigenfrequencies $\omega_j$ and orthonormal eigenvectors $\xi_j$. The results over multiple supercell sizes and multiple disorder configurations are combined and averaged to construct the displacement spectral density of Eq.~\eqref{eq:A}, where each mode $j$ is weighted by $\sum_\ell|\xi_{\ell,j}|^2/m_\ell$ and the Dirac delta functions are approximated as Lorentzians in $\omega^2$. The mode-counting DOS, on the other hand, can be evaluated by discarding the aforementioned factor and weighting each mode equally. 

\subsubsection{Supercell phonon unfolding (SPU)}

SPU adds momentum resolution to ED by projecting the modes of a disordered supercell onto the Bloch modes of a clean reference crystal~\cite{Allen2013,Thebaud2020}. A supercell containing $N$ sites, denoted the primitive disordered cell, is repeated periodically $N_{\rm sc}$ times with identical disorder, forming a crystal of $N_{\rm sc}N$ sites. The modes are labeled by one of the $N_{\rm sc}$ supercell momenta $\mathbf Q$ and a branch index $J=1,\ldots,3N$. Increasing $N_{\rm sc}$ introduces no additional disorder but improves the momentum sampling, increasing the number of primitive-cell momenta from $N$ to $N_{\rm sc}N$. However, increasing $N_{\rm sc}$ reveals weak folding artifacts caused by the periodic repetition of the finite disordered cell, most visible at low frequency. The clean reference crystal has three branches labeled by $j$ at each of the $N_{\rm sc}N$ primitive-cell momenta $\mathbf q$. Each $\mathbf q$ maps onto an equivalent momentum $\mathbf Q(\mathbf q)$ in the smaller supercell Brillouin zone. Projecting the reference mode $(\mathbf q,j)$ onto the supercell modes gives the SPU spectral function of branch $j$:
\begin{equation}
    B_j(\mathbf q,\omega)
    =\sum_J
    \bigl|C_J(\mathbf qj)\bigr|^2
    \delta\bigl(\omega-\omega_{\mathbf Q(\mathbf q)J}\bigr),
    \label{eq:spu}
\end{equation}
where $C_J(\mathbf qj)$ is the overlap between the reference mode $(\mathbf q,j)$ and the corresponding supercell mode $(\mathbf Q(\mathbf q),J)$:
\begin{equation}
    C_J(\mathbf qj)
    =\frac{1}{\sqrt N}
    \sum_{\alpha,\,\ell\in{\rm SC}}
    e^{-i\mathbf q\cdot\mathbf R_\ell}
    \bigl(e^\alpha_{\mathbf qj}\bigr)^*
    \frac{\xi^\alpha_{\ell,\mathbf Q(\mathbf q)J}}{\sqrt{m_\ell}}.
    \label{eq:spu_projection}
\end{equation}
Here, $\omega_{\mathbf QJ}$ and $\xi_{\mathbf QJ}$ are the eigenfrequency and mass-reduced eigenvector of supercell mode $(\mathbf Q,J)$, and $\xi^\alpha_{\ell,\mathbf QJ}$ is the component of $\xi_{\mathbf QJ}$ on atom $\ell$ along Cartesian direction $\alpha$. The eigenvector of the clean reference system is denoted $e_{\mathbf qj}$. The sum in Eq.~\eqref{eq:spu_projection} runs over the $N$ atoms of the primitive disordered cell, with the sites labeled by $\ell$ and the three Cartesian directions labeled by $\alpha$. The $\mathbf R_\ell$ and $m_\ell$ denote the position and mass of the atom at site $\ell$. Equation~\eqref{eq:spu} is a discrete sum of delta functions, which implies that the delta functions have been approximated by a finite-width function.  The delta functions are replaced by Lorentzians with a fixed width in $\omega$.  Equation~\eqref{eq:spu} is evaluated for multiple disordered configurations and then averaged in order to obtain the final SPU spectral function. 

The factor $1/\sqrt{m_\ell}$ in Eq.~\eqref{eq:spu_projection} converts the mass-reduced eigenvectors to physical displacements. The $B_j$ in Eq.~\eqref{eq:spu} is the branch-projected phonon spectral function of Eq.~\eqref{eq:B}, and summing over branches and averaging over $\mathbf q$ gives the displacement spectral density of Eq.~\eqref{eq:A}. If the mass factor is omitted, then the corresponding Eq.~\eqref{eq:spu_projection} computes the mode-counting DOS instead. The unfolding formula of Refs.~\cite{Thebaud2020,Thebaud2022} includes the same mass factor $1/\sqrt{m_\ell}$ and differs from Eq.~\eqref{eq:spu_projection} only by a constant factor of $m_0$ in the weight, which only rescales the spectral weight but does not affect the peak positions or widths.

\subsection{Phonon linewidths}
\label{sec:lifetimes}
For a well-defined quasiparticle peak in the spectral function $B(\mathbf q,\omega)$, the lifetime $\tau$ is defined by the decay of the Green's function in time, which is proportional to $e^{-t/2\tau}$~\cite[Sec.~8.2]{Mahan2013}. When the peak is Lorentzian, the quasiparticle frequency is the center of the Lorentzian and the inverse lifetime $\tau^{-1}$ is its full width at half maximum (FWHM). We refer to $\tau^{-1}$ as the phonon linewidth, which can be extracted in two ways: from the self-energy or by numerically fitting the spectral peak.

\subsubsection{Self-energy estimates for the phonon linewidth}

The self-energy approach to extracting phonon linewidths expands the self-energy near the peak of the spectral function and, up to linear order, gives the linewidth in closed form. We define three estimates that retain successively more terms of this expansion.

Projecting Eq.~\eqref{eq:B} onto the eigenvector $e_{\mathbf qj}$ of the clean reference system with mass $m_0$ defines the branch spectral function
\begin{equation}
    B_j(\mathbf q,\omega)
    =-\frac{2\omega}{\pi}\,
    \Imag\,
    e^\dagger_{\mathbf qj}
    \bigl[m_0\omega^2-\Phi_{\mathbf q}-\Sigma(\mathbf q,\omega)\bigr]^{-1}
    e_{\mathbf qj}.
    \label{eq:B_proj}
\end{equation}
When disorder does not appreciably mix branch $j$ with the other branches, Eq.~\eqref{eq:B_proj} reduces to
\begin{equation}
    B_j(\mathbf q,\omega)
    =-\frac{2\omega}{\pi m_0}\,
    \Imag\,
    \frac{1}{
        \omega^2-(\omega_{\mathbf qj})^2
        -\Sigma_j(\mathbf q,\omega)/m_0
    },
    \label{eq:B_branch}
\end{equation}
where $\omega_{\mathbf qj}$ is the branch frequency of the clean reference crystal of mass $m_0$ and $\Sigma_j=e_{\mathbf qj}^\dagger\Sigma e_{\mathbf qj}$ is the self-energy acting on branch $j$. The no-mixing condition is automatically satisfied for the model, which has one displacement per site, and for the single-site approximations in cubic systems, where $\Sigma$ is proportional to the unit matrix. For the DCA, Eq.~\eqref{eq:B_branch} remains appropriate for a well-separated branch, where branch mixing is weak. When the mixing is significant, the linewidth must instead be obtained from the full matrix spectral function in Eq.~\eqref{eq:B}.

The renormalized frequency $\widetilde{\omega}_{\mathbf qj}$ is defined by setting the real part of the denominator in Eq.~\eqref{eq:B_branch} to zero, solving $\omega^2 -(\omega_{\mathbf qj})^2 - \Real\Sigma_j(\mathbf q,\omega)/m_0 = 0$ for $\omega$. If the imaginary part of the self-energy is constant across the peak, $\widetilde{\omega}_{\mathbf qj}$ is the quasiparticle frequency.

At zeroth order, we evaluate both the real and imaginary parts of the self-energy at $\widetilde{\omega}_{\mathbf qj}$ and treat them as constant across the peak. The resulting line shape is a Lorentzian in $\omega^2$ multiplied by the prefactor $\omega$ in Eq.~\eqref{eq:B_branch}. For a narrow peak, with a width much smaller than $\widetilde{\omega}_{\mathbf qj}$, the prefactor $\omega$ is approximately constant across the peak and $\omega^2-(\widetilde{\omega}_{\mathbf qj})^2\simeq2\widetilde{\omega}_{\mathbf qj}(\omega-\widetilde{\omega}_{\mathbf qj})$. Therefore, the line shape is a Lorentzian in $\omega$ centered at $\widetilde{\omega}_{\mathbf qj}$, and the corresponding linewidth is the width function of Ref.~\cite[Sec.~VIII.9]{Maradudin1971},
\begin{equation}
    \tauz
    =
    -\frac{\Imag\Sigma_j(\mathbf q,\widetilde{\omega}_{\mathbf qj})}
    {m_0\widetilde{\omega}_{\mathbf qj}}.
    \label{eq:taus}
\end{equation}

At first order, we retain the linear frequency dependence of $\Real\Sigma_j(\mathbf q,\omega)$ about the renormalized frequency $\widetilde{\omega}_{\mathbf qj}$ while evaluating $\Imag\Sigma_j(\mathbf q,\omega)$ at $\widetilde{\omega}_{\mathbf qj}$. This introduces the quasiparticle weight
\begin{equation}
    Z_{\mathbf qj}
    =
    \left[
        1-
        \frac{\partial\bigl[\Real\Sigma_j(\mathbf q,\omega)/m_0\bigr]}
        {\partial\omega^2}
    \right]_{\omega=\widetilde{\omega}_{\mathbf qj}}^{-1}.
    \label{eq:Z}
\end{equation}
For a narrow peak, the line shape remains a Lorentzian in $\omega$ centered at $\widetilde{\omega}_{\mathbf qj}$, and the linewidth is
\begin{equation}
    \tauo=Z_{\mathbf qj}\tauz.
    \label{eq:GammaZ}
\end{equation}
At low frequency, both $\tauz$ and $\tauo$ retain the Rayleigh $\omega^4$ law at leading order. The zeroth-order estimate $\tauz$ is often taken as the inverse lifetime in studies of disordered phonons. The $T$-matrix and golden-rule rates of Ref.~\cite{Thebaud2020} have this form. However, as shown in the expansion above, $\tauz$ neglects the variation of $\Real\Sigma$ across the peak. The first-order estimate $\tauo$ includes this variation through the quasiparticle weight $Z$, as is standard for electronic quasiparticles~\cite[Sec.~8.2, Eqs.~(8.116)--(8.123)]{Mahan2013}.  In the phonon literature, the quasiparticle-weight correction is used for electron quasiparticles dressed by phonons~\cite[Eq.~(173)]{Giustino2017}, in quasi-phonon treatments of the electron--phonon problem~\cite{Stefanucci2023,Marini2024}, in studies of anharmonic phonons~\cite{DiLucente2026}, and in the theory of impurity-resonance widths [Eq.~(8.4.25b) of Ref.~\cite{Maradudin1971} and Secs.~24c and 30e of Ref.~\cite{Bilz1984}]. 

The expansion can be continued beyond $Z$. If we retain the linear frequency dependence of both $\Real\Sigma_j(\mathbf q,\omega)$ and $\Imag\Sigma_j(\mathbf q,\omega)$ about the renormalized frequency $\widetilde{\omega}_{\mathbf qj}$, the line shape of a narrow peak becomes a Lorentzian in $\omega$ multiplied by a linear function of $\omega$. The width of the Lorentzian corresponds to the linewidth, given as
\begin{equation}
    \taut=\Real\mathcal{Z}_{\mathbf qj}\tauz,
    \label{eq:tau2}
\end{equation}
where $\mathcal{Z}_{\mathbf qj}$ is the quasiparticle weight of Eq.~\eqref{eq:Z} evaluated with the full self-energy $\Sigma_j$ in place of $\Real\Sigma_j$~\cite[Sec.~5.8.1]{Mahan2013},
\begin{equation}
    \mathcal{Z}_{\mathbf qj}=\left[
        1-\frac{\partial\bigl[\Sigma_j(\mathbf q,\omega)/m_0\bigr]}{\partial\omega^2}
    \right]^{-1}_{\omega=\widetilde{\omega}_{\mathbf qj}}.
    \label{eq:Z2}
\end{equation}
The Lorentzian of Eq.~\eqref{eq:tau2} is not centered at $\widetilde{\omega}_{\mathbf qj}$, but at
\begin{equation}
    (\widetilde{\omega}_{\mathbf qj}')^2
    =(\widetilde{\omega}_{\mathbf qj})^2
    +\Imag\mathcal Z_{\mathbf qj}\,\widetilde{\omega}_{\mathbf qj}\tauz .
    \label{eq:center}
\end{equation}
The estimate $\taut$ is therefore the linewidth of the quasiparticle with frequency $\widetilde{\omega}_{\mathbf qj}'$~\cite[Sec.~S6\,A]{supplementary}. Expressions of the same form as Eqs.~\eqref{eq:tau2} and \eqref{eq:center} follow from the complex quasiparticle energy used for $d$-hole lifetimes in copper within the $GW$ approximation [Eqs.~(3)--(5) of Ref.~\cite{Marini2002}].

\subsubsection{Numerical peak fitting} 
Numerical peak fitting is another key approach for extracting phonon linewidths, and this procedure has been executed
in numerous studies of phonon lifetimes \cite{Kamitakahara1974,Ghosh2002,Thebaud2020,Thebaud2022,Xiao2023094303}.

We numerically fit each peak of $B_j(\mathbf q,\omega)$, given by Eq.~\eqref{eq:B_proj} for the Green's-function approximations and by Eq.~\eqref{eq:spu} for SPU. We use a Lorentzian in $\omega$ multiplied by a linear prefactor as the fitting function
\begin{equation}
    f(\omega)=(a\omega+b)\,\frac{1}{\pi}\frac{\taufit/2}{(\omega-\omfit)^2+(\taufit/2)^2},
    \label{eq:fit}
\end{equation}
where $a$, $b$, $\omfit$, and $\taufit$ are fitting parameters, with $\omfit$ giving the quasiparticle frequency and $\taufit$, the width of the Lorentzian, giving the inverse lifetime. Because the linear prefactor makes the peak asymmetric, the FWHM of $f(\omega)$ generally differs from $\taufit$. We use $\taufit$ because the width of the Lorentzian determines the decay rate of the Green's function, whereas the prefactor changes the line shape without changing the decay rate. Equation~\eqref{eq:fit} is the functional form corresponding to $\taut$, and the same form is used in Ref.~\cite{Thebaud2020} for their SPU lifetime results. Fitting instead to a related form, obtained from the approximations of $\taut$ without the narrow-peak approximation, changes the fitted linewidths by a median of less than 1\%~\cite[Sec.~S6\,A]{supplementary}. Further details of the fitting procedure, including the frequency range about the peak, the treatment of overlapping peaks, and the criterion for discarding unresolved peaks, can be found in Sec.~S6\,B of the Supplemental Material~\cite{supplementary}.

\section{Mass-disordered model}
\label{sec:model}
We first test all methods on the mass-disordered model of Ref.~\cite{Thebaud2020}, which connects our results to published $T$-matrix and SPU calculations. The model is a simple-cubic lattice with one displacement per site, nearest-neighbor springs $\gamma$, and site masses drawn independently as $m_A$ with probability $1-c_B$ and $m_B$ with probability $c_B$. We consider the strongly disordered case of Ref.~\cite{Thebaud2020} with $c_B=0.5$ and $m_B=4m_A$. Frequencies are reported in units of $\sqrt{\gamma/m_A}$. The clean $m_A$ and $m_B$ lattices have frequency band edges $\sqrt{12}$ and $\sqrt{3}$. We present an overview of the numerically exact solution and compare all methods on three observables: the displacement spectral density of Eq.~\eqref{eq:A}, the phonon spectral function of Eq.~\eqref{eq:B}, and the acoustic-like linewidths of Sec.~\ref{sec:lifetimes}. Convergence tests are given in Sec.~S10 of the Supplemental Material~\cite{supplementary}.

\subsection{Numerically exact solutions and the persistent impurity mode (PIM)}
\label{sec:exact_pim}
We begin by exploring the broad features of the numerically exact solutions of the mass-disordered model, and provide an understanding of the anomalous peak previously observed in Ref.~\cite{Thebaud2020}. The phonon spectral function from the SPU method and the displacement spectral density from ED are provided in Fig.~\ref{fig:model_spectral}(a) and   Fig.~\ref{fig:model_density}(a), respectively, consistent with the results in Ref.~\cite{Thebaud2020}. The strong disorder substantially perturbs the phonons, splitting the spectrum into a lower quasiparticle band and a strongly broadened upper band. The light-species projection (blue curve) shows that the lower band is dominated by the heavy species and the upper band by the light species (see Fig.~\ref{fig:model_density}(a)).  A notable feature is the sharp peak in the upper band located at $\omega = 2.479$, which we refer to as the persistent impurity mode (PIM). Peaks of this kind were observed in earlier exact numerical spectra of mass-disordered chains and lattices, and attributed to vibrations of the light atoms in a local environment of heavy atoms~\cite{Dean1972,PaytonVisscher1967,PaytonVisscher1967b}. Our results are consistent with this interpretation, and we show that the peak can be understood from the single-impurity problem. 

We proceed by demonstrating that the frequency of the PIM closely matches that of a single light atom embedded in a crystal of heavy atoms, which can be solved analytically~\cite{Lifshitz1956,Montroll1955,DawberElliott1963,Maradudin1971,Economou2006}. Consider an impurity of mass $m_i$ substituted into a clean host of mass $m_0$, with the force constants unchanged. The exact single-site $t$ matrix is $t_i=v_i[\id-d_0v_i]^{-1}$ where $v_i=(m_0-m_i)\omega^2$ and $d_0$ is the on-site Green's function of the clean host. Discrete impurity states correspond to poles of $t_i$, and the impurity-state frequency $\omega_{\rm im}$ satisfies:
\begin{equation}
    \det\bigl[\id-v_i\,d_0(\omega_{\rm im})\bigr]=0.
    \label{eq:impurity_pole}
\end{equation}
Equation~\eqref{eq:impurity_pole} does not have a solution within the host band, where $d_0$ has a nonzero imaginary part. Nevertheless, the determinant may become close to zero, producing a resonance with enhanced spectral weight near the impurity that remains coupled to the extended host modes~\cite{Economou2006}. Above the band, $d_0$ is real and positive, so a pole is possible only if $v_i>0$, or equivalently $m_i<m_0$. If the mass contrast is sufficiently large, Eq.~\eqref{eq:impurity_pole} has a solution at $\omega_{\rm im}$ above the band. The corresponding mode is localized, with an amplitude that decays exponentially away from the impurity~\cite{Economou2006}. Solving Eq.~\eqref{eq:impurity_pole} for the model, with $m_A$ as the light impurity embedded in the heavier $m_B$ host, yields $\omega_{\rm im}=2.514$, which is 1.4\% above the peak frequency from the ED $A(\omega)$ in Fig.~\ref{fig:model_density}(a). We further show that the ED peak frequency moves closer to $\omega_{\rm im}$ as the light species is diluted~\cite[Sec.~S7\,A]{supplementary}, which is why we refer to this peak as a persistent impurity mode. Despite the fact that the system is very far from the dilute regime, the signature of the impurity survives in the spectrum. Interestingly, the CPA quantitatively describes most aspects of the spectral function to an impressive accuracy, but the CPA \emph{qualitatively} fails to capture the PIM (see Figs.~\ref{fig:model_density}(a) and \ref{fig:model_spectral}(d)), demonstrating that the PIM is a nonlocal feature which will require a method beyond the single-site approximations.

\subsection{Displacement spectral density}
\label{sec:model_density}

\begin{figure}[t]
\includegraphics[width=\columnwidth]{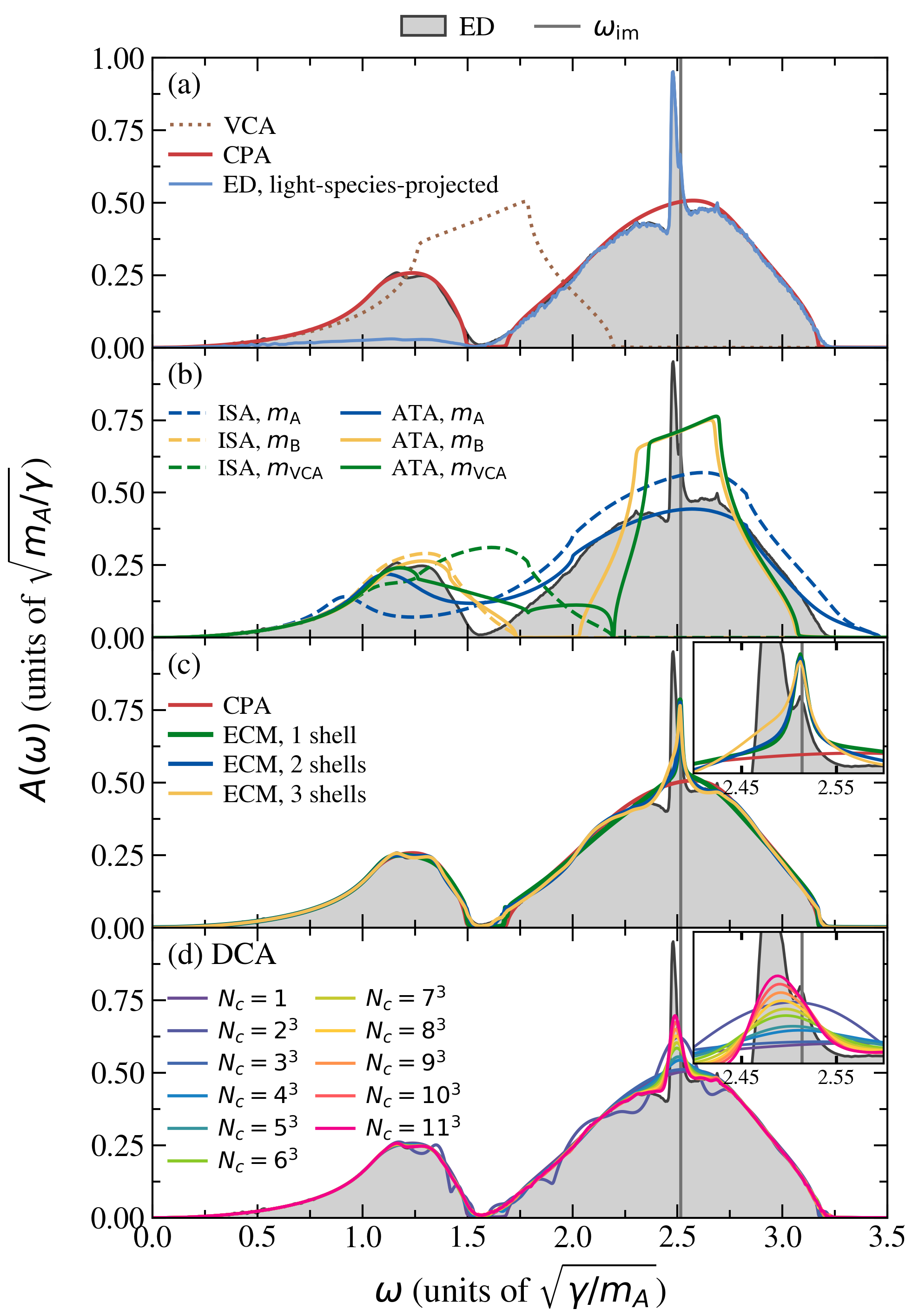}
\caption{Displacement spectral density of the mass-disordered model ($c_B=0.5$, $m_B=4m_A$) from single-site and cluster approximations benchmarked against ED (10 configurations at each of seven cell sizes, $N=10^3,12^3,\ldots,22^3$ sites, averaged). (a) VCA, CPA, and the light-species-projected ED $A(\omega)$. (b) ISA and ATA about $m_A$, $m_B$, and $m_{\rm VCA}$. (c) CPA and ECM with one, two, and three neighbor shells (7, 19, and 27 sites). (d) DCA with cubic clusters $N_c=1^3,\ldots,11^3$ ($N_c=1$ is equivalent to the CPA). The insets in (c) and (d) show convergence of the PIM with cluster size. The single-impurity frequency of $m_A$ embedded in the $m_B$ lattice is denoted with a gray vertical line. All $A(\omega)$ curves are computed with a Lorentzian FWHM of $0.02$ in $\omega^2$.}
\label{fig:model_density}
\end{figure}

The displacement spectral density from the Green's-function approximations is evaluated with Eq.~\eqref{eq:A}, with the factor of $1/3$ omitted since the model has only one displacement per site. To compare the methods at the same resolution, all $A(\omega)$ curves are given a common Lorentzian width of $0.02$ in $\omega^2$. Figures~\ref{fig:model_density}(a) and \ref{fig:model_density}(b) compare the single-site approximations. The VCA gives $A(\omega)$ of the virtual crystal: an ordered system with a uniform mass equal to the compositional average, which produces a single band with the upper band edge well below that of the ED spectrum. The ISA and ATA sum repeated scattering off one site in a fixed reference crystal, so their results depend on which mass is chosen as the reference. Figure~\ref{fig:model_density}(b) shows this strong mass dependence. The ISA fails qualitatively about $m_B$ and $m_{\rm VCA}$: both reference masses are heavier than $m_A$, so the $t$ matrix of the light species $A$ carries the single-impurity pole of Eq.~\eqref{eq:impurity_pole}, which enters the ISA self-energy directly since $\Sigma_{\rm ISA}=\langle t\rangle$. This makes the ISA self-energy diverge at the pole and remain larger than $m_0\omega^2$ above it, where no frequency satisfies $m_0\omega^2-\Sigma=\Phi_{\mathbf q}$ for any $\mathbf q$, removing the upper band completely for ISA about $m_B$, and pushing the upper band for ISA about $m_{\rm VCA}$ far above the ED spectrum. This divergence does not occur in the ATA, because the factor $[1+d_0\langle t\rangle]^{-1}$ of Eq.~\eqref{eq:ATA} cancels the pole, leaving $\Sigma_{\rm ATA}=d_0^{-1}$ finite at that frequency. The other four curves in Fig.~\ref{fig:model_density}(b) produce weight in roughly the correct range, but substantial quantitative disagreement remains. The ISA and ATA about $m_A$ follow the ED envelope most closely, slightly overestimating the upper band edge, whereas the ATA about $m_B$ and $m_{\rm VCA}$ underestimates the upper band edge and produces upper bands that are too narrow and tall. Satisfying the sum rule of Eq.~\eqref{eq:A} demands that the areas under the $A(\omega)$ curves integrate to $\langle1/m\rangle=(1-c_B)/m_A+c_B/m_B$. The sum rule holds for all approximations here except the VCA, which integrates to $1/m_{\rm VCA}$, and the three ISA curves, where the areas depend on the reference mass and in no case equal $\langle1/m\rangle$. The ATA restores the sum rule. 

The CPA presents a significant improvement over the ISA and ATA, closely following the ED benchmark (see Fig.~\ref{fig:model_density}(a)). Unlike the ISA and ATA, the converged CPA result does not depend on the choice of reference mass $m_0$~\cite{Elliott1974}. Self-consistency is therefore the decisive step among the single-site approximations. The only visible error of the CPA is the failure to capture the PIM, which is replaced by a broad maximum.

\newcommand{\tabBandModel}{1.56}
\newcommand{\tabBandNiPd}{5.97}
\newcommand{\tabBandCuAu}{2.98}
\newcommand{\tabResModel}{2.479}
\newcommand{\tabResNiPd}{6.651}
\newcommand{\tabResCuAu}{5.041}
\begin{table}[t]
\caption{Relative $L^1$ error $\epsilon_1$, peak position $\omega_{\rm peak}$, and peak height $h/h_{\rm ED}$ of the PIM in the CPA, DCA, and ECM displacement spectral densities $A(\omega)$ of Figs.~\ref{fig:model_density} and \ref{fig:alloy_density}, compared with ED. Here $\epsilon_1=\int|A_{\rm method}-A_{\rm ED}|\,d\omega/\int A_{\rm ED}\,d\omega$ is evaluated over the full spectrum and over the light-species band, defined as the frequencies at which the light-species-projected ED $A(\omega)$ exceeds the heavy-species one: above \tabBandModel{} (model), \tabBandNiPd~THz (Ni$_{0.3}$Pd$_{0.7}$), and \tabBandCuAu~THz (Cu$_{0.4}$Au$_{0.6}$). 
For reference, the single-impurity frequencies are $\omega_{\rm im}=2.514$ (model), $6.718$~THz (Ni$_{0.3}$Pd$_{0.7}$), and $5.053$~THz (Cu$_{0.4}$Au$_{0.6}$).}
\label{tab:eps1}
\begin{ruledtabular}
\begin{tabular}{lcccc}
Method & $\epsilon_1$ (full) & $\epsilon_1$ (light) & $\omega_{\rm peak}$ & $h/h_{\rm ED}$ \\ \hline
\multicolumn{5}{l}{Model, $c_B=0.5$, $m_B=4m_A$ ($\omega$ in $\sqrt{\gamma/m_A}$)}\\
ED & 0 & 0 & 2.479 & 1 \\
CPA & 0.071 & 0.080 & 2.573 & 0.53 \\
DCA, $N_c=3^3$ & 0.065 & 0.076 & 2.534 & 0.54 \\
DCA, $N_c=6^3$ & 0.043 & 0.051 & 2.498 & 0.61 \\
DCA, $N_c=11^3$ & 0.026 & 0.031 & 2.487 & 0.73 \\
ECM, 1 shell & 0.072 & 0.083 & 2.512 & 0.82 \\
ECM, 2 shells & 0.052 & 0.060 & 2.512 & 0.81 \\
ECM, 3 shells & 0.045 & 0.054 & 2.512 & 0.80 \\
\hline
\multicolumn{5}{l}{Ni$_{0.3}$Pd$_{0.7}$ ($\omega$ in THz)}\\
ED & 0 & 0 & 6.651 & 1 \\
CPA & 0.058 & 0.161 & 6.934 & 0.75 \\
DCA, $N_c=3^3$ & 0.051 & 0.138 & 6.848 & 0.77 \\
DCA, $N_c=6^3$ & 0.024 & 0.056 & 6.703 & 0.88 \\
DCA, $N_c=10^3$ & 0.014 & 0.027 & 6.668 & 0.94 \\
ECM, 1 shell & 0.027 & 0.058 & 6.668 & 1.07 \\
ECM, 2 shells & 0.026 & 0.056 & 6.668 & 1.06 \\
ECM, 3 shells & 0.019 & 0.038 & 6.660 & 1.01 \\
ECM, 4 shells & 0.015 & 0.026 & 6.651 & 1.03 \\
\hline
\multicolumn{5}{l}{Cu$_{0.4}$Au$_{0.6}$ ($\omega$ in THz)}\\
ED & 0 & 0 & 5.041 & 1 \\
CPA & 0.098 & 0.136 & 5.794 & 0.77 \\
DCA, $N_c=3^3$ & 0.078 & 0.110 & 5.637 & 0.76 \\
DCA, $N_c=6^3$ & 0.032 & 0.043 & 5.106 & 0.82 \\
DCA, $N_c=10^3$ & 0.021 & 0.028 & 5.070 & 0.89 \\
ECM, 1 shell & 0.039 & 0.054 & 5.041 & 1.09 \\
ECM, 2 shells & 0.038 & 0.053 & 5.041 & 1.07 \\
ECM, 3 shells & 0.029 & 0.039 & 5.049 & 0.97 \\
ECM, 4 shells & 0.013 & 0.016 & 5.041 & 1.03 \\
\end{tabular}
\end{ruledtabular}
\end{table}

Recovering the PIM requires nonlocal correlations and therefore provides a stringent test of the cluster methods shown in Figs.~\ref{fig:model_density}(c) and \ref{fig:model_density}(d). To compare the cluster methods quantitatively we use the relative $L^1$ error with respect to ED, denoted $\epsilon_1$, evaluated over the full spectrum and over the region where the light species carries the majority of the ED weight. Table~\ref{tab:eps1} lists these values together with the position of the PIM and its height relative to the ED benchmark. 

For the ECM, we use clusters consisting of a central site and one to three complete neighbor shells. Each cluster site is independently occupied by species $s$ with probability $c_s$ [Eq.~\eqref{eq:ecm_avg}]. For the one-shell cluster, the average includes all $2^6$ shell configurations, weighted by their probabilities. For the two- and three-shell clusters, $32\,768$ randomly sampled configurations are included for each cluster size (for convergence information, see Sec.~S10\,A of the Supplemental Material~\cite{supplementary}). As shown in Table~\ref{tab:eps1} and Fig.~\ref{fig:model_density}(c), one ECM shell already recovers $82\%$ of the PIM height obtained by ED, and predicts the peak at the single-impurity frequency $\omega_{\rm im}$, $2.512$, rather than the ED position $2.479$. From the perspective of the single-impurity problem, this likely reflects contributions from configurations in which a light central atom has predominantly heavy nearest neighbors, included in the one-shell configuration average with the appropriate statistical weights. In contrast, the CPA embeds each species in the same averaged medium and cannot resolve this local environment. Figure~\ref{fig:model_density}(c) and Table~\ref{tab:eps1} show that adding shells lowers $\epsilon_1$ but barely changes the peak position or height. The nearest-neighbor environment therefore accounts for most of the peak recovered by the ECM, while the additional shells primarily improve the surrounding displacement spectral density. 

The DCA is a self-consistent momentum-space cluster theory that reduces to the CPA at $N_c=1$ and becomes exact as $N_c\to\infty$. Figure~\ref{fig:model_density}(d) shows the convergence of the DCA with respect to cluster size $N_c$. As $N_c$ increases, both the position and height of the PIM move toward the ED benchmark, while the overall error $\epsilon_1$ decreases. At $N_c=11^3$, the DCA has the lowest $\epsilon_1$ of all the approximations considered. The only exception to the monotonic trend is $N_c=2^3$, for which $\epsilon_1$ is larger than the CPA value. This cluster is too small to represent the correlations faithfully and the anomaly disappears from $N_c=3^3$ on. The DCA is nevertheless not converged at $N_c=11^3$, the largest cluster size considered here, where the peak reaches only $73\%$ of the ED height, and both the peak height and $\epsilon_1$ continue to change appreciably from one cluster size to the next.

\subsection{Phonon spectral functions}
\label{sec:model_spectral}

\begin{figure*}[t]
\includegraphics[width=\textwidth]{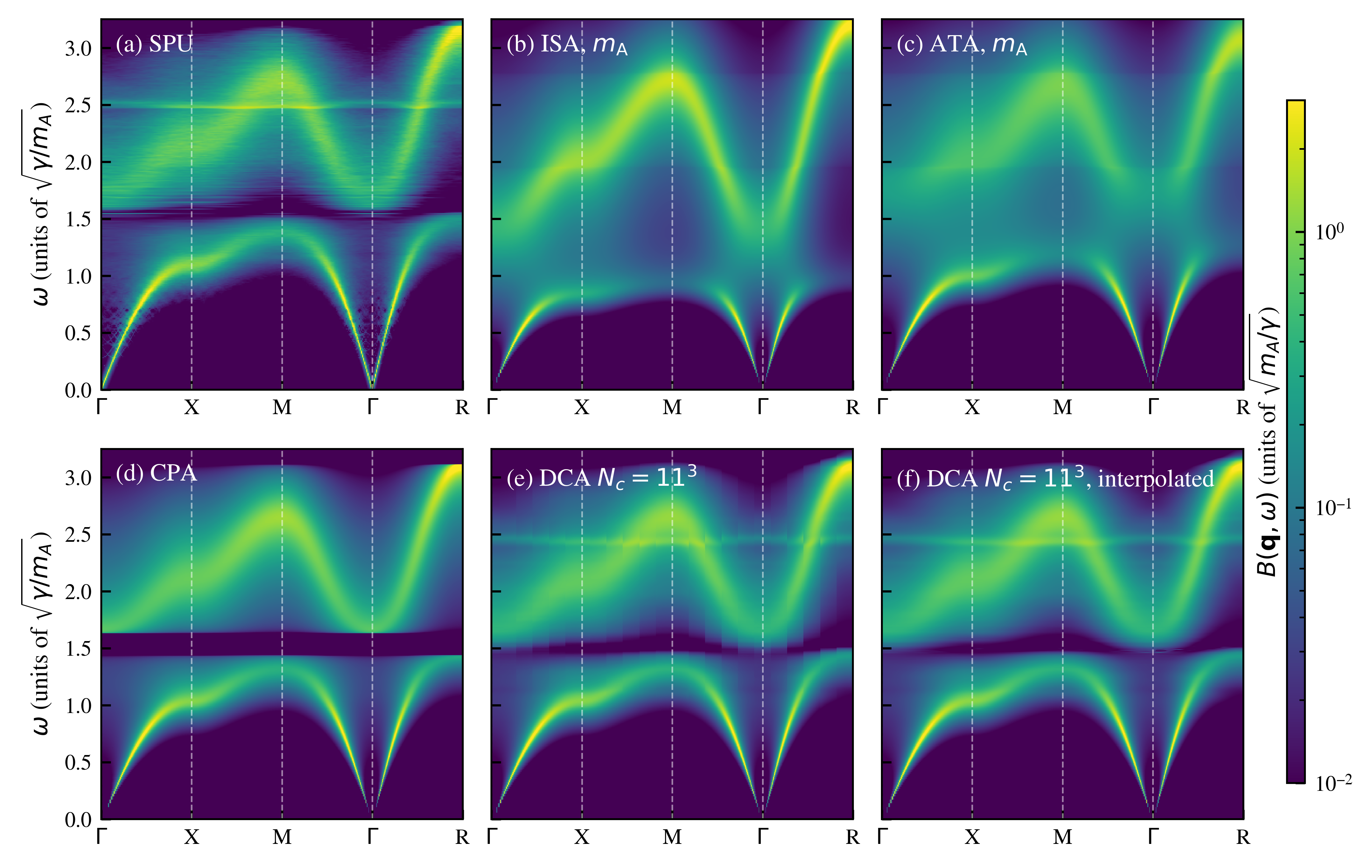}
\caption{Phonon spectral function $B(\mathbf q,\omega)$ of the mass-disordered model ($c_B=0.5$, $m_B=4m_A$) along $\Gamma$--X--M--$\Gamma$--R on a logarithmic color scale, from (a) SPU ($14^3$-site cells, 20 configurations, $N_{\rm sc}=12^3$, Lorentzian width $0.003$ in $\omega$), (b) ISA about $m_A$, (c) ATA about $m_A$, (d) CPA, (e) DCA with $N_c=11^3$, and (f) the same as (e) with self-energy interpolation.}
\label{fig:model_spectral}
\end{figure*}

The phonon spectral function adds momentum resolution to $A(\omega)$, demonstrating how frequencies, linewidths, and spectral weights vary with wave vector. The linewidths are extracted from these peaks in Sec.~\ref{sec:model_lifetimes}. SPU serves as the numerically exact benchmark for the phonon spectral function. For the simple-cubic lattice with one displacement per site, Eqs.~\eqref{eq:spu} and \eqref{eq:spu_projection} reduce to
\begin{equation}
B(\mathbf q,\omega)=\sum_J\Biggl|\frac{1}{\sqrt N}\sum_{\ell\in{\rm SC}} e^{-i\mathbf q\cdot\mathbf R_\ell}\,\frac{\xi_{\ell,\mathbf Q(\mathbf q)J}}{\sqrt{m_\ell}}\Biggr|^2\,\delta\bigl(\omega-\omega_{\mathbf Q(\mathbf q)J}\bigr).
\label{eq:spectral_SPU}
\end{equation}
Equation~\eqref{eq:spectral_SPU} is evaluated by averaging the results for 20 independent disorder configurations. Each configuration consists of a disordered cell of $N=14^3$ sites, periodically repeated $N_{\rm sc}=12^3$ times to increase the momentum sampling. The delta functions are replaced by Lorentzians of width $0.003\sqrt{\gamma/m_A}$, and as a result, toward $\Gamma$ the SPU branches are artificially broader than those of the CPA and DCA. The resulting SPU spectrum in Fig.~\ref{fig:model_spectral}(a) displays the same two-band structure as the ED displacement spectral density: a lower acoustic-like branch and a broader, strongly dispersive upper branch, separated by a narrow interval of strongly suppressed spectral weight. The lower branch is sharp near $\Gamma$ and broadens toward X and M. The faint patterns below it are the folding artifacts from the periodically repeated supercell and should not be interpreted as additional physical modes. Most notably, the PIM appears as a nearly dispersionless line, near the single-impurity frequency $\omega_{\rm im}$, that cuts across the entire upper branch. This weak dispersion is consistent with its origin as a localized single-impurity mode of Eq.~\eqref{eq:impurity_pole}.

Reference~\cite{Thebaud2020} applies the SPU to the identical mass-disordered model using a Chebyshev expansion of the Green's function, which allows a single disordered cell of approximately $8\times10^6$ atoms to be treated at $\mathbf Q=0$ ($N_{\rm sc}=1$). A cell of this size already provides dense momentum sampling and pushes folding artifacts below the frequency range of interest. We instead evaluate Eq.~\eqref{eq:spu} by direct diagonalization, which limits us to smaller cells and reduces the resolution of narrow low-frequency peaks. The Chebyshev calculation therefore provides higher resolution at low frequency, whereas the two approaches agree at intermediate and high frequency, where the Green's-function approximations differ most. Therefore, the lower resolution of our SPU results  is confined to the low frequencies, where the single-site results already agree with the large-cell SPU results of Ref.~\cite{Thebaud2020} (Sec.~\ref{sec:model_lifetimes}).

The spectral function results from the Green's-function approximations are evaluated with Eq.~\eqref{eq:B} and yield trends consistent with the $A(\omega)$ results. Figures~\ref{fig:model_spectral}(b) and \ref{fig:model_spectral}(c) show the ISA and ATA about $m_A$, which provide the best agreement in $A(\omega)$ among the reference masses considered.  The ISA considerably underestimates the frequency and overestimates the damping of the upper portion of the lower band, and the ATA improves upon both of these deficiencies. For the upper band, the ISA overestimates the overall frequency range, while the ATA offers improvement. As expected, the CPA presents significant improvement over both the ISA and ATA. The CPA closely reproduces the dispersion and broadening over the entire spectrum. All three single-site approximations qualitatively fail to capture the PIM, which the DCA restores. Apart from the PIM, the DCA makes modest changes to the CPA spectrum but gives slightly better agreement to SPU with additional spectral weight near \(\omega\simeq2.5\) and improved details around the minimum between the two bands. The DCA spectrum is discontinuous at patch boundaries because the self-energy is constant within each momentum patch. Interpolating the converged self-energy onto the fine momentum mesh suppresses these artifacts, as shown in Fig.~\ref{fig:model_spectral}(f). Figure~\ref{fig:model_spectral} shows only the largest DCA cluster, $N_c=11^3$; the spectral functions of the full sequence of cluster sizes are provided in Sec.~S4\,B of the Supplemental Material~\cite{supplementary}. Taken together, the DCA cluster corrections produce only slight changes to the broad features of the spectrum but are necessary to recover the PIM.

\subsection{Disorder-induced linewidths}
\label{sec:model_lifetimes}

\begin{figure}[t]
\includegraphics[width=\columnwidth]{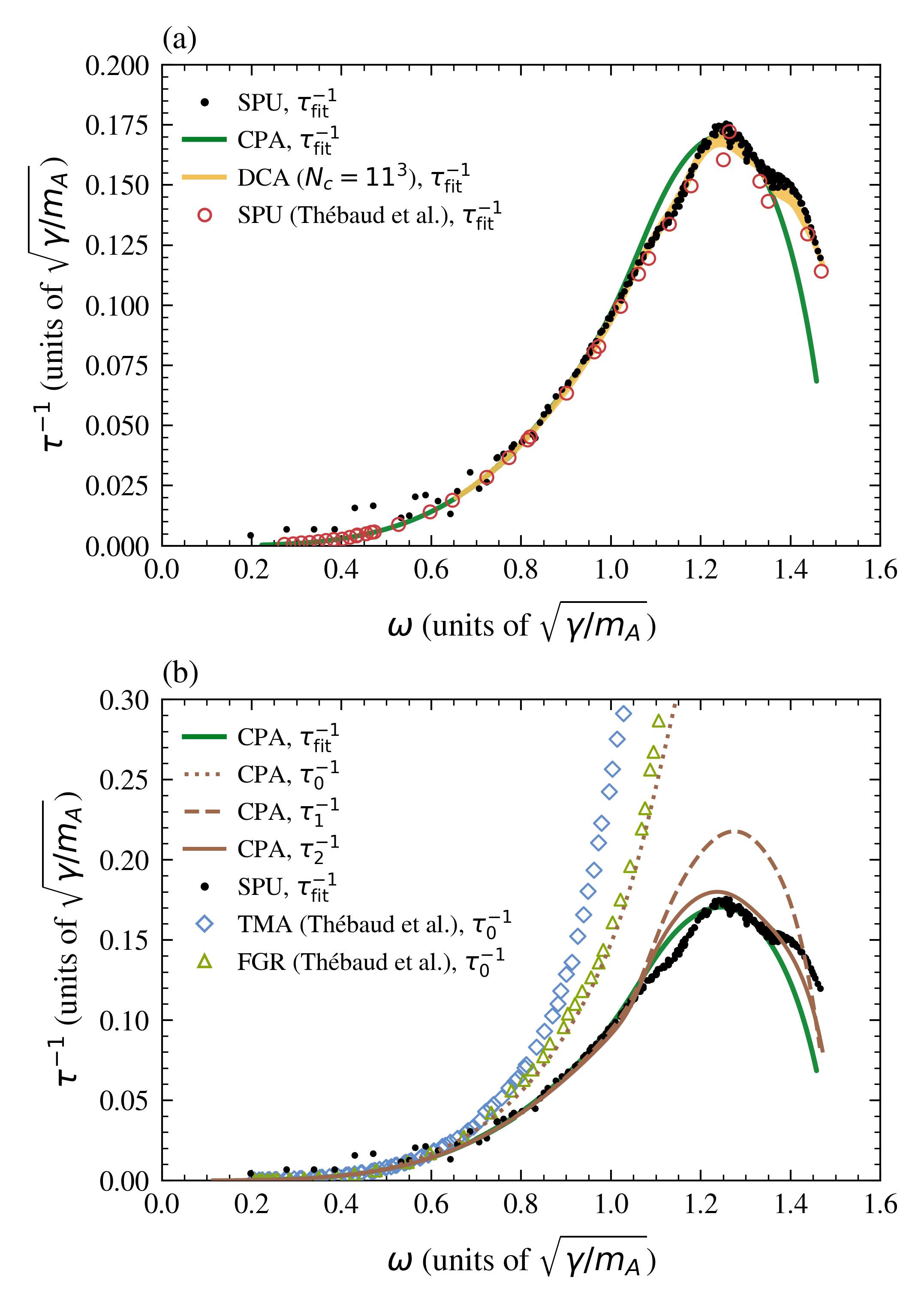}
\caption{Phonon linewidths of the acoustic-like branch of the mass-disordered model ($c_B=0.5$, $m_B=4m_A$) as a function of the quasiparticle frequency. (a) Fitted linewidths $\taufit$ [Eq.~\eqref{eq:fit}] from SPU ($20^3$-site cells, 40 configurations, $N_{\rm sc}=1$, Lorentzian width $0.002$ in $\omega$), CPA, and DCA ($N_c=11^3$), together with the SPU of Ref.~\cite{Thebaud2020}. (b) Linewidths from the self-energy estimates $\tauz$, $\tauo$, and $\taut$ [Eqs.~\eqref{eq:taus}, \eqref{eq:GammaZ}, and \eqref{eq:tau2}] of the CPA, with our SPU and the TMA and FGR results of Ref.~\cite{Thebaud2020}.}
\label{fig:model_lifetimes}
\end{figure}

The SPU serves as the benchmark for phonon linewidths. Since numerically extracting the linewidth requires precise frequency resolution, the SPU is computed on a larger $20^3$-site cell with $N_{\rm sc}=1$, on a grid of 2000 frequencies up to $\omega=1.6$ with a Lorentzian width of $0.002$, averaged over 40 disorder configurations. Figure~\ref{fig:model_lifetimes}(a) plots our SPU against the SPU of Ref.~\cite{Thebaud2020} which is on the same model and uses the same fitting function form of Eq.~\eqref{eq:fit}. Above $\omega\simeq0.8$, the two SPU results have a median relative deviation of 4.4\%. As discussed in Sec. \ref{sec:model_spectral}, the low-frequency regime of our calculation overestimates the linewidth because of the limited size of our SPU cell. The SPU results of Ref.~\cite{Thebaud2020} do not have this limitation at low frequency, since the Chebyshev evaluation enables much larger supercells that avoid this resolution limit.

We apply the same peak-fitting procedure to the CPA and DCA spectra (see \cite[Sec.~S6\,B]{supplementary} for details). Against the SPU of Ref.~\cite{Thebaud2020} over its full range, the median relative deviations are $4.5\%$ for the CPA and $3.6\%$ for the interpolated $N_c=11^3$ DCA; against our SPU above $\omega=0.8$, the deviations are $2.8\%$ and $1.4\%$. The improvement provided by the DCA is therefore modest, indicating that the CPA is already sufficient for describing the acoustic-like phonon lifetimes. The interpolated DCA result is shown  because the piecewise-constant self-energy produces visible discontinuities in the linewidths and interpolation largely removes these artifacts. Linewidths for the full sequence of DCA clusters, with and without interpolation, are presented in Sec.~S4\,C of the Supplemental Material~\cite{supplementary}, where we also demonstrate that the interpolated results generally approach the SPU benchmark as the cluster size increases. 

We also calculate the linewidth with the self-energy estimates introduced in Sec.~\ref{sec:lifetimes}. Figure~\ref{fig:model_lifetimes}(b) shows the zeroth- and first-order CPA estimates $\tauz$ and $\tauo$ [Eqs.~\eqref{eq:taus} and \eqref{eq:GammaZ}] and $\taut$ [Eq.~\eqref{eq:tau2}], together with the fitted linewidths of CPA and our SPU, in addition to the $\tauz$ estimates from the TMA and FGR of Ref.~\cite{Thebaud2020}.  For single-site mass disorder, the TMA reduces to the ISA about $m_{\rm VCA}$, and for this model with 50\% defect concentration, the FGR becomes equivalent to the ATA about $m_{\rm VCA}$. These equivalences are derived and shown numerically in Sec.~S2\,B of the Supplemental Material~\cite{supplementary}. Below $\omega\simeq0.5$, all single-site approximations in Fig.~\ref{fig:model_lifetimes}(b) are in reasonable agreement, which is expected in this weak-scattering Rayleigh regime where the $\tauz$ approximation is accurate. At higher frequencies, the three $\tauz$ estimates separate rapidly from the benchmark: first the TMA, then the FGR, and finally the CPA. Near the linewidth maximum at $\omega\simeq1.25$, all three overestimate the SPU linewidth by factors of roughly three to five~\cite{Thebaud2020}\cite[Sec.~S2\,B]{supplementary}. By contrast, the first-order CPA estimate $\tauo$ agrees with the fitted CPA linewidth to within $3\%$ up to $\omega=1.0$. At higher frequencies, $\Imag\Sigma$ varies appreciably across the peak, violating the assumption of Eq.~\eqref{eq:GammaZ}, and $\tauo$ becomes a worse approximation, overshooting near the maximum before rejoining the fitted linewidth at the top of the band. Even in this region, it remains substantially more accurate than the zeroth-order estimates. The estimate $\taut$, which also retains the linear frequency dependence of $\Imag\Sigma$, improves upon $\tauo$ by removing most of this overshoot near the maximum. 

There are several conclusions worth noting. First, the conventional zeroth-order estimate $\tauz$ can substantially overestimate the linewidth outside the Rayleigh regime, highlighting the importance of $Z$ and $\mathcal{Z}$.  For the CPA, including $Z$ reduces the mean deviation by nearly an order of magnitude. For the ATA, $\tauo$ agrees with SPU to within a few percent below $\omega\simeq0.8$, but worsens the agreement above $\omega\simeq0.8$, where the ATA self-energies themselves are inaccurate~\cite[Sec.~S6\,D]{supplementary}.  Second, the CPA provides an accurate description of the acoustic-like linewidths, reproducing the nonmonotonic frequency dependence including the maximum near $\omega\simeq1.25$. Going beyond the CPA, increasing the DCA cluster size improves the agreement above this maximum, but this improvement comes at a substantial computational cost. 

\section{Binary alloys: \texorpdfstring{$\textrm{Ni--Pd and Cu--Au}$}{Ni-Pd and Cu-Au}}
\label{sec:alloys}
While the mass-disordered model provides a simple reference system for testing different methodologies, it is important to treat realistic systems, which have multiple phonon branches and longer-ranged force constants. We apply the same Green's-function and numerically exact methods to mass disorder in \NiPd{} and \CuAu{}, calculating the same observables. Both alloys are isovalent with mass ratios of 1.81 and 3.10, respectively. We only include mass disorder, fixing the alloy force constants to the composition-averaged harmonic force constants of the elemental face-centered-cubic crystals Ni, Pd, Cu, and Au. The force constants are computed using the lone-irreducible-derivative method~\cite{Fu2019} (see~\cite[Sec.~S8]{supplementary} for details). We examine whether the trends among the Green's-function methods found for the mass-disordered model persist and whether the persistent impurity mode (PIM) survives. To examine the latter, we choose compositions in which the light species is the minority.

\subsection{Displacement spectral density}
\label{sec:alloy_density}

\begin{figure*}[t]
\includegraphics[width=\textwidth]{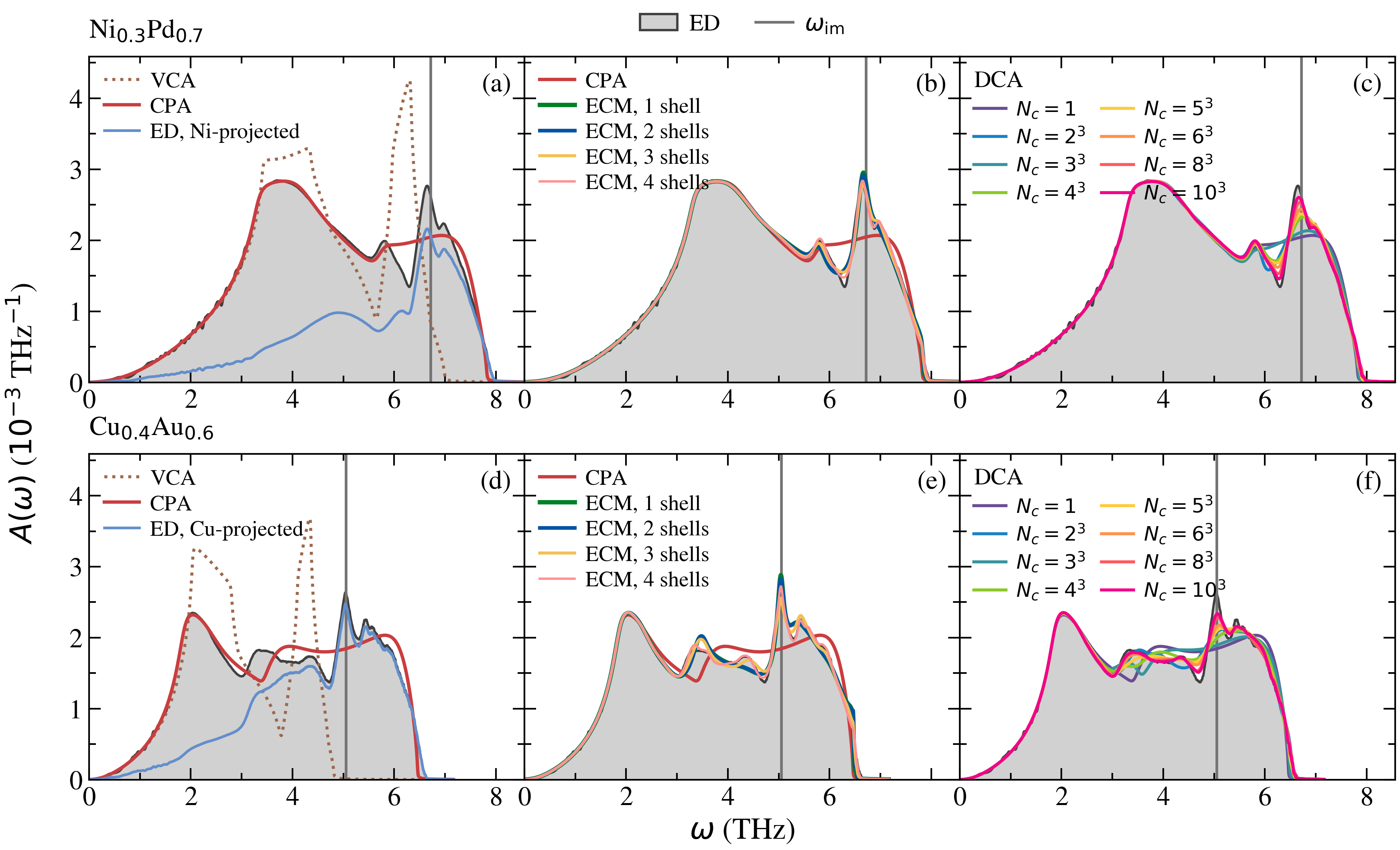}
\caption{Displacement spectral density of (a)--(c) \NiPd{} and (d)--(f) \CuAu{} from single-site and cluster approximations benchmarked against ED (10 configurations at each of six cell sizes, $N=14^3,\ldots,19^3$ sites for \NiPd{} and $12^3,\ldots,17^3$ for \CuAu{}, averaged). (a), (d) VCA, CPA, and the light-species-projected ED $A(\omega)$. (b), (e) CPA and ECM with one to four neighbor shells (13, 19, 43, and 55 sites). (c), (f) DCA with cubic clusters $N_c=1,2^3,\ldots,6^3,8^3$, and $10^3$ ($N_c=1$ is equivalent to the CPA). The single-impurity frequencies of Ni in Pd and of Cu in Au, $\omega_{\rm im}=6.718$ and $5.053$~THz, are denoted with gray vertical lines. All $A(\omega)$ are computed with a Lorentzian FWHM of $0.24$~THz$^2$ in \NiPd{} and $0.12$~THz$^2$ in \CuAu{}.}
\label{fig:alloy_density}
\end{figure*}

We first examine the displacement spectral density $A(\omega)$ of the two alloys from the ED benchmark, shown in Figs.~\ref{fig:alloy_density}(a) and (d) along with the light-species-projected $A(\omega)$. In contrast to the mass-disordered model, neither alloy has two well-separated regions of spectral weight: with mass ratios of 1.8 and 3.1 the light-species projection has more overlap with the heavy-species projection. We also observe that the PIM survives in both alloys, as indicated by the close agreement of the ED peaks located at $6.651$~THz in \NiPd{} and $5.041$~THz in \CuAu{} and the respective single-impurity frequencies at $\omega_{\rm im}=6.718$ and $5.053$~THz. The light species carries 78\% and 94\% of the ED weight in the PIM peak for \NiPd{} and \CuAu{}, respectively. Nevertheless, the PIM peaks in the alloys are less pronounced than in the mass-disordered model. This may be due to the fact that in the alloys $\omega_{\rm im}$ lies much closer to the upper band edge of the clean heavy-species system, and a single-impurity mode is less localized the closer it lies to the band edge~\cite{Economou2006,BarkerSievers1975}. Therefore, the PIM is more extended in the alloys and mixes more strongly with the surroundings, making the peak less distinct. 

The displacement spectral density from the Green's-function approximations is evaluated with Eq.~\eqref{eq:A}.  The VCA [Figs.~\ref{fig:alloy_density}(a) and \ref{fig:alloy_density}(d)] simply rescales the clean reference spectrum using the average mass and is included as a reference for the unperturbed crystal. The ISA and ATA are shown in Sec.~S2\,C of the Supplemental Material~\cite{supplementary}: as in the mass-disordered model, they depend strongly on the reference mass and follow ED much less closely than the CPA. The CPA [Figs.~\ref{fig:alloy_density}(a) and \ref{fig:alloy_density}(d)] closely follows ED in the heavy-species-dominated region but fails to resolve the structure of the light-species band, smearing the PIM and the surrounding features into a broad plateau. A similar smearing of the light-species spectra by the CPA was noted in an earlier study of mass-disordered Ni--Pd~\cite{KamitakaharaTaylor1974}. The CPA demonstrates that nonlocality plays a nontrivial role in shaping the higher-frequency region of the displacement spectral density.

For the ECM, we use clusters consisting of a central site and one to four complete neighbor shells. For each cluster size, the average is taken over $8192$ randomly sampled configurations (for convergence information, see Sec.~S10\,B of the Supplemental Material~\cite{supplementary}). Figures~\ref{fig:alloy_density}(b) and \ref{fig:alloy_density}(e) show that the ECM recovers the PIM in both alloys. With one shell, the PIM peak frequencies agree with the ED peaks to within $0.02$~THz, and the peak heights are slightly overestimated relative to the ED benchmark (Table~\ref{tab:eps1}). The relative $L^1$ error $\epsilon_1$ in the light-species band is reduced relative to the CPA by factors of 2.8 and 2.5, and the full-spectrum error by a similar amount. Adding a second shell changes the error very little, while the third and fourth shells lower $\epsilon_1$ further and bring the peak heights closer to the ED values. In the mass-disordered model, by contrast, one shell underestimates the peak height and places the peak at $\omega_{\rm im}$ rather than at the ED frequency, and additional shells change neither. Overall, the ECM recovers the PIM more accurately in the alloys than in the model, in both position and height, and additional shells bring a larger improvement than in the model.

The DCA series converges toward the ED benchmark with increasing cluster size, as shown in Figs.~\ref{fig:alloy_density}(c) and \ref{fig:alloy_density}(f). The $N_c=2^3$ cluster is an outlier to this trend, but in the opposite direction to the mass-disordered model: its $\epsilon_1$ is smaller than that of $N_c=3^3$, whereas in the model it is larger than the CPA value. From $N_c=3^3$ on, $\epsilon_1$ decreases monotonically while the PIM grows and moves toward the ED frequency (Table~\ref{tab:eps1}). However, the largest cluster considered, $N_c=10^3$, still does not recover the full height of the peak, reaching 0.94 and 0.89 of the ED height in \NiPd{} and \CuAu{}, respectively. The relative $L^1$ error $\epsilon_1$ over the full spectrum shows that one ECM shell is comparable to the DCA at $N_c=5^3$--$6^3$, and that four ECM shells perform similarly to the DCA at $N_c=10^3$ in \NiPd{} and better in \CuAu{}. 

\subsection{Phonon spectral functions}
\label{sec:alloy_spectral}

\begin{figure*}[t]
\includegraphics[width=\textwidth]{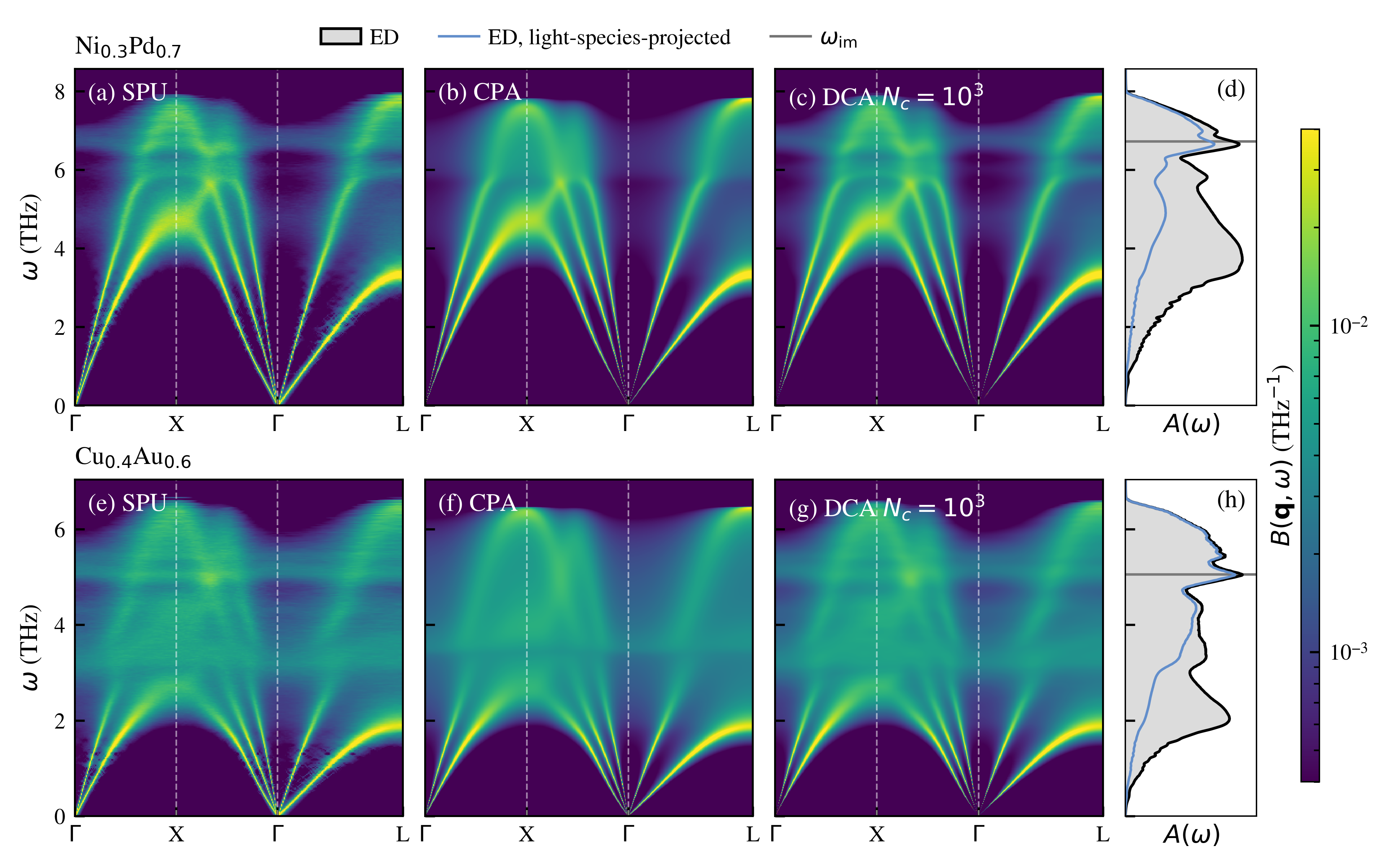}
\caption{Phonon spectral function $B(\mathbf q,\omega)$ of (a)--(c) \NiPd{} and (e)--(g) \CuAu{} along $\Gamma$--X--$\Gamma$--L on a logarithmic color scale, from (a), (e) SPU ($10^3$-site cells, 20 configurations, $N_{\rm sc}=20^3$, Lorentzian width $0.006$~THz), (b), (f) CPA, and (c), (g) DCA with $N_c=10^3$ and the coarse-grained self-energy interpolated between the cluster momenta. Panels (d) and (h) show the ED displacement spectral density of Fig.~\ref{fig:alloy_density} on the same frequency axis, including the light-species projection and the single-impurity frequency $\omega_{\rm im}$.}
\label{fig:alloy_spectral}
\end{figure*}

The SPU spectral functions in Figs.~\ref{fig:alloy_spectral}(a) and \ref{fig:alloy_spectral}(e) serve as the numerically exact reference for the phonon spectral function. Equations~\eqref{eq:spu} and \eqref{eq:spu_projection} are evaluated by averaging the results for 20 independent disorder configurations. Each configuration consists of a disordered cell of $N=10^3$ sites, periodically repeated $N_{\rm sc}=20^3$ times. The delta functions are replaced by Lorentzians of width $0.006$~THz, making the SPU branches artificially broader than those of the CPA and DCA at low frequencies toward $\Gamma$, as in the mass-disordered model. Faint folding artifacts of the periodically repeated cell are visible around the acoustic branches and should not be interpreted as physical features. The ED displacement spectral density is also shown in Figs.~\ref{fig:alloy_spectral}(d) and \ref{fig:alloy_spectral}(h) on the same frequency axis for direct comparison. In both alloys, the SPU spectrum shows sharp acoustic branches in the heavy-species-dominated region, above which the weight spreads into broader structures. Within the light-species-dominated region, several nearly dispersionless features align with peaks in the ED $A(\omega)$. The PIM is one such feature, appearing as a faint line near the single-impurity frequency $\omega_{\rm im}$, considerably less prominently than in the mass-disordered model. The PIM is most visible in \CuAu{}, where the intersection with a dispersive branch between X and $\Gamma$ produces a bright spot.

The CPA and DCA phonon spectral functions are evaluated from Eq.~\eqref{eq:B}. In the heavy-species-dominated region, both methods reproduce the dispersion and broadening of the SPU branches. In the light-species-dominated region, the CPA spectra [Figs.~\ref{fig:alloy_spectral}(b) and \ref{fig:alloy_spectral}(f)] are consistent with the CPA $A(\omega)$: the spectral weight is smeared into a diffuse and broad feature, the PIM is absent, and the region of reduced weight immediately below the PIM is filled in. The $N_c=10^3$ DCA [Figs.~\ref{fig:alloy_spectral}(c) and \ref{fig:alloy_spectral}(g)] recovers much of the structure in the light-species-dominated region, including the PIM line and the bright spot in \CuAu{}. Because the CPA misses several features throughout the light-species-dominated region, the DCA provides a more substantial improvement here than in the mass-disordered model. Uninterpolated spectra for $N_c=10^3$ and interpolated spectra for the full sequence of cluster sizes are presented in Sec.~S4\,B of the Supplemental Material~\cite{supplementary}.

\subsection{Disorder-induced linewidths}
\label{sec:alloy_lifetimes}

\begin{figure}[t]
\includegraphics[width=\columnwidth]{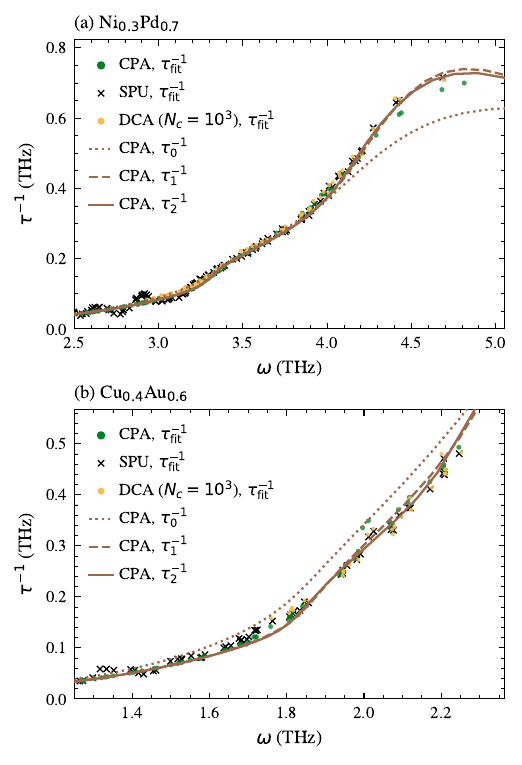}
\caption{Phonon linewidths of the acoustic branches of (a) \NiPd{} and (b) \CuAu{} as a function of the quasiparticle frequency, from SPU ($16^3$-site cells, 20 configurations, $N_{\rm sc}=1$, Lorentzian width $0.003$~THz), CPA, and DCA ($N_c=10^3$); each point is a fitted linewidth $\taufit$ at one momentum and one branch. The CPA self-energy estimates $\tauz$, $\tauo$, and $\taut$ are shown as dotted, dashed, and solid lines, respectively. }
\label{fig:alloy_lifetimes}
\end{figure}

\begin{figure*}[t]
\includegraphics[width=\textwidth]{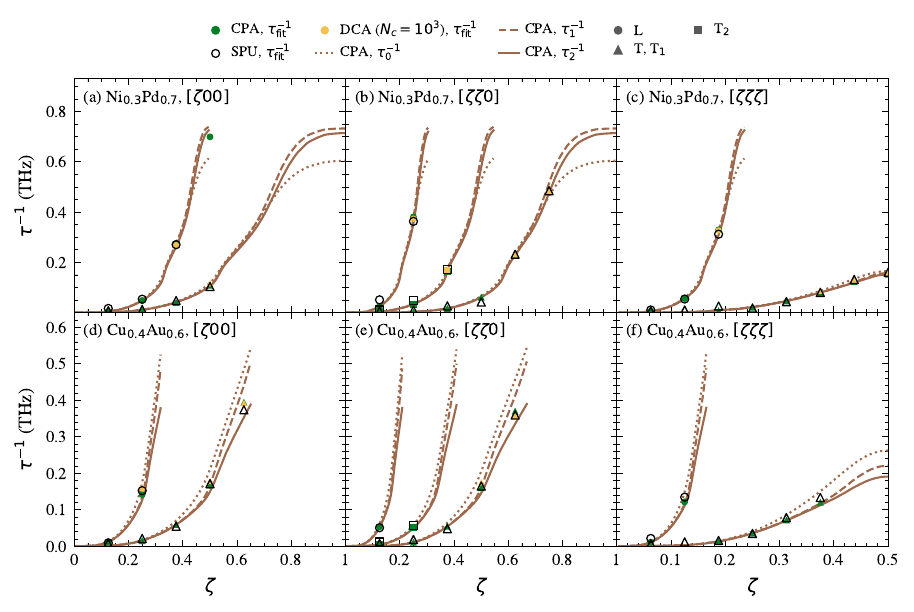}
\caption{Phonon linewidths of the longitudinal (L) and transverse (T) acoustic branches of \NiPd{} (a)--(c) and \CuAu{} (d)--(f) as a function of the reduced wave vector $\zeta$, in units of $2\pi/a$. The data points are the fitted linewidths $\taufit$, while the lines are the CPA self-energy estimates $\tauz$, $\tauo$, and $\taut$ at the renormalized frequency of each branch.}
\label{fig:alloy_branches}
\end{figure*}

The fitted linewidths $\taufit$ are extracted as in the mass-disordered model [Eq.~\eqref{eq:fit}], with one additional step. Since the alloys have three acoustic branches that overlap in frequency, each branch is resolved by projecting the spectral function on the eigenvectors $e_{\mathbf qj}$ of the virtual crystal, applying Eq.~\eqref{eq:spu_projection} for SPU and Eq.~\eqref{eq:B_proj} for the CPA and DCA. To make the fitted linewidths comparable, the SPU, CPA, and DCA spectra are fitted over the same frequency window. The $\taufit$ is retained only when it exceeds the broadening of the method, which is set by the Lorentzian width of the SPU spectra and by the regularizer $\eta$ of the CPA and DCA spectra~\cite[Sec.~S6\,B]{supplementary}. Lastly, because the projection does not fully separate the branches in the SPU and DCA spectra, we retain a peak only if it is well separated from those of the neighboring branches~\cite[Sec.~S6\,B]{supplementary}.

Figure~\ref{fig:alloy_lifetimes} compares the fitted linewidths from the SPU, CPA, and DCA at $N_c=10^3$, along with the self-energy estimates $\tauz$, $\tauo$, and $\taut$ of the CPA for the two alloys. The SPU linewidths, extracted by fitting the peaks of the spectral function, serve as the benchmark. Here, the SPU is computed on a $16^3$-site cell with $N_{\rm sc}=1$, on grids of 7500 (\NiPd) and 6300 (\CuAu) frequencies up to $8.56$ and $7.16$~THz, with a Lorentzian width of $0.003$~THz, averaged over 20 disorder configurations. The comparison is restricted to the plotted frequency range above 2.5~THz in \NiPd{} and 1.25~THz in \CuAu{}, since at lower frequencies the SPU linewidths are affected by the finite cell size~\cite[Sec.~S6\,C]{supplementary}. Within the plotted frequency range, the CPA $\taufit$ agrees with the SPU $\taufit$, with median relative deviations of 3.6\% in \NiPd{} and 4.7\% in \CuAu{}. The DCA $\taufit$ at $N_c=10^3$ is closer to the SPU benchmark, with median relative deviations of 2.0\% and 1.6\%, but differs from the CPA $\taufit$ by only about 3\%, which is comparable to the numerical broadening of the DCA spectra. This suggests that the average disorder-induced linewidths of the alloys are governed by single-site scattering and are captured by the CPA. 

The solid, dashed, and dotted lines in Fig.~\ref{fig:alloy_lifetimes} correspond to the self-energy estimates $\taut$, $\tauo$, and $\tauz$ of the CPA, respectively. Since they approximate the linewidths of the same CPA spectral peaks, the CPA $\taufit$ are the benchmark for these estimates. The zeroth-order estimate $\tauz$ [Eq.~\eqref{eq:taus}] deviates from the CPA $\taufit$ by a median of 5.8\% in \NiPd{} and 18\% in \CuAu{}. In contrast, with the quasiparticle weight included, $\tauo$ [Eq.~\eqref{eq:GammaZ}] agrees better with the CPA $\taufit$, with median relative deviations of 1.0\% and 1.6\%, and $\taut$ [Eq.~\eqref{eq:tau2}] agrees equally well~\cite[Sec.~S6\,D]{supplementary}. The factor $Z$ therefore provides critical improvements and should be included in self-energy estimates. 

Figure~\ref{fig:alloy_branches} shows the same linewidths by branch along three high-symmetry directions $[\zeta00]$, $[\zeta\zeta0]$, and $[\zeta\zeta\zeta]$, with $\zeta$ in units of $2\pi/a$. Since the single-site self-energy does not depend on the phonon branch in cubic systems, the estimates for the different branches are the same function of frequency, evaluated along each dispersion. Because the longitudinal frequency increases most rapidly with $\zeta$, the linewidth becomes appreciable at smaller wave vectors, while the transverse branches broaden at larger $\zeta$. Along each direction, the CPA and DCA $\taufit$ follow the $\tauo$ and $\taut$ values. The SPU $\taufit$ agree reasonably well with the CPA and DCA $\taufit$ except at the smallest wave vectors, where the SPU resolution is limited by the finite cell size. 

\section{Conclusions}
\label{sec:conclusions}
Green's-function approximations are widely used to describe vibrations in disordered crystals. However, previous studies have generally evaluated individual approximations using different models and observables, making their relative accuracy difficult to assess. A natural test case is mass disorder in a harmonic crystal, where numerically exact solutions can be obtained as a benchmark. Mass disorder is an inherent aspect of substitutional disorder, and the site-diagonal form simplifies Green's-function calculations. 

We assessed a hierarchy of systematically improving approximations—ISA, ATA, CPA, ECM, and DCA—against numerically exact ED and SPU calculations for mass-disordered harmonic crystals. We first considered the mass-disordered model of Ref.~\cite{Thebaud2020}: a simple-cubic lattice with nearest-neighbor springs and equal concentrations of two species with a mass ratio of four. This disorder is strong enough to split the spectrum into a lower quasiparticle band and a strongly broadened upper band, so the model tests the approximations well outside the weak-scattering regime. We then applied the same set of methods to \NiPd{} and \CuAu{}, two isovalent alloys with a long history as test cases for mass disorder, to determine whether our findings in the mass-disordered model extend to realistic alloys with multiple branches and longer-ranged force constants. Throughout, the force constants retain the symmetry of the clean crystal; the alloy force constants are obtained by composition averaging the elemental force constants. We compared the displacement spectral density, phonon spectral functions, and acoustic linewidths for each system.

One of our main findings is that the CPA provides a reasonable approximation for all three aforementioned observables while maintaining the modest computational cost of a single-site approximation. The CPA captures the broad features of the phonon spectral function, reproducing the dispersions closely and the SPU acoustic linewidths to within a few percent. By contrast, the ISA and ATA depend strongly on the reference mass, and even their best choices yield substantial deviations from the benchmarks. These results show that self-consistency is a key improvement among the single-site approximations. The DCA, the momentum-space cluster extension to the CPA, improves the acoustic CPA linewidths only modestly, indicating that the acoustic linewidths are governed by single-site scattering. However, the DCA is critical to recovering nonlocal physics, which is shown to be nonnegligible in all systems we studied.

A notable feature of the numerically exact spectra, occurring in all systems we studied, is a sharp dispersionless peak in the light-species band. We found that the peak frequency closely matches that of the localized mode associated with a single light atom embedded in a crystal of heavy atoms, suggesting an impurity-mode origin. This feature survives far from the dilute regime,  and we therefore refer to the peak as the persistent impurity mode (PIM). The CPA qualitatively fails to capture the PIM, indicating that the PIM is an inherently nonlocal feature. Recovering the PIM thus provides a stringent test of the cluster methods. The ECM, which applies a one-shot correction to the local displacement spectral density in the CPA medium, recovers much of the peak using only one shell of neighboring sites at low computational cost. The DCA converges slowly with cluster size and does not recover the full peak height even for the largest clusters considered. Nevertheless, the DCA provides a self-consistent, causal framework that retains momentum resolution and becomes exact in the infinite-cluster limit.

Another topic we addressed was assessing the fidelity of different approaches for obtaining the phonon lifetime from Green's-function approximations. As a benchmark, we numerically fit the spectral function peaks to a Lorentzian times a linear function, yielding the linewidth $\taufit$. We then compared phonon linewidth estimates obtained by expanding the self-energy to successive orders.  We found that the conventional zeroth-order estimate $\tauz$ is accurate in the weak-scattering Rayleigh regime, but can substantially overestimate the linewidth at higher frequencies. The next estimate $\tauo$ includes the linear contribution to the real part of the self-energy, encoded by the quasiparticle weight $Z$, which removed the substantial error of $\tauz$. The final estimate $\taut$ further includes the linear contribution to the imaginary part of the self-energy, which can be important for quantitative accuracy in the higher-frequency regime.

\begin{acknowledgments}
This work was supported by the grant DE-SC0016507 funded by the U.S. Department of Energy, Office of Science, as well as the Center for Thermal Energy Transport Under Irradiation (TETI), an Energy Frontier Research Center funded by the U.S. Department of Energy, Office of Science, Office of Basic Energy Sciences.  This research used resources of the National Energy Research Scientific Computing Center, a DOE Office of Science User Facility supported by the Office of Science of the U.S. Department of Energy under Contract No. DE-AC02-05CH11231.
\end{acknowledgments}


\begin{thebibliography}{101}%
\makeatletter
\providecommand \@ifxundefined [1]{%
 \@ifx{#1\undefined}
}%
\providecommand \@ifnum [1]{%
 \ifnum #1\expandafter \@firstoftwo
 \else \expandafter \@secondoftwo
 \fi
}%
\providecommand \@ifx [1]{%
 \ifx #1\expandafter \@firstoftwo
 \else \expandafter \@secondoftwo
 \fi
}%
\providecommand \natexlab [1]{#1}%
\providecommand \enquote  [1]{``#1''}%
\providecommand \bibnamefont  [1]{#1}%
\providecommand \bibfnamefont [1]{#1}%
\providecommand \citenamefont [1]{#1}%
\providecommand \href@noop [0]{\@secondoftwo}%
\providecommand \href [0]{\begingroup \@sanitize@url \@href}%
\providecommand \@href[1]{\@@startlink{#1}\@@href}%
\providecommand \@@href[1]{\endgroup#1\@@endlink}%
\providecommand \@sanitize@url [0]{\catcode `\\12\catcode `\$12\catcode
  `\&12\catcode `\#12\catcode `\^12\catcode `\_12\catcode `\%12\relax}%
\providecommand \@@startlink[1]{}%
\providecommand \@@endlink[0]{}%
\providecommand \url  [0]{\begingroup\@sanitize@url \@url }%
\providecommand \@url [1]{\endgroup\@href {#1}{\urlprefix }}%
\providecommand \urlprefix  [0]{URL }%
\providecommand \Eprint [0]{\href }%
\providecommand \doibase [0]{https://doi.org/}%
\providecommand \selectlanguage [0]{\@gobble}%
\providecommand \bibinfo  [0]{\@secondoftwo}%
\providecommand \bibfield  [0]{\@secondoftwo}%
\providecommand \translation [1]{[#1]}%
\providecommand \BibitemOpen [0]{}%
\providecommand \bibitemStop [0]{}%
\providecommand \bibitemNoStop [0]{.\EOS\space}%
\providecommand \EOS [0]{\spacefactor3000\relax}%
\providecommand \BibitemShut  [1]{\csname bibitem#1\endcsname}%
\let\auto@bib@innerbib\@empty
\bibitem [{\citenamefont {Snyder}\ and\ \citenamefont
  {Toberer}(2008)}]{SnyderToberer2008}%
  \BibitemOpen
  \bibfield  {author} {\bibinfo {author} {\bibfnamefont {G.~J.}\ \bibnamefont
  {Snyder}}\ and\ \bibinfo {author} {\bibfnamefont {E.~S.}\ \bibnamefont
  {Toberer}},\ }\bibfield  {title} {\bibinfo {title} {Complex thermoelectric
  materials},\ }\href {https://doi.org/10.1038/nmat2090} {\bibfield  {journal}
  {\bibinfo  {journal} {Nat. Mater.}\ }\textbf {\bibinfo {volume} {7}},\
  \bibinfo {pages} {105} (\bibinfo {year} {2008})}\BibitemShut {NoStop}%
\bibitem [{\citenamefont {Hanus}\ \emph {et~al.}(2021)\citenamefont {Hanus},
  \citenamefont {Gurunathan}, \citenamefont {Lindsay}, \citenamefont {Agne},
  \citenamefont {Shi}, \citenamefont {Graham},\ and\ \citenamefont
  {Snyder}}]{Hanus2021}%
  \BibitemOpen
  \bibfield  {author} {\bibinfo {author} {\bibfnamefont {R.}~\bibnamefont
  {Hanus}}, \bibinfo {author} {\bibfnamefont {R.}~\bibnamefont {Gurunathan}},
  \bibinfo {author} {\bibfnamefont {L.}~\bibnamefont {Lindsay}}, \bibinfo
  {author} {\bibfnamefont {M.~T.}\ \bibnamefont {Agne}}, \bibinfo {author}
  {\bibfnamefont {J.}~\bibnamefont {Shi}}, \bibinfo {author} {\bibfnamefont
  {S.}~\bibnamefont {Graham}},\ and\ \bibinfo {author} {\bibfnamefont {G.~J.}\
  \bibnamefont {Snyder}},\ }\bibfield  {title} {\bibinfo {title} {Thermal
  transport in defective and disordered materials},\ }\href
  {https://doi.org/10.1063/5.0055593} {\bibfield  {journal} {\bibinfo
  {journal} {Appl. Phys. Rev.}\ }\textbf {\bibinfo {volume} {8}},\ \bibinfo
  {pages} {031311} (\bibinfo {year} {2021})}\BibitemShut {NoStop}%
\bibitem [{\citenamefont {Cardona}\ and\ \citenamefont
  {Thewalt}(2005)}]{CardonaThewalt2005}%
  \BibitemOpen
  \bibfield  {author} {\bibinfo {author} {\bibfnamefont {M.}~\bibnamefont
  {Cardona}}\ and\ \bibinfo {author} {\bibfnamefont {M.~L.~W.}\ \bibnamefont
  {Thewalt}},\ }\bibfield  {title} {\bibinfo {title} {Isotope effects on the
  optical spectra of semiconductors},\ }\href
  {https://doi.org/10.1103/RevModPhys.77.1173} {\bibfield  {journal} {\bibinfo
  {journal} {Rev. Mod. Phys.}\ }\textbf {\bibinfo {volume} {77}},\ \bibinfo
  {pages} {1173} (\bibinfo {year} {2005})}\BibitemShut {NoStop}%
\bibitem [{\citenamefont {Elliott}\ \emph {et~al.}(1974)\citenamefont
  {Elliott}, \citenamefont {Krumhansl},\ and\ \citenamefont
  {Leath}}]{Elliott1974}%
  \BibitemOpen
  \bibfield  {author} {\bibinfo {author} {\bibfnamefont {R.~J.}\ \bibnamefont
  {Elliott}}, \bibinfo {author} {\bibfnamefont {J.~A.}\ \bibnamefont
  {Krumhansl}},\ and\ \bibinfo {author} {\bibfnamefont {P.~L.}\ \bibnamefont
  {Leath}},\ }\bibfield  {title} {\bibinfo {title} {The theory and properties
  of randomly disordered crystals and related physical systems},\ }\href
  {https://doi.org/10.1103/RevModPhys.46.465} {\bibfield  {journal} {\bibinfo
  {journal} {Rev. Mod. Phys.}\ }\textbf {\bibinfo {volume} {46}},\ \bibinfo
  {pages} {465} (\bibinfo {year} {1974})}\BibitemShut {NoStop}%
\bibitem [{\citenamefont {Barker}\ and\ \citenamefont
  {Sievers}(1975)}]{BarkerSievers1975}%
  \BibitemOpen
  \bibfield  {author} {\bibinfo {author} {\bibfnamefont {A.~S.}\ \bibnamefont
  {Barker}}\ and\ \bibinfo {author} {\bibfnamefont {A.~J.}\ \bibnamefont
  {Sievers}},\ }\bibfield  {title} {\bibinfo {title} {Optical studies of the
  vibrational properties of disordered solids},\ }\href
  {https://doi.org/10.1103/RevModPhys.47.S1.2} {\bibfield  {journal} {\bibinfo
  {journal} {Rev. Mod. Phys.}\ }\textbf {\bibinfo {volume} {47}},\ \bibinfo
  {pages} {S1} (\bibinfo {year} {1975})}\BibitemShut {NoStop}%
\bibitem [{\citenamefont {van~de Walle}\ and\ \citenamefont
  {Ceder}(2002)}]{Vandewalle2002}%
  \BibitemOpen
  \bibfield  {author} {\bibinfo {author} {\bibfnamefont {A.}~\bibnamefont
  {van~de Walle}}\ and\ \bibinfo {author} {\bibfnamefont {G.}~\bibnamefont
  {Ceder}},\ }\bibfield  {title} {\bibinfo {title} {The effect of lattice
  vibrations on substitutional alloy thermodynamics},\ }\href
  {https://doi.org/10.1103/RevModPhys.74.11} {\bibfield  {journal} {\bibinfo
  {journal} {Rev. Mod. Phys.}\ }\textbf {\bibinfo {volume} {74}},\ \bibinfo
  {pages} {11} (\bibinfo {year} {2002})}\BibitemShut {NoStop}%
\bibitem [{\citenamefont {Fultz}(2010)}]{Fultz2010}%
  \BibitemOpen
  \bibfield  {author} {\bibinfo {author} {\bibfnamefont {B.}~\bibnamefont
  {Fultz}},\ }\bibfield  {title} {\bibinfo {title} {Vibrational thermodynamics
  of materials},\ }\href {https://doi.org/10.1016/j.pmatsci.2009.05.002}
  {\bibfield  {journal} {\bibinfo  {journal} {Prog. Mater. Sci.}\ }\textbf
  {\bibinfo {volume} {55}},\ \bibinfo {pages} {247} (\bibinfo {year}
  {2010})}\BibitemShut {NoStop}%
\bibitem [{\citenamefont {Payton}\ and\ \citenamefont
  {Visscher}(1967{\natexlab{a}})}]{PaytonVisscher1967}%
  \BibitemOpen
  \bibfield  {author} {\bibinfo {author} {\bibfnamefont {D.~N.}\ \bibnamefont
  {Payton}}\ and\ \bibinfo {author} {\bibfnamefont {W.~M.}\ \bibnamefont
  {Visscher}},\ }\bibfield  {title} {\bibinfo {title} {Dynamics of disordered
  harmonic lattices. {I}. {Normal}-mode frequency spectra for randomly
  disordered isotopic binary lattices},\ }\href
  {https://doi.org/10.1103/PhysRev.154.802} {\bibfield  {journal} {\bibinfo
  {journal} {Phys. Rev.}\ }\textbf {\bibinfo {volume} {154}},\ \bibinfo {pages}
  {802} (\bibinfo {year} {1967}{\natexlab{a}})}\BibitemShut {NoStop}%
\bibitem [{\citenamefont {Dean}(1972)}]{Dean1972}%
  \BibitemOpen
  \bibfield  {author} {\bibinfo {author} {\bibfnamefont {P.}~\bibnamefont
  {Dean}},\ }\bibfield  {title} {\bibinfo {title} {The vibrational properties
  of disordered systems: {Numerical} studies},\ }\href
  {https://doi.org/10.1103/RevModPhys.44.127} {\bibfield  {journal} {\bibinfo
  {journal} {Rev. Mod. Phys.}\ }\textbf {\bibinfo {volume} {44}},\ \bibinfo
  {pages} {127} (\bibinfo {year} {1972})}\BibitemShut {NoStop}%
\bibitem [{\citenamefont {Baroni}\ \emph {et~al.}(1990)\citenamefont {Baroni},
  \citenamefont {de~Gironcoli},\ and\ \citenamefont {Giannozzi}}]{Baroni1990}%
  \BibitemOpen
  \bibfield  {author} {\bibinfo {author} {\bibfnamefont {S.}~\bibnamefont
  {Baroni}}, \bibinfo {author} {\bibfnamefont {S.}~\bibnamefont
  {de~Gironcoli}},\ and\ \bibinfo {author} {\bibfnamefont {P.}~\bibnamefont
  {Giannozzi}},\ }\bibfield  {title} {\bibinfo {title} {Phonon dispersions in
  {Ga$_x$Al$_{1-x}$As} alloys},\ }\href
  {https://doi.org/10.1103/PhysRevLett.65.84} {\bibfield  {journal} {\bibinfo
  {journal} {Phys. Rev. Lett.}\ }\textbf {\bibinfo {volume} {65}},\ \bibinfo
  {pages} {84} (\bibinfo {year} {1990})}\BibitemShut {NoStop}%
\bibitem [{\citenamefont {Ku}\ \emph {et~al.}(2010)\citenamefont {Ku},
  \citenamefont {Berlijn},\ and\ \citenamefont {Lee}}]{Ku2010}%
  \BibitemOpen
  \bibfield  {author} {\bibinfo {author} {\bibfnamefont {W.}~\bibnamefont
  {Ku}}, \bibinfo {author} {\bibfnamefont {T.}~\bibnamefont {Berlijn}},\ and\
  \bibinfo {author} {\bibfnamefont {C.-C.}\ \bibnamefont {Lee}},\ }\bibfield
  {title} {\bibinfo {title} {Unfolding first-principles band structures},\
  }\href {https://doi.org/10.1103/PhysRevLett.104.216401} {\bibfield  {journal}
  {\bibinfo  {journal} {Phys. Rev. Lett.}\ }\textbf {\bibinfo {volume} {104}},\
  \bibinfo {pages} {216401} (\bibinfo {year} {2010})}\BibitemShut {NoStop}%
\bibitem [{\citenamefont {Allen}\ \emph {et~al.}(2013)\citenamefont {Allen},
  \citenamefont {Berlijn}, \citenamefont {Casavant},\ and\ \citenamefont
  {Soler}}]{Allen2013}%
  \BibitemOpen
  \bibfield  {author} {\bibinfo {author} {\bibfnamefont {P.~B.}\ \bibnamefont
  {Allen}}, \bibinfo {author} {\bibfnamefont {T.}~\bibnamefont {Berlijn}},
  \bibinfo {author} {\bibfnamefont {D.~A.}\ \bibnamefont {Casavant}},\ and\
  \bibinfo {author} {\bibfnamefont {J.~M.}\ \bibnamefont {Soler}},\ }\bibfield
  {title} {\bibinfo {title} {Recovering hidden {B}loch character: Unfolding
  electrons, phonons, and slabs},\ }\href
  {https://doi.org/10.1103/PhysRevB.87.085322} {\bibfield  {journal} {\bibinfo
  {journal} {Phys. Rev. B}\ }\textbf {\bibinfo {volume} {87}},\ \bibinfo
  {pages} {085322} (\bibinfo {year} {2013})}\BibitemShut {NoStop}%
\bibitem [{\citenamefont {Th{\'e}baud}\ \emph {et~al.}(2020)\citenamefont
  {Th{\'e}baud}, \citenamefont {Polanco}, \citenamefont {Lindsay},\ and\
  \citenamefont {Berlijn}}]{Thebaud2020}%
  \BibitemOpen
  \bibfield  {author} {\bibinfo {author} {\bibfnamefont {S.}~\bibnamefont
  {Th{\'e}baud}}, \bibinfo {author} {\bibfnamefont {C.~A.}\ \bibnamefont
  {Polanco}}, \bibinfo {author} {\bibfnamefont {L.}~\bibnamefont {Lindsay}},\
  and\ \bibinfo {author} {\bibfnamefont {T.}~\bibnamefont {Berlijn}},\
  }\bibfield  {title} {\bibinfo {title} {Success and breakdown of the
  {$T$}-matrix approximation for phonon-disorder scattering},\ }\href
  {https://doi.org/10.1103/PhysRevB.102.094206} {\bibfield  {journal} {\bibinfo
   {journal} {Phys. Rev. B}\ }\textbf {\bibinfo {volume} {102}},\ \bibinfo
  {pages} {094206} (\bibinfo {year} {2020})}\BibitemShut {NoStop}%
\bibitem [{\citenamefont {Mu}\ \emph {et~al.}(2020)\citenamefont {Mu},
  \citenamefont {Olsen}, \citenamefont {Dutta}, \citenamefont {Lindsay},
  \citenamefont {Samolyuk}, \citenamefont {Berlijn}, \citenamefont {Specht},
  \citenamefont {Jin}, \citenamefont {Bei}, \citenamefont {Hickel},
  \citenamefont {Larson},\ and\ \citenamefont {Stocks}}]{Mu2020}%
  \BibitemOpen
  \bibfield  {author} {\bibinfo {author} {\bibfnamefont {S.}~\bibnamefont
  {Mu}}, \bibinfo {author} {\bibfnamefont {R.~J.}\ \bibnamefont {Olsen}},
  \bibinfo {author} {\bibfnamefont {B.}~\bibnamefont {Dutta}}, \bibinfo
  {author} {\bibfnamefont {L.}~\bibnamefont {Lindsay}}, \bibinfo {author}
  {\bibfnamefont {G.~D.}\ \bibnamefont {Samolyuk}}, \bibinfo {author}
  {\bibfnamefont {T.}~\bibnamefont {Berlijn}}, \bibinfo {author} {\bibfnamefont
  {E.~D.}\ \bibnamefont {Specht}}, \bibinfo {author} {\bibfnamefont
  {K.}~\bibnamefont {Jin}}, \bibinfo {author} {\bibfnamefont {H.}~\bibnamefont
  {Bei}}, \bibinfo {author} {\bibfnamefont {T.}~\bibnamefont {Hickel}},
  \bibinfo {author} {\bibfnamefont {B.~C.}\ \bibnamefont {Larson}},\ and\
  \bibinfo {author} {\bibfnamefont {G.~M.}\ \bibnamefont {Stocks}},\ }\bibfield
   {title} {\bibinfo {title} {Unfolding the complexity of phonon quasi-particle
  physics in disordered materials},\ }\href
  {https://doi.org/10.1038/s41524-020-0271-3} {\bibfield  {journal} {\bibinfo
  {journal} {npj Comput. Mater.}\ }\textbf {\bibinfo {volume} {6}},\ \bibinfo
  {pages} {4} (\bibinfo {year} {2020})}\BibitemShut {NoStop}%
\bibitem [{\citenamefont {Baym}(1961)}]{Baym1961}%
  \BibitemOpen
  \bibfield  {author} {\bibinfo {author} {\bibfnamefont {G.}~\bibnamefont
  {Baym}},\ }\bibfield  {title} {\bibinfo {title} {Thermodynamic {G}reen's
  function methods in neutron scattering by crystals},\ }\href
  {https://doi.org/10.1103/PhysRev.121.741} {\bibfield  {journal} {\bibinfo
  {journal} {Phys. Rev.}\ }\textbf {\bibinfo {volume} {121}},\ \bibinfo {pages}
  {741} (\bibinfo {year} {1961})}\BibitemShut {NoStop}%
\bibitem [{\citenamefont {Mahan}(2000)}]{Mahan2013}%
  \BibitemOpen
  \bibfield  {author} {\bibinfo {author} {\bibfnamefont {G.~D.}\ \bibnamefont
  {Mahan}},\ }\href {https://doi.org/10.1007/978-1-4757-5714-9} {\emph
  {\bibinfo {title} {Many-Particle Physics}}},\ \bibinfo {edition} {3rd}\ ed.\
  (\bibinfo  {publisher} {Springer},\ \bibinfo {year} {2000})\BibitemShut
  {NoStop}%
\bibitem [{\citenamefont {Abeles}(1963)}]{Abeles1963}%
  \BibitemOpen
  \bibfield  {author} {\bibinfo {author} {\bibfnamefont {B.}~\bibnamefont
  {Abeles}},\ }\bibfield  {title} {\bibinfo {title} {Lattice thermal
  conductivity of disordered semiconductor alloys at high temperatures},\
  }\href {https://doi.org/10.1103/PhysRev.131.1906} {\bibfield  {journal}
  {\bibinfo  {journal} {Phys. Rev.}\ }\textbf {\bibinfo {volume} {131}},\
  \bibinfo {pages} {1906} (\bibinfo {year} {1963})}\BibitemShut {NoStop}%
\bibitem [{\citenamefont {Arrigoni}\ \emph {et~al.}(2018)\citenamefont
  {Arrigoni}, \citenamefont {Carrete}, \citenamefont {Mingo},\ and\
  \citenamefont {Madsen}}]{Arrigoni2018}%
  \BibitemOpen
  \bibfield  {author} {\bibinfo {author} {\bibfnamefont {M.}~\bibnamefont
  {Arrigoni}}, \bibinfo {author} {\bibfnamefont {J.}~\bibnamefont {Carrete}},
  \bibinfo {author} {\bibfnamefont {N.}~\bibnamefont {Mingo}},\ and\ \bibinfo
  {author} {\bibfnamefont {G.~K.~H.}\ \bibnamefont {Madsen}},\ }\bibfield
  {title} {\bibinfo {title} {First-principles quantitative prediction of the
  lattice thermal conductivity in random semiconductor alloys: The role of
  force-constant disorder},\ }\href
  {https://doi.org/10.1103/PhysRevB.98.115205} {\bibfield  {journal} {\bibinfo
  {journal} {Phys. Rev. B}\ }\textbf {\bibinfo {volume} {98}},\ \bibinfo
  {pages} {115205} (\bibinfo {year} {2018})}\BibitemShut {NoStop}%
\bibitem [{\citenamefont {Klemens}(1955)}]{Klemens1955}%
  \BibitemOpen
  \bibfield  {author} {\bibinfo {author} {\bibfnamefont {P.~G.}\ \bibnamefont
  {Klemens}},\ }\bibfield  {title} {\bibinfo {title} {The scattering of
  low-frequency lattice waves by static imperfections},\ }\href
  {https://doi.org/10.1088/0370-1298/68/12/303} {\bibfield  {journal} {\bibinfo
   {journal} {Proc. Phys. Soc. London, Sect. A}\ }\textbf {\bibinfo {volume}
  {68}},\ \bibinfo {pages} {1113} (\bibinfo {year} {1955})}\BibitemShut
  {NoStop}%
\bibitem [{\citenamefont {Tamura}(1983)}]{Tamura1983}%
  \BibitemOpen
  \bibfield  {author} {\bibinfo {author} {\bibfnamefont {S.-i.}\ \bibnamefont
  {Tamura}},\ }\bibfield  {title} {\bibinfo {title} {Isotope scattering of
  dispersive phonons in {Ge}},\ }\href
  {https://doi.org/10.1103/PhysRevB.27.858} {\bibfield  {journal} {\bibinfo
  {journal} {Phys. Rev. B}\ }\textbf {\bibinfo {volume} {27}},\ \bibinfo
  {pages} {858} (\bibinfo {year} {1983})}\BibitemShut {NoStop}%
\bibitem [{\citenamefont {Foldy}(1945)}]{Foldy1945}%
  \BibitemOpen
  \bibfield  {author} {\bibinfo {author} {\bibfnamefont {L.~L.}\ \bibnamefont
  {Foldy}},\ }\bibfield  {title} {\bibinfo {title} {The multiple scattering of
  waves. {I}. general theory of isotropic scattering by randomly distributed
  scatterers},\ }\href {https://doi.org/10.1103/PhysRev.67.107} {\bibfield
  {journal} {\bibinfo  {journal} {Phys. Rev.}\ }\textbf {\bibinfo {volume}
  {67}},\ \bibinfo {pages} {107} (\bibinfo {year} {1945})}\BibitemShut
  {NoStop}%
\bibitem [{\citenamefont {van Rossum}\ and\ \citenamefont
  {Nieuwenhuizen}(1999)}]{vanRossum1999}%
  \BibitemOpen
  \bibfield  {author} {\bibinfo {author} {\bibfnamefont {M.~C.~W.}\
  \bibnamefont {van Rossum}}\ and\ \bibinfo {author} {\bibfnamefont {T.~M.}\
  \bibnamefont {Nieuwenhuizen}},\ }\bibfield  {title} {\bibinfo {title}
  {Multiple scattering of classical waves: microscopy, mesoscopy, and
  diffusion},\ }\href {https://doi.org/10.1103/RevModPhys.71.313} {\bibfield
  {journal} {\bibinfo  {journal} {Rev. Mod. Phys.}\ }\textbf {\bibinfo {volume}
  {71}},\ \bibinfo {pages} {313} (\bibinfo {year} {1999})}\BibitemShut
  {NoStop}%
\bibitem [{\citenamefont {Soven}(1967)}]{Soven1967}%
  \BibitemOpen
  \bibfield  {author} {\bibinfo {author} {\bibfnamefont {P.}~\bibnamefont
  {Soven}},\ }\bibfield  {title} {\bibinfo {title} {Coherent-potential model of
  substitutional disordered alloys},\ }\href
  {https://doi.org/10.1103/PhysRev.156.809} {\bibfield  {journal} {\bibinfo
  {journal} {Phys. Rev.}\ }\textbf {\bibinfo {volume} {156}},\ \bibinfo {pages}
  {809} (\bibinfo {year} {1967})}\BibitemShut {NoStop}%
\bibitem [{\citenamefont {Taylor}(1967)}]{DWTaylor1967}%
  \BibitemOpen
  \bibfield  {author} {\bibinfo {author} {\bibfnamefont {D.~W.}\ \bibnamefont
  {Taylor}},\ }\bibfield  {title} {\bibinfo {title} {Vibrational properties of
  imperfect crystals with large defect concentrations},\ }\href
  {https://doi.org/10.1103/PhysRev.156.1017} {\bibfield  {journal} {\bibinfo
  {journal} {Phys. Rev.}\ }\textbf {\bibinfo {volume} {156}},\ \bibinfo {pages}
  {1017} (\bibinfo {year} {1967})}\BibitemShut {NoStop}%
\bibitem [{\citenamefont {Velick{\'y}}\ \emph {et~al.}(1968)\citenamefont
  {Velick{\'y}}, \citenamefont {Kirkpatrick},\ and\ \citenamefont
  {Ehrenreich}}]{Velick1968}%
  \BibitemOpen
  \bibfield  {author} {\bibinfo {author} {\bibfnamefont {B.}~\bibnamefont
  {Velick{\'y}}}, \bibinfo {author} {\bibfnamefont {S.}~\bibnamefont
  {Kirkpatrick}},\ and\ \bibinfo {author} {\bibfnamefont {H.}~\bibnamefont
  {Ehrenreich}},\ }\bibfield  {title} {\bibinfo {title} {Single-site
  approximations in the electronic theory of simple binary alloys},\ }\href
  {https://doi.org/10.1103/PhysRev.175.747} {\bibfield  {journal} {\bibinfo
  {journal} {Phys. Rev.}\ }\textbf {\bibinfo {volume} {175}},\ \bibinfo {pages}
  {747} (\bibinfo {year} {1968})}\BibitemShut {NoStop}%
\bibitem [{\citenamefont {Velick{\'y}}(1969)}]{Velick1969}%
  \BibitemOpen
  \bibfield  {author} {\bibinfo {author} {\bibfnamefont {B.}~\bibnamefont
  {Velick{\'y}}},\ }\bibfield  {title} {\bibinfo {title} {Theory of electronic
  transport in disordered binary alloys: Coherent-potential approximation},\
  }\href {https://doi.org/10.1103/PhysRev.184.614} {\bibfield  {journal}
  {\bibinfo  {journal} {Phys. Rev.}\ }\textbf {\bibinfo {volume} {184}},\
  \bibinfo {pages} {614} (\bibinfo {year} {1969})}\BibitemShut {NoStop}%
\bibitem [{\citenamefont {Soven}(1969)}]{Soven1969}%
  \BibitemOpen
  \bibfield  {author} {\bibinfo {author} {\bibfnamefont {P.}~\bibnamefont
  {Soven}},\ }\bibfield  {title} {\bibinfo {title} {Contribution to the theory
  of disordered alloys},\ }\href {https://doi.org/10.1103/PhysRev.178.1136}
  {\bibfield  {journal} {\bibinfo  {journal} {Phys. Rev.}\ }\textbf {\bibinfo
  {volume} {178}},\ \bibinfo {pages} {1136} (\bibinfo {year}
  {1969})}\BibitemShut {NoStop}%
\bibitem [{\citenamefont {Yonezawa}\ and\ \citenamefont
  {Morigaki}(1973)}]{Yonezawa1973}%
  \BibitemOpen
  \bibfield  {author} {\bibinfo {author} {\bibfnamefont {F.}~\bibnamefont
  {Yonezawa}}\ and\ \bibinfo {author} {\bibfnamefont {K.}~\bibnamefont
  {Morigaki}},\ }\bibfield  {title} {\bibinfo {title} {Coherent potential
  approximation: Basic concepts and applications},\ }\href
  {https://doi.org/10.1143/PTPS.53.1} {\bibfield  {journal} {\bibinfo
  {journal} {Prog. Theor. Phys. Suppl.}\ }\textbf {\bibinfo {volume} {53}},\
  \bibinfo {pages} {1} (\bibinfo {year} {1973})}\BibitemShut {NoStop}%
\bibitem [{\citenamefont {Aiyer}\ \emph {et~al.}(1969)\citenamefont {Aiyer},
  \citenamefont {Elliott}, \citenamefont {Krumhansl},\ and\ \citenamefont
  {Leath}}]{Aiyer1969}%
  \BibitemOpen
  \bibfield  {author} {\bibinfo {author} {\bibfnamefont {R.~N.}\ \bibnamefont
  {Aiyer}}, \bibinfo {author} {\bibfnamefont {R.~J.}\ \bibnamefont {Elliott}},
  \bibinfo {author} {\bibfnamefont {J.~A.}\ \bibnamefont {Krumhansl}},\ and\
  \bibinfo {author} {\bibfnamefont {P.~L.}\ \bibnamefont {Leath}},\ }\bibfield
  {title} {\bibinfo {title} {Pair effects and self-consistent corrections in
  disordered alloys},\ }\href {https://doi.org/10.1103/PhysRev.181.1006}
  {\bibfield  {journal} {\bibinfo  {journal} {Phys. Rev.}\ }\textbf {\bibinfo
  {volume} {181}},\ \bibinfo {pages} {1006} (\bibinfo {year}
  {1969})}\BibitemShut {NoStop}%
\bibitem [{\citenamefont {Nickel}\ and\ \citenamefont
  {Krumhansl}(1971)}]{Nickel1971}%
  \BibitemOpen
  \bibfield  {author} {\bibinfo {author} {\bibfnamefont {B.~G.}\ \bibnamefont
  {Nickel}}\ and\ \bibinfo {author} {\bibfnamefont {J.~A.}\ \bibnamefont
  {Krumhansl}},\ }\bibfield  {title} {\bibinfo {title} {Self-consistent average
  {G}reen's function in random lattices: A generalized coherent-potential
  approximation ($n$) and its diagrammatic equivalents},\ }\href
  {https://doi.org/10.1103/PhysRevB.4.4354} {\bibfield  {journal} {\bibinfo
  {journal} {Phys. Rev. B}\ }\textbf {\bibinfo {volume} {4}},\ \bibinfo {pages}
  {4354} (\bibinfo {year} {1971})}\BibitemShut {NoStop}%
\bibitem [{\citenamefont {Butler}(1973)}]{Butler1973}%
  \BibitemOpen
  \bibfield  {author} {\bibinfo {author} {\bibfnamefont {W.~H.}\ \bibnamefont
  {Butler}},\ }\bibfield  {title} {\bibinfo {title} {Self-consistent cluster
  theory of disordered alloys},\ }\href
  {https://doi.org/10.1103/PhysRevB.8.4499} {\bibfield  {journal} {\bibinfo
  {journal} {Phys. Rev. B}\ }\textbf {\bibinfo {volume} {8}},\ \bibinfo {pages}
  {4499} (\bibinfo {year} {1973})}\BibitemShut {NoStop}%
\bibitem [{\citenamefont {Nickel}\ and\ \citenamefont
  {Butler}(1973)}]{Nickel1973}%
  \BibitemOpen
  \bibfield  {author} {\bibinfo {author} {\bibfnamefont {B.~G.}\ \bibnamefont
  {Nickel}}\ and\ \bibinfo {author} {\bibfnamefont {W.~H.}\ \bibnamefont
  {Butler}},\ }\bibfield  {title} {\bibinfo {title} {Problems in
  strong-scattering binary alloys},\ }\href
  {https://doi.org/10.1103/PhysRevLett.30.373} {\bibfield  {journal} {\bibinfo
  {journal} {Phys. Rev. Lett.}\ }\textbf {\bibinfo {volume} {30}},\ \bibinfo
  {pages} {373} (\bibinfo {year} {1973})}\BibitemShut {NoStop}%
\bibitem [{\citenamefont {Tsukada}(1969)}]{Tsukada1969}%
  \BibitemOpen
  \bibfield  {author} {\bibinfo {author} {\bibfnamefont {M.}~\bibnamefont
  {Tsukada}},\ }\bibfield  {title} {\bibinfo {title} {A new method for the
  electronic structure of random lattice---the coexistence of the local and the
  band character},\ }\href {https://doi.org/10.1143/JPSJ.26.684} {\bibfield
  {journal} {\bibinfo  {journal} {J. Phys. Soc. Jpn.}\ }\textbf {\bibinfo
  {volume} {26}},\ \bibinfo {pages} {684} (\bibinfo {year} {1969})}\BibitemShut
  {NoStop}%
\bibitem [{\citenamefont {Tsukada}(1972)}]{TsukadaMasaru1972}%
  \BibitemOpen
  \bibfield  {author} {\bibinfo {author} {\bibfnamefont {M.}~\bibnamefont
  {Tsukada}},\ }\bibfield  {title} {\bibinfo {title} {Contribution to the many
  site theory of the disordered system},\ }\href
  {https://doi.org/10.1143/JPSJ.32.1475} {\bibfield  {journal} {\bibinfo
  {journal} {J. Phys. Soc. Jpn.}\ }\textbf {\bibinfo {volume} {32}},\ \bibinfo
  {pages} {1475} (\bibinfo {year} {1972})}\BibitemShut {NoStop}%
\bibitem [{\citenamefont {Gonis}(1992)}]{Gonis1992}%
  \BibitemOpen
  \bibfield  {author} {\bibinfo {author} {\bibfnamefont {A.}~\bibnamefont
  {Gonis}},\ }\href@noop {} {\emph {\bibinfo {title} {Green Functions for
  Ordered and Disordered Systems}}},\ Studies in Mathematical Physics\
  (\bibinfo  {publisher} {North-Holland},\ \bibinfo {year} {1992})\BibitemShut
  {NoStop}%
\bibitem [{\citenamefont {Gonis}\ and\ \citenamefont
  {Garland}(1977)}]{Gonis1977}%
  \BibitemOpen
  \bibfield  {author} {\bibinfo {author} {\bibfnamefont {A.}~\bibnamefont
  {Gonis}}\ and\ \bibinfo {author} {\bibfnamefont {J.~W.}\ \bibnamefont
  {Garland}},\ }\bibfield  {title} {\bibinfo {title} {Multishell method: Exact
  treatment of a cluster in an effective medium},\ }\href
  {https://doi.org/10.1103/PhysRevB.16.2424} {\bibfield  {journal} {\bibinfo
  {journal} {Phys. Rev. B}\ }\textbf {\bibinfo {volume} {16}},\ \bibinfo
  {pages} {2424} (\bibinfo {year} {1977})}\BibitemShut {NoStop}%
\bibitem [{\citenamefont {Myles}\ and\ \citenamefont
  {Dow}(1979)}]{MylesDow1979}%
  \BibitemOpen
  \bibfield  {author} {\bibinfo {author} {\bibfnamefont {C.~W.}\ \bibnamefont
  {Myles}}\ and\ \bibinfo {author} {\bibfnamefont {J.~D.}\ \bibnamefont
  {Dow}},\ }\bibfield  {title} {\bibinfo {title} {Theory of alloys. {I}.
  embedded-cluster calculations of phonon spectra for a one-dimensional binary
  alloy},\ }\href {https://doi.org/10.1103/PhysRevB.19.4939} {\bibfield
  {journal} {\bibinfo  {journal} {Phys. Rev. B}\ }\textbf {\bibinfo {volume}
  {19}},\ \bibinfo {pages} {4939} (\bibinfo {year} {1979})}\BibitemShut
  {NoStop}%
\bibitem [{\citenamefont {Mills}\ and\ \citenamefont
  {Ratanavararaksa}(1978)}]{Mills1978}%
  \BibitemOpen
  \bibfield  {author} {\bibinfo {author} {\bibfnamefont {R.}~\bibnamefont
  {Mills}}\ and\ \bibinfo {author} {\bibfnamefont {P.}~\bibnamefont
  {Ratanavararaksa}},\ }\bibfield  {title} {\bibinfo {title} {Analytic
  approximation for substitutional alloys},\ }\href
  {https://doi.org/10.1103/PhysRevB.18.5291} {\bibfield  {journal} {\bibinfo
  {journal} {Phys. Rev. B}\ }\textbf {\bibinfo {volume} {18}},\ \bibinfo
  {pages} {5291} (\bibinfo {year} {1978})}\BibitemShut {NoStop}%
\bibitem [{\citenamefont {Kaplan}\ \emph {et~al.}(1980)\citenamefont {Kaplan},
  \citenamefont {Leath}, \citenamefont {Gray},\ and\ \citenamefont
  {Diehl}}]{Kaplan1980}%
  \BibitemOpen
  \bibfield  {author} {\bibinfo {author} {\bibfnamefont {T.}~\bibnamefont
  {Kaplan}}, \bibinfo {author} {\bibfnamefont {P.~L.}\ \bibnamefont {Leath}},
  \bibinfo {author} {\bibfnamefont {L.~J.}\ \bibnamefont {Gray}},\ and\
  \bibinfo {author} {\bibfnamefont {H.~W.}\ \bibnamefont {Diehl}},\ }\bibfield
  {title} {\bibinfo {title} {Self-consistent cluster theory for systems with
  off-diagonal disorder},\ }\href {https://doi.org/10.1103/PhysRevB.21.4230}
  {\bibfield  {journal} {\bibinfo  {journal} {Phys. Rev. B}\ }\textbf {\bibinfo
  {volume} {21}},\ \bibinfo {pages} {4230} (\bibinfo {year}
  {1980})}\BibitemShut {NoStop}%
\bibitem [{\citenamefont {Pisani}\ and\ \citenamefont
  {Marchese}(1984)}]{Pisani1984}%
  \BibitemOpen
  \bibfield  {author} {\bibinfo {author} {\bibfnamefont {C.}~\bibnamefont
  {Pisani}}\ and\ \bibinfo {author} {\bibfnamefont {E.}~\bibnamefont
  {Marchese}},\ }\bibfield  {title} {\bibinfo {title} {Critical analysis and
  simplified formulation of the travelling cluster approximation for disordered
  systems},\ }\href {https://doi.org/10.1002/pssb.2221250233} {\bibfield
  {journal} {\bibinfo  {journal} {Phys. Status Solidi B}\ }\textbf {\bibinfo
  {volume} {125}},\ \bibinfo {pages} {721} (\bibinfo {year}
  {1984})}\BibitemShut {NoStop}%
\bibitem [{\citenamefont {Hettler}\ \emph {et~al.}(1998)\citenamefont
  {Hettler}, \citenamefont {Tahvildar-Zadeh}, \citenamefont {Jarrell},
  \citenamefont {Pruschke},\ and\ \citenamefont {Krishnamurthy}}]{Hettler1998}%
  \BibitemOpen
  \bibfield  {author} {\bibinfo {author} {\bibfnamefont {M.~H.}\ \bibnamefont
  {Hettler}}, \bibinfo {author} {\bibfnamefont {A.~N.}\ \bibnamefont
  {Tahvildar-Zadeh}}, \bibinfo {author} {\bibfnamefont {M.}~\bibnamefont
  {Jarrell}}, \bibinfo {author} {\bibfnamefont {T.}~\bibnamefont {Pruschke}},\
  and\ \bibinfo {author} {\bibfnamefont {H.~R.}\ \bibnamefont
  {Krishnamurthy}},\ }\bibfield  {title} {\bibinfo {title} {Nonlocal dynamical
  correlations of strongly interacting electron systems},\ }\href
  {https://doi.org/10.1103/PhysRevB.58.R7475} {\bibfield  {journal} {\bibinfo
  {journal} {Phys. Rev. B}\ }\textbf {\bibinfo {volume} {58}},\ \bibinfo
  {pages} {R7475} (\bibinfo {year} {1998})}\BibitemShut {NoStop}%
\bibitem [{\citenamefont {Hettler}\ \emph {et~al.}(2000)\citenamefont
  {Hettler}, \citenamefont {Mukherjee}, \citenamefont {Jarrell},\ and\
  \citenamefont {Krishnamurthy}}]{Hettler2000}%
  \BibitemOpen
  \bibfield  {author} {\bibinfo {author} {\bibfnamefont {M.~H.}\ \bibnamefont
  {Hettler}}, \bibinfo {author} {\bibfnamefont {M.}~\bibnamefont {Mukherjee}},
  \bibinfo {author} {\bibfnamefont {M.}~\bibnamefont {Jarrell}},\ and\ \bibinfo
  {author} {\bibfnamefont {H.~R.}\ \bibnamefont {Krishnamurthy}},\ }\bibfield
  {title} {\bibinfo {title} {Dynamical cluster approximation: Nonlocal dynamics
  of correlated electron systems},\ }\href
  {https://doi.org/10.1103/PhysRevB.61.12739} {\bibfield  {journal} {\bibinfo
  {journal} {Phys. Rev. B}\ }\textbf {\bibinfo {volume} {61}},\ \bibinfo
  {pages} {12739} (\bibinfo {year} {2000})}\BibitemShut {NoStop}%
\bibitem [{\citenamefont {Jarrell}\ and\ \citenamefont
  {Krishnamurthy}(2001)}]{Jarrell2001}%
  \BibitemOpen
  \bibfield  {author} {\bibinfo {author} {\bibfnamefont {M.}~\bibnamefont
  {Jarrell}}\ and\ \bibinfo {author} {\bibfnamefont {H.~R.}\ \bibnamefont
  {Krishnamurthy}},\ }\bibfield  {title} {\bibinfo {title} {Systematic and
  causal corrections to the coherent potential approximation},\ }\href
  {https://doi.org/10.1103/PhysRevB.63.125102} {\bibfield  {journal} {\bibinfo
  {journal} {Phys. Rev. B}\ }\textbf {\bibinfo {volume} {63}},\ \bibinfo
  {pages} {125102} (\bibinfo {year} {2001})}\BibitemShut {NoStop}%
\bibitem [{\citenamefont {Mondal}\ \emph {et~al.}(2017)\citenamefont {Mondal},
  \citenamefont {Vidhyadhiraja}, \citenamefont {Berlijn}, \citenamefont
  {Moreno},\ and\ \citenamefont {Jarrell}}]{Mondal2017}%
  \BibitemOpen
  \bibfield  {author} {\bibinfo {author} {\bibfnamefont {W.~R.}\ \bibnamefont
  {Mondal}}, \bibinfo {author} {\bibfnamefont {N.~S.}\ \bibnamefont
  {Vidhyadhiraja}}, \bibinfo {author} {\bibfnamefont {T.}~\bibnamefont
  {Berlijn}}, \bibinfo {author} {\bibfnamefont {J.}~\bibnamefont {Moreno}},\
  and\ \bibinfo {author} {\bibfnamefont {M.}~\bibnamefont {Jarrell}},\
  }\bibfield  {title} {\bibinfo {title} {Localization of phonons in
  mass-disordered alloys: A typical medium dynamical cluster approach},\ }\href
  {https://doi.org/10.1103/PhysRevB.96.014203} {\bibfield  {journal} {\bibinfo
  {journal} {Phys. Rev. B}\ }\textbf {\bibinfo {volume} {96}},\ \bibinfo
  {pages} {014203} (\bibinfo {year} {2017})}\BibitemShut {NoStop}%
\bibitem [{\citenamefont {Mondal}\ \emph {et~al.}(2019)\citenamefont {Mondal},
  \citenamefont {Berlijn}, \citenamefont {Jarrell},\ and\ \citenamefont
  {Vidhyadhiraja}}]{Mondal2019}%
  \BibitemOpen
  \bibfield  {author} {\bibinfo {author} {\bibfnamefont {W.~R.}\ \bibnamefont
  {Mondal}}, \bibinfo {author} {\bibfnamefont {T.}~\bibnamefont {Berlijn}},
  \bibinfo {author} {\bibfnamefont {M.}~\bibnamefont {Jarrell}},\ and\ \bibinfo
  {author} {\bibfnamefont {N.~S.}\ \bibnamefont {Vidhyadhiraja}},\ }\bibfield
  {title} {\bibinfo {title} {Phonon localization in binary alloys with diagonal
  and off-diagonal disorder: A cluster {G}reen's function approach},\ }\href
  {https://doi.org/10.1103/PhysRevB.99.134203} {\bibfield  {journal} {\bibinfo
  {journal} {Phys. Rev. B}\ }\textbf {\bibinfo {volume} {99}},\ \bibinfo
  {pages} {134203} (\bibinfo {year} {2019})}\BibitemShut {NoStop}%
\bibitem [{\citenamefont {Mondal}\ \emph {et~al.}(2026)\citenamefont {Mondal},
  \citenamefont {Berlijn}, \citenamefont {Vidhyadhiraja},\ and\ \citenamefont
  {Terletska}}]{Mondal2026}%
  \BibitemOpen
  \bibfield  {author} {\bibinfo {author} {\bibfnamefont {W.~R.}\ \bibnamefont
  {Mondal}}, \bibinfo {author} {\bibfnamefont {T.}~\bibnamefont {Berlijn}},
  \bibinfo {author} {\bibfnamefont {N.~S.}\ \bibnamefont {Vidhyadhiraja}},\
  and\ \bibinfo {author} {\bibfnamefont {H.}~\bibnamefont {Terletska}},\
  }\bibfield  {title} {\bibinfo {title} {Typical medium cluster approach for
  multibranch phonon localization},\ }\href {https://doi.org/10.1103/4wh9-x4vj}
  {\bibfield  {journal} {\bibinfo  {journal} {Phys. Rev. B}\ }\textbf {\bibinfo
  {volume} {113}},\ \bibinfo {pages} {064203} (\bibinfo {year}
  {2026})}\BibitemShut {NoStop}%
\bibitem [{sup()}]{supplementary}%
  \BibitemOpen
  \href@noop {} {}\bibinfo {note} {See Supplemental Material at [URL will be
  inserted by publisher] for additional computational details and results,
  which includes
  Refs.~\cite{Kubo1957,Maier2005,GonisGarland1978,Bouchbinder2018,Kresse1996a,Kresse1996b,Perdew1996,Blochl1994,Kresse1999,Blochl1994b}.}\BibitemShut
  {Stop}%
\bibitem [{\citenamefont {Kubo}(1957)}]{Kubo1957}%
  \BibitemOpen
  \bibfield  {author} {\bibinfo {author} {\bibfnamefont {R.}~\bibnamefont
  {Kubo}},\ }\bibfield  {title} {\bibinfo {title} {Statistical-mechanical
  theory of irreversible processes. {I}. {G}eneral theory and simple
  applications to magnetic and conduction problems},\ }\href
  {https://doi.org/10.1143/JPSJ.12.570} {\bibfield  {journal} {\bibinfo
  {journal} {J. Phys. Soc. Jpn.}\ }\textbf {\bibinfo {volume} {12}},\ \bibinfo
  {pages} {570} (\bibinfo {year} {1957})}\BibitemShut {NoStop}%
\bibitem [{\citenamefont {Maier}\ \emph {et~al.}(2005)\citenamefont {Maier},
  \citenamefont {Jarrell}, \citenamefont {Pruschke},\ and\ \citenamefont
  {Hettler}}]{Maier2005}%
  \BibitemOpen
  \bibfield  {author} {\bibinfo {author} {\bibfnamefont {T.}~\bibnamefont
  {Maier}}, \bibinfo {author} {\bibfnamefont {M.}~\bibnamefont {Jarrell}},
  \bibinfo {author} {\bibfnamefont {T.}~\bibnamefont {Pruschke}},\ and\
  \bibinfo {author} {\bibfnamefont {M.~H.}\ \bibnamefont {Hettler}},\
  }\bibfield  {title} {\bibinfo {title} {Quantum cluster theories},\ }\href
  {https://doi.org/10.1103/RevModPhys.77.1027} {\bibfield  {journal} {\bibinfo
  {journal} {Rev. Mod. Phys.}\ }\textbf {\bibinfo {volume} {77}},\ \bibinfo
  {pages} {1027} (\bibinfo {year} {2005})}\BibitemShut {NoStop}%
\bibitem [{\citenamefont {Gonis}\ and\ \citenamefont
  {Garland}(1978)}]{GonisGarland1978}%
  \BibitemOpen
  \bibfield  {author} {\bibinfo {author} {\bibfnamefont {A.}~\bibnamefont
  {Gonis}}\ and\ \bibinfo {author} {\bibfnamefont {J.~W.}\ \bibnamefont
  {Garland}},\ }\bibfield  {title} {\bibinfo {title} {Self-consistent cluster
  theories for alloys with diagonal and off-diagonal disorder},\ }\href
  {https://doi.org/10.1103/PhysRevB.18.3999} {\bibfield  {journal} {\bibinfo
  {journal} {Phys. Rev. B}\ }\textbf {\bibinfo {volume} {18}},\ \bibinfo
  {pages} {3999} (\bibinfo {year} {1978})}\BibitemShut {NoStop}%
\bibitem [{\citenamefont {Bouchbinder}\ and\ \citenamefont
  {Lerner}(2018)}]{Bouchbinder2018}%
  \BibitemOpen
  \bibfield  {author} {\bibinfo {author} {\bibfnamefont {E.}~\bibnamefont
  {Bouchbinder}}\ and\ \bibinfo {author} {\bibfnamefont {E.}~\bibnamefont
  {Lerner}},\ }\bibfield  {title} {\bibinfo {title} {Universal disorder-induced
  broadening of phonon bands: from disordered lattices to glasses},\ }\href
  {https://doi.org/10.1088/1367-2630/aacef4} {\bibfield  {journal} {\bibinfo
  {journal} {New J. Phys.}\ }\textbf {\bibinfo {volume} {20}},\ \bibinfo
  {pages} {073022} (\bibinfo {year} {2018})}\BibitemShut {NoStop}%
\bibitem [{\citenamefont {Kresse}\ and\ \citenamefont
  {Furthm{\"u}ller}(1996{\natexlab{a}})}]{Kresse1996a}%
  \BibitemOpen
  \bibfield  {author} {\bibinfo {author} {\bibfnamefont {G.}~\bibnamefont
  {Kresse}}\ and\ \bibinfo {author} {\bibfnamefont {J.}~\bibnamefont
  {Furthm{\"u}ller}},\ }\bibfield  {title} {\bibinfo {title} {Efficient
  iterative schemes for ab initio total-energy calculations using a plane-wave
  basis set},\ }\href {https://doi.org/10.1103/PhysRevB.54.11169} {\bibfield
  {journal} {\bibinfo  {journal} {Phys. Rev. B}\ }\textbf {\bibinfo {volume}
  {54}},\ \bibinfo {pages} {11169} (\bibinfo {year}
  {1996}{\natexlab{a}})}\BibitemShut {NoStop}%
\bibitem [{\citenamefont {Kresse}\ and\ \citenamefont
  {Furthm{\"u}ller}(1996{\natexlab{b}})}]{Kresse1996b}%
  \BibitemOpen
  \bibfield  {author} {\bibinfo {author} {\bibfnamefont {G.}~\bibnamefont
  {Kresse}}\ and\ \bibinfo {author} {\bibfnamefont {J.}~\bibnamefont
  {Furthm{\"u}ller}},\ }\bibfield  {title} {\bibinfo {title} {Efficiency of
  ab-initio total energy calculations for metals and semiconductors using a
  plane-wave basis set},\ }\href {https://doi.org/10.1016/0927-0256(96)00008-0}
  {\bibfield  {journal} {\bibinfo  {journal} {Comput. Mater. Sci.}\ }\textbf
  {\bibinfo {volume} {6}},\ \bibinfo {pages} {15} (\bibinfo {year}
  {1996}{\natexlab{b}})}\BibitemShut {NoStop}%
\bibitem [{\citenamefont {Perdew}\ \emph {et~al.}(1996)\citenamefont {Perdew},
  \citenamefont {Burke},\ and\ \citenamefont {Ernzerhof}}]{Perdew1996}%
  \BibitemOpen
  \bibfield  {author} {\bibinfo {author} {\bibfnamefont {J.~P.}\ \bibnamefont
  {Perdew}}, \bibinfo {author} {\bibfnamefont {K.}~\bibnamefont {Burke}},\ and\
  \bibinfo {author} {\bibfnamefont {M.}~\bibnamefont {Ernzerhof}},\ }\bibfield
  {title} {\bibinfo {title} {Generalized gradient approximation made simple},\
  }\href {https://doi.org/10.1103/PhysRevLett.77.3865} {\bibfield  {journal}
  {\bibinfo  {journal} {Phys. Rev. Lett.}\ }\textbf {\bibinfo {volume} {77}},\
  \bibinfo {pages} {3865} (\bibinfo {year} {1996})}\BibitemShut {NoStop}%
\bibitem [{\citenamefont {Bl{\"o}chl}(1994)}]{Blochl1994}%
  \BibitemOpen
  \bibfield  {author} {\bibinfo {author} {\bibfnamefont {P.~E.}\ \bibnamefont
  {Bl{\"o}chl}},\ }\bibfield  {title} {\bibinfo {title} {Projector
  augmented-wave method},\ }\href {https://doi.org/10.1103/PhysRevB.50.17953}
  {\bibfield  {journal} {\bibinfo  {journal} {Phys. Rev. B}\ }\textbf {\bibinfo
  {volume} {50}},\ \bibinfo {pages} {17953} (\bibinfo {year}
  {1994})}\BibitemShut {NoStop}%
\bibitem [{\citenamefont {Kresse}\ and\ \citenamefont
  {Joubert}(1999)}]{Kresse1999}%
  \BibitemOpen
  \bibfield  {author} {\bibinfo {author} {\bibfnamefont {G.}~\bibnamefont
  {Kresse}}\ and\ \bibinfo {author} {\bibfnamefont {D.}~\bibnamefont
  {Joubert}},\ }\bibfield  {title} {\bibinfo {title} {From ultrasoft
  pseudopotentials to the projector augmented-wave method},\ }\href
  {https://doi.org/10.1103/PhysRevB.59.1758} {\bibfield  {journal} {\bibinfo
  {journal} {Phys. Rev. B}\ }\textbf {\bibinfo {volume} {59}},\ \bibinfo
  {pages} {1758} (\bibinfo {year} {1999})}\BibitemShut {NoStop}%
\bibitem [{\citenamefont {Bl{\"o}chl}\ \emph {et~al.}(1994)\citenamefont
  {Bl{\"o}chl}, \citenamefont {Jepsen},\ and\ \citenamefont
  {Andersen}}]{Blochl1994b}%
  \BibitemOpen
  \bibfield  {author} {\bibinfo {author} {\bibfnamefont {P.~E.}\ \bibnamefont
  {Bl{\"o}chl}}, \bibinfo {author} {\bibfnamefont {O.}~\bibnamefont {Jepsen}},\
  and\ \bibinfo {author} {\bibfnamefont {O.~K.}\ \bibnamefont {Andersen}},\
  }\bibfield  {title} {\bibinfo {title} {Improved tetrahedron method for
  {B}rillouin-zone integrations},\ }\href
  {https://doi.org/10.1103/PhysRevB.49.16223} {\bibfield  {journal} {\bibinfo
  {journal} {Phys. Rev. B}\ }\textbf {\bibinfo {volume} {49}},\ \bibinfo
  {pages} {16223} (\bibinfo {year} {1994})}\BibitemShut {NoStop}%
\bibitem [{\citenamefont {Elliott}\ and\ \citenamefont
  {Taylor}(1967)}]{ElliottTaylor1967}%
  \BibitemOpen
  \bibfield  {author} {\bibinfo {author} {\bibfnamefont {R.~J.}\ \bibnamefont
  {Elliott}}\ and\ \bibinfo {author} {\bibfnamefont {D.~W.}\ \bibnamefont
  {Taylor}},\ }\bibfield  {title} {\bibinfo {title} {Vibrations of random
  dilute alloys},\ }\href {https://doi.org/10.1098/rspa.1967.0012} {\bibfield
  {journal} {\bibinfo  {journal} {Proc. R. Soc. London, Ser. A}\ }\textbf
  {\bibinfo {volume} {296}},\ \bibinfo {pages} {161} (\bibinfo {year}
  {1967})}\BibitemShut {NoStop}%
\bibitem [{\citenamefont {Hartmann}(1968)}]{Hartmann1968}%
  \BibitemOpen
  \bibfield  {author} {\bibinfo {author} {\bibfnamefont {W.~M.}\ \bibnamefont
  {Hartmann}},\ }\bibfield  {title} {\bibinfo {title} {Theory of the vibrations
  of dilute alloys with short-range order},\ }\href
  {https://doi.org/10.1103/PhysRev.172.677} {\bibfield  {journal} {\bibinfo
  {journal} {Phys. Rev.}\ }\textbf {\bibinfo {volume} {172}},\ \bibinfo {pages}
  {677} (\bibinfo {year} {1968})}\BibitemShut {NoStop}%
\bibitem [{\citenamefont {Bruno}\ and\ \citenamefont
  {Taylor}(1971)}]{Bruno1971}%
  \BibitemOpen
  \bibfield  {author} {\bibinfo {author} {\bibfnamefont {R.}~\bibnamefont
  {Bruno}}\ and\ \bibinfo {author} {\bibfnamefont {D.~W.}\ \bibnamefont
  {Taylor}},\ }\bibfield  {title} {\bibinfo {title} {Calculation of the
  frequencies and widths of phonons in {Cu$_{0.97}$Au$_{0.03}$}},\ }\href
  {https://doi.org/10.1139/p71-296} {\bibfield  {journal} {\bibinfo  {journal}
  {Can. J. Phys.}\ }\textbf {\bibinfo {volume} {49}},\ \bibinfo {pages} {2496}
  (\bibinfo {year} {1971})}\BibitemShut {NoStop}%
\bibitem [{\citenamefont {Kesharwani}\ and\ \citenamefont
  {Agrawal}(1973)}]{KesharwaniAgrawal1973}%
  \BibitemOpen
  \bibfield  {author} {\bibinfo {author} {\bibfnamefont {K.~M.}\ \bibnamefont
  {Kesharwani}}\ and\ \bibinfo {author} {\bibfnamefont {B.~K.}\ \bibnamefont
  {Agrawal}},\ }\bibfield  {title} {\bibinfo {title} {Phonon frequencies and
  widths in dilute {Cu-Au} alloys},\ }\href
  {https://doi.org/10.1103/PhysRevB.7.5153} {\bibfield  {journal} {\bibinfo
  {journal} {Phys. Rev. B}\ }\textbf {\bibinfo {volume} {7}},\ \bibinfo {pages}
  {5153} (\bibinfo {year} {1973})}\BibitemShut {NoStop}%
\bibitem [{\citenamefont {Kamitakahara}\ and\ \citenamefont
  {Taylor}(1974)}]{KamitakaharaTaylor1974}%
  \BibitemOpen
  \bibfield  {author} {\bibinfo {author} {\bibfnamefont {W.~A.}\ \bibnamefont
  {Kamitakahara}}\ and\ \bibinfo {author} {\bibfnamefont {D.~W.}\ \bibnamefont
  {Taylor}},\ }\bibfield  {title} {\bibinfo {title} {Comparison of single-site
  approximations for the lattice dynamics of mass-disordered alloys},\ }\href
  {https://doi.org/10.1103/PhysRevB.10.1190} {\bibfield  {journal} {\bibinfo
  {journal} {Phys. Rev. B}\ }\textbf {\bibinfo {volume} {10}},\ \bibinfo
  {pages} {1190} (\bibinfo {year} {1974})}\BibitemShut {NoStop}%
\bibitem [{\citenamefont {Dutta}\ \emph {et~al.}(2010)\citenamefont {Dutta},
  \citenamefont {Bisht},\ and\ \citenamefont {Ghosh}}]{Dutta2010}%
  \BibitemOpen
  \bibfield  {author} {\bibinfo {author} {\bibfnamefont {B.}~\bibnamefont
  {Dutta}}, \bibinfo {author} {\bibfnamefont {K.}~\bibnamefont {Bisht}},\ and\
  \bibinfo {author} {\bibfnamefont {S.}~\bibnamefont {Ghosh}},\ }\bibfield
  {title} {\bibinfo {title} {Ab initio calculation of phonon dispersions in
  size-mismatched disordered alloys},\ }\href
  {https://doi.org/10.1103/PhysRevB.82.134207} {\bibfield  {journal} {\bibinfo
  {journal} {Phys. Rev. B}\ }\textbf {\bibinfo {volume} {82}},\ \bibinfo
  {pages} {134207} (\bibinfo {year} {2010})}\BibitemShut {NoStop}%
\bibitem [{\citenamefont {Svensson}\ \emph {et~al.}(1965)\citenamefont
  {Svensson}, \citenamefont {Brockhouse},\ and\ \citenamefont
  {Rowe}}]{Svensson1965}%
  \BibitemOpen
  \bibfield  {author} {\bibinfo {author} {\bibfnamefont {E.~C.}\ \bibnamefont
  {Svensson}}, \bibinfo {author} {\bibfnamefont {B.~N.}\ \bibnamefont
  {Brockhouse}},\ and\ \bibinfo {author} {\bibfnamefont {J.~M.}\ \bibnamefont
  {Rowe}},\ }\bibfield  {title} {\bibinfo {title} {``{In}-band'' modes of
  vibration of a dilute disordered alloy---{Cu(Au)}},\ }\href
  {https://doi.org/10.1016/0038-1098(65)90024-4} {\bibfield  {journal}
  {\bibinfo  {journal} {Solid State Commun.}\ }\textbf {\bibinfo {volume}
  {3}},\ \bibinfo {pages} {245} (\bibinfo {year} {1965})}\BibitemShut {NoStop}%
\bibitem [{\citenamefont {Svensson}\ and\ \citenamefont
  {Kamitakahara}(1971)}]{SvenssonKamitakahara1971}%
  \BibitemOpen
  \bibfield  {author} {\bibinfo {author} {\bibfnamefont {E.~C.}\ \bibnamefont
  {Svensson}}\ and\ \bibinfo {author} {\bibfnamefont {W.~A.}\ \bibnamefont
  {Kamitakahara}},\ }\bibfield  {title} {\bibinfo {title} {Resonant
  perturbation of phonons in {Cu(Au)} alloys studied by neutron scattering},\
  }\href {https://doi.org/10.1139/p71-279} {\bibfield  {journal} {\bibinfo
  {journal} {Can. J. Phys.}\ }\textbf {\bibinfo {volume} {49}},\ \bibinfo
  {pages} {2291} (\bibinfo {year} {1971})}\BibitemShut {NoStop}%
\bibitem [{\citenamefont {Kamitakahara}\ and\ \citenamefont
  {Brockhouse}(1974)}]{Kamitakahara1974}%
  \BibitemOpen
  \bibfield  {author} {\bibinfo {author} {\bibfnamefont {W.~A.}\ \bibnamefont
  {Kamitakahara}}\ and\ \bibinfo {author} {\bibfnamefont {B.~N.}\ \bibnamefont
  {Brockhouse}},\ }\bibfield  {title} {\bibinfo {title} {Vibrations of a mixed
  crystal: Neutron scattering from {Ni$_{55}$Pd$_{45}$}},\ }\href
  {https://doi.org/10.1103/PhysRevB.10.1200} {\bibfield  {journal} {\bibinfo
  {journal} {Phys. Rev. B}\ }\textbf {\bibinfo {volume} {10}},\ \bibinfo
  {pages} {1200} (\bibinfo {year} {1974})}\BibitemShut {NoStop}%
\bibitem [{\citenamefont {Th{\'e}baud}\ \emph {et~al.}(2022)\citenamefont
  {Th{\'e}baud}, \citenamefont {Berlijn},\ and\ \citenamefont
  {Lindsay}}]{Thebaud2022}%
  \BibitemOpen
  \bibfield  {author} {\bibinfo {author} {\bibfnamefont {S.}~\bibnamefont
  {Th{\'e}baud}}, \bibinfo {author} {\bibfnamefont {T.}~\bibnamefont
  {Berlijn}},\ and\ \bibinfo {author} {\bibfnamefont {L.}~\bibnamefont
  {Lindsay}},\ }\bibfield  {title} {\bibinfo {title} {Perturbation theory and
  thermal transport in mass-disordered alloys: Insights from {G}reen's function
  methods},\ }\href {https://doi.org/10.1103/PhysRevB.105.134202} {\bibfield
  {journal} {\bibinfo  {journal} {Phys. Rev. B}\ }\textbf {\bibinfo {volume}
  {105}},\ \bibinfo {pages} {134202} (\bibinfo {year} {2022})}\BibitemShut
  {NoStop}%
\bibitem [{\citenamefont {Maradudin}\ \emph {et~al.}(1971)\citenamefont
  {Maradudin}, \citenamefont {Montroll}, \citenamefont {Weiss},\ and\
  \citenamefont {Ipatova}}]{Maradudin1971}%
  \BibitemOpen
  \bibfield  {author} {\bibinfo {author} {\bibfnamefont {A.~A.}\ \bibnamefont
  {Maradudin}}, \bibinfo {author} {\bibfnamefont {E.~W.}\ \bibnamefont
  {Montroll}}, \bibinfo {author} {\bibfnamefont {G.~H.}\ \bibnamefont
  {Weiss}},\ and\ \bibinfo {author} {\bibfnamefont {I.~P.}\ \bibnamefont
  {Ipatova}},\ }\href@noop {} {\emph {\bibinfo {title} {Theory of Lattice
  Dynamics in the Harmonic Approximation}}},\ \bibinfo {edition} {2nd}\ ed.\
  (\bibinfo  {publisher} {Academic Press},\ \bibinfo {year} {1971})\BibitemShut
  {NoStop}%
\bibitem [{\citenamefont {Economou}(2006)}]{Economou2006}%
  \BibitemOpen
  \bibfield  {author} {\bibinfo {author} {\bibfnamefont {E.~N.}\ \bibnamefont
  {Economou}},\ }\href {https://doi.org/10.1007/3-540-28841-4} {\emph {\bibinfo
  {title} {Green's Functions in Quantum Physics}}},\ \bibinfo {edition} {3rd}\
  ed.\ (\bibinfo  {publisher} {Springer},\ \bibinfo {year} {2006})\BibitemShut
  {NoStop}%
\bibitem [{\citenamefont {Burkel}(2000)}]{Burkel2000}%
  \BibitemOpen
  \bibfield  {author} {\bibinfo {author} {\bibfnamefont {E.}~\bibnamefont
  {Burkel}},\ }\bibfield  {title} {\bibinfo {title} {Phonon spectroscopy by
  inelastic x-ray scattering},\ }\href
  {https://doi.org/10.1088/0034-4885/63/2/203} {\bibfield  {journal} {\bibinfo
  {journal} {Rep. Prog. Phys.}\ }\textbf {\bibinfo {volume} {63}},\ \bibinfo
  {pages} {171} (\bibinfo {year} {2000})}\BibitemShut {NoStop}%
\bibitem [{\citenamefont {Langer}(1961)}]{Langer1961}%
  \BibitemOpen
  \bibfield  {author} {\bibinfo {author} {\bibfnamefont {J.~S.}\ \bibnamefont
  {Langer}},\ }\bibfield  {title} {\bibinfo {title} {Frequency spectrum of a
  disordered one-dimensional lattice},\ }\href
  {https://doi.org/10.1063/1.1703742} {\bibfield  {journal} {\bibinfo
  {journal} {J. Math. Phys.}\ }\textbf {\bibinfo {volume} {2}},\ \bibinfo
  {pages} {584} (\bibinfo {year} {1961})}\BibitemShut {NoStop}%
\bibitem [{\citenamefont {Morawetz}(2018)}]{Morawetz2018}%
  \BibitemOpen
  \bibfield  {author} {\bibinfo {author} {\bibfnamefont {K.}~\bibnamefont
  {Morawetz}},\ }\href {https://doi.org/10.1093/oso/9780198805013.001.0001}
  {\emph {\bibinfo {title} {Interacting Electrons and Quantum Transport
  Equations}}}\ (\bibinfo  {publisher} {Oxford University Press},\ \bibinfo
  {year} {2018})\BibitemShut {NoStop}%
\bibitem [{\citenamefont {Leath}\ and\ \citenamefont
  {Goodman}(1966)}]{Leath1966}%
  \BibitemOpen
  \bibfield  {author} {\bibinfo {author} {\bibfnamefont {P.~L.}\ \bibnamefont
  {Leath}}\ and\ \bibinfo {author} {\bibfnamefont {B.}~\bibnamefont
  {Goodman}},\ }\bibfield  {title} {\bibinfo {title} {Displacement correlations
  and frequency spectra for mass-disordered lattices},\ }\href
  {https://doi.org/10.1103/PhysRev.148.968} {\bibfield  {journal} {\bibinfo
  {journal} {Phys. Rev.}\ }\textbf {\bibinfo {volume} {148}},\ \bibinfo {pages}
  {968} (\bibinfo {year} {1966})}\BibitemShut {NoStop}%
\bibitem [{\citenamefont {Leath}\ and\ \citenamefont
  {Goodman}(1969)}]{LeathGoodman1969}%
  \BibitemOpen
  \bibfield  {author} {\bibinfo {author} {\bibfnamefont {P.~L.}\ \bibnamefont
  {Leath}}\ and\ \bibinfo {author} {\bibfnamefont {B.}~\bibnamefont
  {Goodman}},\ }\bibfield  {title} {\bibinfo {title} {Frequency spectra in
  disordered alloys: An interpolation formula},\ }\href
  {https://doi.org/10.1103/PhysRev.181.1062} {\bibfield  {journal} {\bibinfo
  {journal} {Phys. Rev.}\ }\textbf {\bibinfo {volume} {181}},\ \bibinfo {pages}
  {1062} (\bibinfo {year} {1969})}\BibitemShut {NoStop}%
\bibitem [{\citenamefont {Pindor}\ \emph {et~al.}(1983)\citenamefont {Pindor},
  \citenamefont {Temmerman},\ and\ \citenamefont {Gyorffy}}]{Pindor1983}%
  \BibitemOpen
  \bibfield  {author} {\bibinfo {author} {\bibfnamefont {A.~J.}\ \bibnamefont
  {Pindor}}, \bibinfo {author} {\bibfnamefont {W.~M.}\ \bibnamefont
  {Temmerman}},\ and\ \bibinfo {author} {\bibfnamefont {B.~L.}\ \bibnamefont
  {Gyorffy}},\ }\bibfield  {title} {\bibinfo {title} {{KKR CPA} for two atoms
  per unit cell: application to {Pd} and {PdAg} hydrides},\ }\href
  {https://doi.org/10.1088/0305-4608/13/8/009} {\bibfield  {journal} {\bibinfo
  {journal} {J. Phys. F: Met. Phys.}\ }\textbf {\bibinfo {volume} {13}},\
  \bibinfo {pages} {1627} (\bibinfo {year} {1983})}\BibitemShut {NoStop}%
\bibitem [{\citenamefont {Marmodoro}\ \emph {et~al.}(2013)\citenamefont
  {Marmodoro}, \citenamefont {Ernst}, \citenamefont {Ostanin},\ and\
  \citenamefont {Staunton}}]{Marmodoro2013}%
  \BibitemOpen
  \bibfield  {author} {\bibinfo {author} {\bibfnamefont {A.}~\bibnamefont
  {Marmodoro}}, \bibinfo {author} {\bibfnamefont {A.}~\bibnamefont {Ernst}},
  \bibinfo {author} {\bibfnamefont {S.}~\bibnamefont {Ostanin}},\ and\ \bibinfo
  {author} {\bibfnamefont {J.~B.}\ \bibnamefont {Staunton}},\ }\bibfield
  {title} {\bibinfo {title} {Generalized inclusion of short-range ordering
  effects in the coherent potential approximation for complex-unit-cell
  materials},\ }\href {https://doi.org/10.1103/PhysRevB.87.125115} {\bibfield
  {journal} {\bibinfo  {journal} {Phys. Rev. B}\ }\textbf {\bibinfo {volume}
  {87}},\ \bibinfo {pages} {125115} (\bibinfo {year} {2013})}\BibitemShut
  {NoStop}%
\bibitem [{\citenamefont {Lagendijk}\ and\ \citenamefont {van
  Tiggelen}(1996)}]{Lagendijk1996}%
  \BibitemOpen
  \bibfield  {author} {\bibinfo {author} {\bibfnamefont {A.}~\bibnamefont
  {Lagendijk}}\ and\ \bibinfo {author} {\bibfnamefont {B.~A.}\ \bibnamefont
  {van Tiggelen}},\ }\bibfield  {title} {\bibinfo {title} {Resonant multiple
  scattering of light},\ }\href {https://doi.org/10.1016/0370-1573(95)00065-8}
  {\bibfield  {journal} {\bibinfo  {journal} {Phys. Rep.}\ }\textbf {\bibinfo
  {volume} {270}},\ \bibinfo {pages} {143} (\bibinfo {year}
  {1996})}\BibitemShut {NoStop}%
\bibitem [{\citenamefont {Korringa}(1958)}]{Korringa1958}%
  \BibitemOpen
  \bibfield  {author} {\bibinfo {author} {\bibfnamefont {J.}~\bibnamefont
  {Korringa}},\ }\bibfield  {title} {\bibinfo {title} {Dispersion theory for
  electrons in a random lattice with applications to the electronic structure
  of alloys},\ }\href {https://doi.org/10.1016/0022-3697(58)90270-1} {\bibfield
   {journal} {\bibinfo  {journal} {J. Phys. Chem. Solids}\ }\textbf {\bibinfo
  {volume} {7}},\ \bibinfo {pages} {252} (\bibinfo {year} {1958})}\BibitemShut
  {NoStop}%
\bibitem [{\citenamefont {Beeby}(1964)}]{Beeby1964}%
  \BibitemOpen
  \bibfield  {author} {\bibinfo {author} {\bibfnamefont {J.~L.}\ \bibnamefont
  {Beeby}},\ }\bibfield  {title} {\bibinfo {title} {Electronic structure of
  alloys},\ }\href {https://doi.org/10.1103/PhysRev.135.A130} {\bibfield
  {journal} {\bibinfo  {journal} {Phys. Rev.}\ }\textbf {\bibinfo {volume}
  {135}},\ \bibinfo {pages} {A130} (\bibinfo {year} {1964})}\BibitemShut
  {NoStop}%
\bibitem [{\citenamefont {Schwartz}\ \emph {et~al.}(1971)\citenamefont
  {Schwartz}, \citenamefont {Brouers}, \citenamefont {Vedyayev},\ and\
  \citenamefont {Ehrenreich}}]{Schwartz1971}%
  \BibitemOpen
  \bibfield  {author} {\bibinfo {author} {\bibfnamefont {L.}~\bibnamefont
  {Schwartz}}, \bibinfo {author} {\bibfnamefont {F.}~\bibnamefont {Brouers}},
  \bibinfo {author} {\bibfnamefont {A.~V.}\ \bibnamefont {Vedyayev}},\ and\
  \bibinfo {author} {\bibfnamefont {H.}~\bibnamefont {Ehrenreich}},\ }\bibfield
   {title} {\bibinfo {title} {Comparison of the average-{$t$}-matrix and
  coherent-potential approximations in substitutional alloys},\ }\href
  {https://doi.org/10.1103/PhysRevB.4.3383} {\bibfield  {journal} {\bibinfo
  {journal} {Phys. Rev. B}\ }\textbf {\bibinfo {volume} {4}},\ \bibinfo {pages}
  {3383} (\bibinfo {year} {1971})}\BibitemShut {NoStop}%
\bibitem [{\citenamefont {Mingo}\ \emph {et~al.}(2010)\citenamefont {Mingo},
  \citenamefont {Esfarjani}, \citenamefont {Broido},\ and\ \citenamefont
  {Stewart}}]{Mingo2010}%
  \BibitemOpen
  \bibfield  {author} {\bibinfo {author} {\bibfnamefont {N.}~\bibnamefont
  {Mingo}}, \bibinfo {author} {\bibfnamefont {K.}~\bibnamefont {Esfarjani}},
  \bibinfo {author} {\bibfnamefont {D.~A.}\ \bibnamefont {Broido}},\ and\
  \bibinfo {author} {\bibfnamefont {D.~A.}\ \bibnamefont {Stewart}},\
  }\bibfield  {title} {\bibinfo {title} {Cluster scattering effects on phonon
  conduction in graphene},\ }\href {https://doi.org/10.1103/PhysRevB.81.045408}
  {\bibfield  {journal} {\bibinfo  {journal} {Phys. Rev. B}\ }\textbf {\bibinfo
  {volume} {81}},\ \bibinfo {pages} {045408} (\bibinfo {year}
  {2010})}\BibitemShut {NoStop}%
\bibitem [{\citenamefont {Katcho}\ \emph {et~al.}(2014)\citenamefont {Katcho},
  \citenamefont {Carrete}, \citenamefont {Li},\ and\ \citenamefont
  {Mingo}}]{Katcho2014}%
  \BibitemOpen
  \bibfield  {author} {\bibinfo {author} {\bibfnamefont {N.~A.}\ \bibnamefont
  {Katcho}}, \bibinfo {author} {\bibfnamefont {J.}~\bibnamefont {Carrete}},
  \bibinfo {author} {\bibfnamefont {W.}~\bibnamefont {Li}},\ and\ \bibinfo
  {author} {\bibfnamefont {N.}~\bibnamefont {Mingo}},\ }\bibfield  {title}
  {\bibinfo {title} {Effect of nitrogen and vacancy defects on the thermal
  conductivity of diamond: An ab initio {Green's} function approach},\ }\href
  {https://doi.org/10.1103/PhysRevB.90.094117} {\bibfield  {journal} {\bibinfo
  {journal} {Phys. Rev. B}\ }\textbf {\bibinfo {volume} {90}},\ \bibinfo
  {pages} {094117} (\bibinfo {year} {2014})}\BibitemShut {NoStop}%
\bibitem [{\citenamefont {Vlaming}\ and\ \citenamefont
  {Vollhardt}(1992)}]{Vlaming1992}%
  \BibitemOpen
  \bibfield  {author} {\bibinfo {author} {\bibfnamefont {R.}~\bibnamefont
  {Vlaming}}\ and\ \bibinfo {author} {\bibfnamefont {D.}~\bibnamefont
  {Vollhardt}},\ }\bibfield  {title} {\bibinfo {title} {Controlled mean-field
  theory for disordered electronic systems: Single-particle properties},\
  }\href {https://doi.org/10.1103/PhysRevB.45.4637} {\bibfield  {journal}
  {\bibinfo  {journal} {Phys. Rev. B}\ }\textbf {\bibinfo {volume} {45}},\
  \bibinfo {pages} {4637} (\bibinfo {year} {1992})}\BibitemShut {NoStop}%
\bibitem [{\citenamefont {Jani\v{s}}(1991)}]{Janis1991}%
  \BibitemOpen
  \bibfield  {author} {\bibinfo {author} {\bibfnamefont {V.}~\bibnamefont
  {Jani\v{s}}},\ }\bibfield  {title} {\bibinfo {title} {A new construction of
  thermodynamic mean-field theories of itinerant fermions: application to the
  {Falicov-Kimball} model},\ }\href {https://doi.org/10.1007/BF01309423}
  {\bibfield  {journal} {\bibinfo  {journal} {Z. Phys. B}\ }\textbf {\bibinfo
  {volume} {83}},\ \bibinfo {pages} {227} (\bibinfo {year} {1991})}\BibitemShut
  {NoStop}%
\bibitem [{\citenamefont {Georges}\ \emph {et~al.}(1996)\citenamefont
  {Georges}, \citenamefont {Kotliar}, \citenamefont {Krauth},\ and\
  \citenamefont {Rozenberg}}]{Georges1996}%
  \BibitemOpen
  \bibfield  {author} {\bibinfo {author} {\bibfnamefont {A.}~\bibnamefont
  {Georges}}, \bibinfo {author} {\bibfnamefont {G.}~\bibnamefont {Kotliar}},
  \bibinfo {author} {\bibfnamefont {W.}~\bibnamefont {Krauth}},\ and\ \bibinfo
  {author} {\bibfnamefont {M.~J.}\ \bibnamefont {Rozenberg}},\ }\bibfield
  {title} {\bibinfo {title} {Dynamical mean-field theory of strongly correlated
  fermion systems and the limit of infinite dimensions},\ }\href
  {https://doi.org/10.1103/RevModPhys.68.13} {\bibfield  {journal} {\bibinfo
  {journal} {Rev. Mod. Phys.}\ }\textbf {\bibinfo {volume} {68}},\ \bibinfo
  {pages} {13} (\bibinfo {year} {1996})}\BibitemShut {NoStop}%
\bibitem [{\citenamefont {Vollhardt}(2012)}]{Vollhardt2012}%
  \BibitemOpen
  \bibfield  {author} {\bibinfo {author} {\bibfnamefont {D.}~\bibnamefont
  {Vollhardt}},\ }\bibfield  {title} {\bibinfo {title} {Dynamical mean-field
  theory for correlated electrons},\ }\href
  {https://doi.org/10.1002/andp.201100250} {\bibfield  {journal} {\bibinfo
  {journal} {Ann. Phys. (Berlin)}\ }\textbf {\bibinfo {volume} {524}},\
  \bibinfo {pages} {1} (\bibinfo {year} {2012})}\BibitemShut {NoStop}%
\bibitem [{\citenamefont {Gonis}\ and\ \citenamefont
  {Freeman}(1984)}]{GonisFreeman1984}%
  \BibitemOpen
  \bibfield  {author} {\bibinfo {author} {\bibfnamefont {A.}~\bibnamefont
  {Gonis}}\ and\ \bibinfo {author} {\bibfnamefont {A.~J.}\ \bibnamefont
  {Freeman}},\ }\bibfield  {title} {\bibinfo {title} {Cluster densities of
  states of nonrandom substitutionally disordered alloys},\ }\href
  {https://doi.org/10.1103/PhysRevB.29.4277} {\bibfield  {journal} {\bibinfo
  {journal} {Phys. Rev. B}\ }\textbf {\bibinfo {volume} {29}},\ \bibinfo
  {pages} {4277} (\bibinfo {year} {1984})}\BibitemShut {NoStop}%
\bibitem [{\citenamefont {Staar}\ \emph {et~al.}(2013)\citenamefont {Staar},
  \citenamefont {Maier},\ and\ \citenamefont {Schulthess}}]{Staar2013}%
  \BibitemOpen
  \bibfield  {author} {\bibinfo {author} {\bibfnamefont {P.}~\bibnamefont
  {Staar}}, \bibinfo {author} {\bibfnamefont {T.}~\bibnamefont {Maier}},\ and\
  \bibinfo {author} {\bibfnamefont {T.~C.}\ \bibnamefont {Schulthess}},\
  }\bibfield  {title} {\bibinfo {title} {Dynamical cluster approximation with
  continuous lattice self-energy},\ }\href
  {https://doi.org/10.1103/PhysRevB.88.115101} {\bibfield  {journal} {\bibinfo
  {journal} {Phys. Rev. B}\ }\textbf {\bibinfo {volume} {88}},\ \bibinfo
  {pages} {115101} (\bibinfo {year} {2013})}\BibitemShut {NoStop}%
\bibitem [{\citenamefont {Giustino}(2017)}]{Giustino2017}%
  \BibitemOpen
  \bibfield  {author} {\bibinfo {author} {\bibfnamefont {F.}~\bibnamefont
  {Giustino}},\ }\bibfield  {title} {\bibinfo {title} {Electron-phonon
  interactions from first principles},\ }\href
  {https://doi.org/10.1103/RevModPhys.89.015003} {\bibfield  {journal}
  {\bibinfo  {journal} {Rev. Mod. Phys.}\ }\textbf {\bibinfo {volume} {89}},\
  \bibinfo {pages} {015003} (\bibinfo {year} {2017})}\BibitemShut {NoStop}%
\bibitem [{\citenamefont {Stefanucci}\ \emph {et~al.}(2023)\citenamefont
  {Stefanucci}, \citenamefont {van Leeuwen},\ and\ \citenamefont
  {Perfetto}}]{Stefanucci2023}%
  \BibitemOpen
  \bibfield  {author} {\bibinfo {author} {\bibfnamefont {G.}~\bibnamefont
  {Stefanucci}}, \bibinfo {author} {\bibfnamefont {R.}~\bibnamefont {van
  Leeuwen}},\ and\ \bibinfo {author} {\bibfnamefont {E.}~\bibnamefont
  {Perfetto}},\ }\bibfield  {title} {\bibinfo {title} {In and
  out-of-equilibrium ab initio theory of electrons and phonons},\ }\href
  {https://doi.org/10.1103/PhysRevX.13.031026} {\bibfield  {journal} {\bibinfo
  {journal} {Phys. Rev. X}\ }\textbf {\bibinfo {volume} {13}},\ \bibinfo
  {pages} {031026} (\bibinfo {year} {2023})}\BibitemShut {NoStop}%
\bibitem [{\citenamefont {Marini}(2024)}]{Marini2024}%
  \BibitemOpen
  \bibfield  {author} {\bibinfo {author} {\bibfnamefont {A.}~\bibnamefont
  {Marini}},\ }\bibfield  {title} {\bibinfo {title} {Nonadiabatic effects lead
  to the breakdown of the semiclassical phonon picture},\ }\href
  {https://doi.org/10.1103/PhysRevB.110.024306} {\bibfield  {journal} {\bibinfo
   {journal} {Phys. Rev. B}\ }\textbf {\bibinfo {volume} {110}},\ \bibinfo
  {pages} {024306} (\bibinfo {year} {2024})}\BibitemShut {NoStop}%
\bibitem [{\citenamefont {Di~Lucente}\ \emph {et~al.}(2026)\citenamefont
  {Di~Lucente}, \citenamefont {Marzari},\ and\ \citenamefont
  {Simoncelli}}]{DiLucente2026}%
  \BibitemOpen
  \bibfield  {author} {\bibinfo {author} {\bibfnamefont {E.}~\bibnamefont
  {Di~Lucente}}, \bibinfo {author} {\bibfnamefont {N.}~\bibnamefont
  {Marzari}},\ and\ \bibinfo {author} {\bibfnamefont {M.}~\bibnamefont
  {Simoncelli}},\ }\href@noop {} {\bibinfo {title} {Phonon collisional
  broadening and heat transport beyond the {B}oltzmann equation}} (\bibinfo
  {year} {2026}),\ \Eprint {https://arxiv.org/abs/2603.16753} {arXiv:2603.16753
  [cond-mat.mtrl-sci]} \BibitemShut {NoStop}%
\bibitem [{\citenamefont {Bilz}\ \emph {et~al.}(1984)\citenamefont {Bilz},
  \citenamefont {Strauch},\ and\ \citenamefont {Wehner}}]{Bilz1984}%
  \BibitemOpen
  \bibfield  {author} {\bibinfo {author} {\bibfnamefont {H.}~\bibnamefont
  {Bilz}}, \bibinfo {author} {\bibfnamefont {D.}~\bibnamefont {Strauch}},\ and\
  \bibinfo {author} {\bibfnamefont {R.~K.}\ \bibnamefont {Wehner}},\ }\bibfield
   {title} {\bibinfo {title} {Vibrational infrared and {R}aman spectra of
  non-metals},\ }in\ \href@noop {} {\emph {\bibinfo {booktitle} {Handbuch der
  Physik}}},\ Vol.\ \bibinfo {volume} {XXV/2d},\ \bibinfo {editor} {edited by\
  \bibinfo {editor} {\bibfnamefont {L.}~\bibnamefont {Genzel}}}\ (\bibinfo
  {publisher} {Springer},\ \bibinfo {address} {Berlin},\ \bibinfo {year}
  {1984})\BibitemShut {NoStop}%
\bibitem [{\citenamefont {Marini}\ \emph {et~al.}(2002)\citenamefont {Marini},
  \citenamefont {Del~Sole}, \citenamefont {Rubio},\ and\ \citenamefont
  {Onida}}]{Marini2002}%
  \BibitemOpen
  \bibfield  {author} {\bibinfo {author} {\bibfnamefont {A.}~\bibnamefont
  {Marini}}, \bibinfo {author} {\bibfnamefont {R.}~\bibnamefont {Del~Sole}},
  \bibinfo {author} {\bibfnamefont {A.}~\bibnamefont {Rubio}},\ and\ \bibinfo
  {author} {\bibfnamefont {G.}~\bibnamefont {Onida}},\ }\bibfield  {title}
  {\bibinfo {title} {Quasiparticle band-structure effects on the $d$ hole
  lifetimes of copper within the {$GW$} approximation},\ }\href
  {https://doi.org/10.1103/PhysRevB.66.161104} {\bibfield  {journal} {\bibinfo
  {journal} {Phys. Rev. B}\ }\textbf {\bibinfo {volume} {66}},\ \bibinfo
  {pages} {161104} (\bibinfo {year} {2002})}\BibitemShut {NoStop}%
\bibitem [{\citenamefont {Ghosh}\ \emph {et~al.}(2002)\citenamefont {Ghosh},
  \citenamefont {Leath},\ and\ \citenamefont {Cohen}}]{Ghosh2002}%
  \BibitemOpen
  \bibfield  {author} {\bibinfo {author} {\bibfnamefont {S.}~\bibnamefont
  {Ghosh}}, \bibinfo {author} {\bibfnamefont {P.~L.}\ \bibnamefont {Leath}},\
  and\ \bibinfo {author} {\bibfnamefont {M.~H.}\ \bibnamefont {Cohen}},\
  }\bibfield  {title} {\bibinfo {title} {Phonons in random alloys: The
  itinerant coherent-potential approximation},\ }\href
  {https://doi.org/10.1103/PhysRevB.66.214206} {\bibfield  {journal} {\bibinfo
  {journal} {Phys. Rev. B}\ }\textbf {\bibinfo {volume} {66}},\ \bibinfo
  {pages} {214206} (\bibinfo {year} {2002})}\BibitemShut {NoStop}%
\bibitem [{\citenamefont {Xiao}\ and\ \citenamefont
  {Marianetti}(2023)}]{Xiao2023094303}%
  \BibitemOpen
  \bibfield  {author} {\bibinfo {author} {\bibfnamefont {E.}~\bibnamefont
  {Xiao}}\ and\ \bibinfo {author} {\bibfnamefont {C.~A.}\ \bibnamefont
  {Marianetti}},\ }\bibfield  {title} {\bibinfo {title} {Anharmonic phonon
  behavior via irreducible derivatives: Self-consistent perturbation theory and
  molecular dynamics},\ }\href {https://doi.org/10.1103/PhysRevB.107.094303}
  {\bibfield  {journal} {\bibinfo  {journal} {Phys. Rev. B}\ }\textbf {\bibinfo
  {volume} {107}},\ \bibinfo {pages} {094303} (\bibinfo {year}
  {2023})}\BibitemShut {NoStop}%
\bibitem [{\citenamefont {Payton}\ and\ \citenamefont
  {Visscher}(1967{\natexlab{b}})}]{PaytonVisscher1967b}%
  \BibitemOpen
  \bibfield  {author} {\bibinfo {author} {\bibfnamefont {D.~N.}\ \bibnamefont
  {Payton}}\ and\ \bibinfo {author} {\bibfnamefont {W.~M.}\ \bibnamefont
  {Visscher}},\ }\bibfield  {title} {\bibinfo {title} {Dynamics of disordered
  harmonic lattices. {II}. {The} normal modes of isotopically disordered binary
  lattices},\ }\href {https://doi.org/10.1103/PhysRev.156.1032} {\bibfield
  {journal} {\bibinfo  {journal} {Phys. Rev.}\ }\textbf {\bibinfo {volume}
  {156}},\ \bibinfo {pages} {1032} (\bibinfo {year}
  {1967}{\natexlab{b}})}\BibitemShut {NoStop}%
\bibitem [{\citenamefont {Lifshitz}(1956)}]{Lifshitz1956}%
  \BibitemOpen
  \bibfield  {author} {\bibinfo {author} {\bibfnamefont {I.~M.}\ \bibnamefont
  {Lifshitz}},\ }\bibfield  {title} {\bibinfo {title} {Some problems of the
  dynamic theory of non-ideal crystal lattices},\ }\href
  {https://doi.org/10.1007/BF02746071} {\bibfield  {journal} {\bibinfo
  {journal} {Nuovo Cimento Suppl.}\ }\textbf {\bibinfo {volume} {3}},\ \bibinfo
  {pages} {716} (\bibinfo {year} {1956})}\BibitemShut {NoStop}%
\bibitem [{\citenamefont {Montroll}\ and\ \citenamefont
  {Potts}(1955)}]{Montroll1955}%
  \BibitemOpen
  \bibfield  {author} {\bibinfo {author} {\bibfnamefont {E.~W.}\ \bibnamefont
  {Montroll}}\ and\ \bibinfo {author} {\bibfnamefont {R.~B.}\ \bibnamefont
  {Potts}},\ }\bibfield  {title} {\bibinfo {title} {Effect of defects on
  lattice vibrations},\ }\href {https://doi.org/10.1103/PhysRev.100.525}
  {\bibfield  {journal} {\bibinfo  {journal} {Phys. Rev.}\ }\textbf {\bibinfo
  {volume} {100}},\ \bibinfo {pages} {525} (\bibinfo {year}
  {1955})}\BibitemShut {NoStop}%
\bibitem [{\citenamefont {Dawber}\ and\ \citenamefont
  {Elliott}(1963)}]{DawberElliott1963}%
  \BibitemOpen
  \bibfield  {author} {\bibinfo {author} {\bibfnamefont {P.~G.}\ \bibnamefont
  {Dawber}}\ and\ \bibinfo {author} {\bibfnamefont {R.~J.}\ \bibnamefont
  {Elliott}},\ }\bibfield  {title} {\bibinfo {title} {The vibrations of an atom
  of different mass in a cubic crystal},\ }\href
  {https://doi.org/10.1098/rspa.1963.0084} {\bibfield  {journal} {\bibinfo
  {journal} {Proc. R. Soc. London, Ser. A}\ }\textbf {\bibinfo {volume}
  {273}},\ \bibinfo {pages} {222} (\bibinfo {year} {1963})}\BibitemShut
  {NoStop}%
\bibitem [{\citenamefont {Fu}\ \emph {et~al.}(2019)\citenamefont {Fu},
  \citenamefont {Kornbluth}, \citenamefont {Cheng},\ and\ \citenamefont
  {Marianetti}}]{Fu2019}%
  \BibitemOpen
  \bibfield  {author} {\bibinfo {author} {\bibfnamefont {L.}~\bibnamefont
  {Fu}}, \bibinfo {author} {\bibfnamefont {M.}~\bibnamefont {Kornbluth}},
  \bibinfo {author} {\bibfnamefont {Z.}~\bibnamefont {Cheng}},\ and\ \bibinfo
  {author} {\bibfnamefont {C.~A.}\ \bibnamefont {Marianetti}},\ }\bibfield
  {title} {\bibinfo {title} {Group theoretical approach to computing phonons
  and their interactions},\ }\href
  {https://doi.org/10.1103/PhysRevB.100.014303} {\bibfield  {journal} {\bibinfo
   {journal} {Phys. Rev. B}\ }\textbf {\bibinfo {volume} {100}},\ \bibinfo
  {pages} {014303} (\bibinfo {year} {2019})}\BibitemShut {NoStop}%
\end{thebibliography}
\end{document}